\documentclass[11pt,letterpaper]{article}
\usepackage[margin=1.02in,headheight=15pt,headsep=15pt,footskip=27pt]{geometry}
\usepackage[T1]{fontenc}
\usepackage{lmodern,amsmath,amssymb,amsthm,booktabs,enumitem,microtype}
\usepackage{tikz}
\usepackage{hyperref}
\definecolor{sea}{RGB}{0,95,103}
\definecolor{rust}{RGB}{156,64,32}
\hypersetup{hidelinks,
  pdftitle={Ordinal Graph Optimization: Minimum Spanning Trees, Minimum Cuts, and Maximum Cuts},
  pdfauthor={Mohammad Hajiaghayi and Mohammad Mahdavi},
  pdfsubject={Ordinal algorithms, metric distortion, spanning trees, cuts and voting},
  pdfdisplaydoctitle=true,bookmarksnumbered=true,bookmarksdepth=3}
\setlist{itemsep=2pt,topsep=4pt,parsep=0pt}
\newtheorem{theorem}{Theorem}[section]
\newtheorem{proposition}[theorem]{Proposition}
\newtheorem{lemma}[theorem]{Lemma}
\newtheorem{corollary}[theorem]{Corollary}
\theoremstyle{definition}

\theoremstyle{remark}
\newtheorem{remark}[theorem]{Remark}
\newcommand{\area}{\mathcal A}
\newcommand{\dd}{\,\mathrm{d}}
\newcommand{\mst}{\operatorname{MST}}
\newcommand{\lead}[1]{\paragraph{#1.}}
\newcommand{\head}[1]{\paragraph{#1.}}
\newcommand{\E}{\mathbb{E}}
\newcommand{\ind}{\mathbf{1}}
\newcommand{\SC}{\operatorname{SC}}

\title{\bfseries\LARGE Ordinal Graph Optimization:\\[4pt]
  \large Minimum Spanning Trees, Minimum Cuts, and Maximum Cuts}
\author{Mohammad Hajiaghayi\qquad Mohammad Mahdavi\\[3pt]
  \normalsize University of Maryland, College Park\\[-1pt]
  \small\texttt{hajiagha@umd.edu}\qquad\texttt{mahdavi@umd.edu}}
\date{}
\begin{document}
\maketitle
\vspace{-1em}
\begin{abstract}
\normalsize
\setlength{\parskip}{.45em}
We study graph optimization in the ordinal setting, where the edge
weights of a complete graph form an unknown metric and each vertex
reports only its ranking of the other vertices by distance. We establish
new distortion bounds for three fundamental graph problems.

For \textbf{Minimum Spanning Tree}, we show that ordinal Kruskal achieves
constant distortion, improving the $O(\log\log n)$ bound of Ghassemi,
Seddighin and Seddighin. We prove a bound of $5.63255$ for every scan
respecting strict comparisons at each vertex. We improve it to $3$ in
the Euclidean plane and in planar networks where every vertex is a site.

We show that ordinal Kruskal incurs distortion at least $118/55>2$ in
the worst case if it always selects the highest-priority available edge
under a priority order fixed before seeing the rankings. On metrics of
aspect ratio at most two, we prove that the optimal randomized distortion
is $4/3$ for Minimum Spanning Tree and at least $17/12$ for Steiner~Tree.

We reduce \textbf{Minimum Cut} to peer selection by showing that some
optimal cut isolates a single vertex. Peer selection asks for a vertex
minimizing the sum of distances to the others. With one voter and one
candidate at each vertex, this is a special case of $0$-decisive voting,
where each voter is at distance zero from a favorite candidate.
We give a randomized rule for $0$-decisive voting with distortion at
most $7/4$, breaking the barrier of two uniformly over the number of
candidates. The same guarantee follows for peer selection and Minimum
Cut. We also prove a randomized lower bound of $1+1/\sqrt{3}$ for
each of these three problems.

For \textbf{Maximum Cut}, we design a randomized algorithm with
distortion at most $65/42$ that reads only two rankings in expectation.
We prove a lower bound of $3/2$ for every randomized algorithm, even on
the real line with the complete ordering of all edge lengths.
\end{abstract}

\clearpage
\newcommand{\AppendixContents}{%
  \par\bigskip\noindent{\Large\bfseries Appendices}\par
  \setcounter{tocdepth}{1}}
\begingroup
\makeatletter
\setcounter{tocdepth}{2}
\large
\let\contentsaddspace\addvspace
\renewcommand{\addvspace}[1]{\contentsaddspace{.79em}}
\renewcommand*{\l@subsection}[2]{%
  \begingroup\normalsize\@dottedtocline{2}{1.8em}{2.5em}{#1}{#2}\endgroup}
\tableofcontents
\makeatother
\endgroup
\clearpage
\section{Introduction}\label{sec:intro}

We study graph optimization in the ordinal setting, where the edge
weights of a complete graph form an unknown metric and each vertex
reports only its ranking of the other vertices by distance. We call
the collection of rankings a \emph{profile}. Given only this profile, how closely
can we approximate the optimum for every metric consistent with it?

We establish new distortion bounds for three fundamental graph problems.
In \emph{Minimum Spanning Tree}, we seek a tree of minimum total weight
connecting all vertices. In \emph{Minimum Cut} and \emph{Maximum Cut},
we seek a partition of the vertices into two nonempty sets that
minimizes or maximizes the total weight of the edges between them.

The three problems illustrate two limitations of local rankings.
Kruskal's algorithm can find a minimum spanning tree given only the
global order of the edges by weight. Yet local rankings may leave two
disjoint edges incomparable, even when the choice between them determines
the optimal tree. For cuts, even the global order of the edges need
not tell us which of two cuts is heavier.

\subsection{One profile, three changes of optimum}\label{sec:example}

On five vertices $a,b,c,d,o$, write $ab$ for an edge or its length and set
\[
  ab=cd=6,\qquad ad=bc=12,\qquad
  (oa,ob,oc,od)=(x,x+1,x+2,x+3).
\]
Both choices of $ac,bd,x$ below give metrics. The six distances among
$a,b,c,d$ lie in $[6,12]$, and the distances from $o$ differ by at
most three. The two metrics induce identical strict rankings.
For instance, $a$ ranks $b,c,d,o$ and $o$ ranks $a,b,c,d$.

\begin{center}
\small
\renewcommand{\arraystretch}{1.18}
\begin{tabular}{@{}cccc@{}}
\toprule
$(ac,bd,x)$ & Minimum spanning tree & Minimum cut & Maximum cut\\
\midrule
$(8,10,13)$ & $\{ab,cd,ac,ao\}$ \enspace$(33)$ & $\{a\}$ \enspace$(39)$ & $\{c,d\}$ \enspace$(73)$\\
$(10,8,30)$ & $\{ab,cd,bd,ao\}$ \enspace$(50)$ & $\{b\}$ \enspace$(57)$ & $\{o\}$ \enspace$(126)$\\
\bottomrule
\end{tabular}
\end{center}

The table gives each unique optimum and its weight. Kruskal takes
$ab$, $cd$, the shorter of $ac$ and $bd$, and finally $ao$. Swapping
$ac$ and $bd$ also changes the best singleton from $a$ to $b$. To
check all fifteen cuts, let $D_i$ be the sum of distances from $i$.
The cuts with sides $\{i\}$ and $\{i,j\}$ weigh $D_i$ and
$D_i+D_j-2d(i,j)$, respectively.

To isolate the effect of $x$, keep $ac=8$ and $bd=10$ fixed.
As $x$ increases from $13$ to $30$, the cut isolating $o$ grows in
weight from $58$ to $126$, overtaking the cut with side $\{c,d\}$,
which grows from $73$ to $107$. The order of all ten edge lengths
stays the same.

\subsection{Results}

We measure the cost of this uncertainty by \emph{distortion}. A factor
$D$ guarantees a cost at most $D$ times the optimum for minimization
or a value at least $1/D$ of the optimum for maximization. For randomized
algorithms these guarantees hold in expectation.

\begin{center}
\small
\renewcommand{\arraystretch}{1.2}
\begin{tabular}{@{}lccc@{}}
\toprule
Problem & Randomized lower bound & Upper bound & Algorithm\\
\midrule
Minimum spanning tree & $4/3$ & $5.63255$ & Deterministic\\
Minimum cut & $1+1/\sqrt{3}$ & $7/4$ & Randomized\\
Maximum cut & $3/2$ & $65/42$ & Randomized\\
\bottomrule
\end{tabular}
\end{center}

All bounds are uniform in $n$. The algorithms run in polynomial time, in expectation for Max-Cut.

\lead{Minimum spanning tree}
Scan the edges in any order that respects the strict comparisons at
each site, accepting edges that join different components. We prove
that \emph{every} such scan costs at most $5.63255$ times the optimum,
with a further saving proportional to the diameter
(Theorem~\ref{mst:thm:main}). This improves the $O(\log\log n)$
guarantee of Ghassemi, Seddighin and Seddighin~\cite{gss}. In the
Euclidean plane and in planar networks with all vertices present
the factor is three (Theorem~\ref{mst:thm:geometry}).

The lower bound $4/3$ is tight on metrics of aspect ratio at most two
(Theorem~\ref{mst:thm:cube}). In general metrics, resolving all
choices by a fixed priority on the edges forces distortion at least
$118/55>2$ (Theorem~\ref{mst:thm:priority}). Appendix~\ref{mst:sec:steiner}
studies the effect of allowing optional sites in a Steiner tree. At
aspect ratio at most two the randomized lower bound rises to $17/12$.

\lead{Minimum cut, peer selection and voting}
A minimum cut can always isolate one site. In fact, a uniformly
random member of the smaller side of \emph{any} cut has expected
total distance at most the cut weight (Lemma~\ref{min:singleton}).
Thus Min-Cut and the problem of choosing a peer of minimum total
distance have exactly the same optimal randomized distortion.

We prove a stronger theorem. In $0$-decisive voting each voter is at
distance zero from a first choice. Any number of voters may have the
same favorite, and a candidate with no first-place votes may be
optimal. Theorem~\ref{min:voting} gives a polynomial-time lottery
with distortion at most $7/4$. Taking one voter and one candidate
at each site gives peer selection and hence Min-Cut. The lower
bound $1+1/\sqrt{3}$ for peers extends to cuts by the reverse
reduction and to voting by specialization (Theorem~\ref{min:lower}).

The distinction between a bound for a fixed number of candidates and
a uniform bound matters here. With $m\ge2$ candidates, the randomized
SmartDictatorship rule of Gkatzelis, Halpern and Shah~\cite[Theorem~3]{ghs}
gives $2-2/m$ at decisiveness zero. Their Section~5 asks whether one
can stay strictly below $2+\alpha$ as $m$ grows. Our bound answers
this question at $\alpha=0$. Taking the better guarantee gives
$\min\{2-2/m,7/4\}$ and a strict improvement for $m>8$. Their
randomized lower bound tends to $3/2$ at decisiveness
zero~\cite[Theorem~5]{ghs}. The deterministic PluralityMatching rule of~\cite{ghs}
gives two. Proposition~\ref{min:det} shows this is the best uniform
deterministic factor even for peer selection and Min-Cut.

\lead{Maximum cut}
Independent fair coins give a factor of two without any rankings.
Our algorithm reads only two rows in expectation and obtains at least
$42/65$ of the maximum cut weight (Theorem~\ref{max:upper}). Its
distortion $65/42$ is sharp for this algorithm. Even a rule given
the entire order of the edge lengths has distortion at least $3/2$
on points on a line (Theorem~\ref{max:lower}). The gap between these
bounds is $1/21$.

\subsection{How the rankings enter the proofs}

For spanning trees the difficulty is local. A component may have a
cheap way out even as the scan is about to connect it by an expensive
edge. We follow paths in a comparison tree and measure the gaps that
keep a sequence of successively shorter steps inside the component.
The accounting has to survive many merges. Section~\ref{mst:sec}
gives the simpler analysis first, and Appendix~\ref{mst:app:refinement}
sharpens it to the stated constant.

For minimum cut the obstacle is that different sites can be optimal
in different metrics with the same rankings. We let an adversary mix
these metrics, together with their optimal sites. In each row we
measure how much farther a candidate lies than the adversary's
chosen site. These excess distances remain ordered along the row
after averaging, even though the chosen site changes. A bound on the
area under a staircase of scores shows that some fixed candidate
performs well against the mixture. Linear programming then produces
a single lottery for the whole profile (Section~\ref{min:sec}).

For maximum cut a single row tells us which sites are far from the
pivot, but two sites far from the pivot could also be far from each
other. We partition the row into four rank intervals and use them
both to bias the cut and to choose the next pivot in a random walk.
A potential measures the possible loss from stopping at the current
row. Its expected change vanishes under the stationary distribution.
The remaining inequality involves just eight groups, one for each
rank interval on each side of the comparison cut
(Section~\ref{max:sec}). Appendix~\ref{max:appendix} gives the
analytic and computer-assisted parts of this comparison.

\subsection{Related work}

Procaccia and Rosenschein~\cite{pr} introduced distortion in voting
(see the survey~\cite{survey}). Anshelevich and Postl~\cite{ap}
introduced $\alpha$-decisiveness, which bounds a voter's distance
to a favorite by $\alpha$ times the distance to a second choice.
At $\alpha=0$, a uniform improvement over two requires both
information beyond plurality scores and the ability to select a
candidate with no first choices~\cite[Theorems~4 and~6]{ghs}.
Cembrano and Shahkarami~\cite{peer} study peer selection, including
committees and metrics on the line.

The cancellation used in our Max-Cut analysis has a parallel in
the stable lotteries of Cai et al.~\cite[Proposition~2]{stable}.
There the distribution is unchanged when a random voter picks a
favorite among several independent samples from it. Here a pivot
drawn from the stationary law can be replaced by a vertex sampled
according to its rank in that pivot's row.

Ordinal graph problems include matching and
clustering~\cite{as,clustering} and maximum-weight subgraphs~\cite{aa}.
Burkhardt et al.~\cite[Section~6]{clustering} ask about the tradeoff
between distortion and numerical queries for metric Max-Cut. Our
algorithm uses no numerical queries. The factor two for spanning
trees in~\cite{aa} concerns maximizing weight. In one-sided matching,
where agents rank items, known distortion bounds range from a
logarithmic lower bound~\cite{acr} to a sublinear upper bound~\cite{chhhr}.

Pulyassary~\cite[Appendix B.1]{pulyassary} proved an $n/2$ bound for
undominated-edge selection. Ghassemi et al.~\cite{gss} proved exact
MST recovery on tree metrics with hidden branching vertices, a
$2^{O(D)}$ bound in doubling dimension $D$, and a deterministic lower
bound approaching $3/2$. With fewer than $n$ extra comparisons they
achieve $2\log_2^*n-1$. Our Steiner tree comparison follows Kou,
Markowsky and Berman~\cite{kmb}. Work on estimating the Steiner
optimum~\cite{ckt,mrtv} uses numerical distance queries. Here we
construct a feasible tree from local rankings.

\lead{Earlier version}
The first version of this paper,
\emph{Constant Distortion for Ordinal Minimum Spanning Trees}
(\href{https://arxiv.org/abs/2612.31472v1}{arXiv:2612.31472v1}),
contains the spanning tree and Steiner tree results. This version
adds both cut problems and the voting and peer selection results.

\lead{Formal verification}
The Lean verification of the three main upper bounds is available at
\mbox{\url{https://github.com/mo-ma/ordinal-graph-optimization-formalization}}.
It includes the $0$-decisive voting theorem and its corollaries,
the geometric and fixed-priority results for spanning trees, and the
two lower bounds in Section~\ref{max:line}. The finite certificate
for Maximum Cut uses native evaluation. We analyze the running times
and the expected number of rankings read separately in the paper.

\section{The ordinal model}\label{sec:model}

Let $V$ be a set of $n\ge2$ sites. The complete graph on $V$ has edge
weights given by an unknown metric $d$. Site $i$ reports a total order
$\prec_i$ of $V\setminus\{i\}$, called its \emph{row}. A metric is
\emph{compatible} with the profile of rows if
\[
             j\prec_i k\quad\Longrightarrow\quad d(i,j)\le d(i,k).
\]
Sites can break ties independently. We assume the profile is compatible
with at least one metric. Where specified, we allow a pseudometric,
so distinct sites may also have distance zero. An ordinal algorithm
sees only the profile. In particular, two disjoint edges need not be
comparable. An algorithm may still infer comparisons by transitivity.

For an edge set $F$ let $d(F)=\sum_{ij\in F}d(i,j)$. A spanning tree
has cost $d(T)$. A cut is an unordered partition into two nonempty
sides $S,V\setminus S$, with weight
\[
                 w_d(S)=\sum_{i\in S}\sum_{j\notin S}d(i,j).
\]
There is no restriction on the sizes of the two sides. Each edge
contributes once. Write $\mst_d$, $\operatorname{MinCut}_d$ and
$\operatorname{MaxCut}_d$ for the minimum tree cost, minimum cut weight
and maximum cut weight, respectively.

An algorithm of distortion at most $D$ must meet the corresponding
inequality
\[
 \E d(T)\le D\,\mst_d,\qquad
 \E w_d(S)\le D\,\operatorname{MinCut}_d,\qquad
 \E w_d(S)\ge \operatorname{MaxCut}_d/D
\]
for every profile and every compatible metric. A single distribution
over outputs must work for all these metrics. The metric is fixed
before the algorithm draws its random bits. This formulation also
covers zero optima. Our lower bounds on uniform distortion allow the
number of sites to grow.

\section{Minimum spanning trees}\label{mst:sec}

Call a total order of all unordered pairs \emph{legal} for $d$ if the
shorter of any two incident edges of unequal length comes first.
\emph{Ordinal Kruskal} scans a legal order, accepting an edge exactly
when it joins two components. The choice between $ac$ and $bd$
in Section~\ref{sec:example} is one decision that a legal order can
resolve either way.

Ghassemi, Seddighin and Seddighin~\cite[Theorem~2]{gss} proved an
$O(\log\log n)$ bound for ordinal Kruskal. Our constant bound holds
for every legal order and every comparison tree.

\begin{theorem}[Ordinal Kruskal in general metrics]\label{mst:thm:main}
Let $d$ be a pseudometric of diameter $\Delta$ on $V$. For any
legal order, the spanning tree $T$ returned by ordinal Kruskal
satisfies, for every spanning tree $S$ on $V$,
\[
                 d(T)\le 5.63255\,d(S)-2.30649\,\Delta .
\]
\end{theorem}

We first construct one order from the rankings that is legal for every
compatible pseudometric. Section~\ref{mst:sec:simple} proves a factor below
seven. The sharper analysis of exactly the same scan appears in
Appendix~\ref{mst:app:refinement}, where Theorem~\ref{mst:thm:sharp} implies
Theorem~\ref{mst:thm:main}.

\subsection{Computing a legal order}\label{mst:sec:model}
Use the following implementation of~\cite[Algorithm~1]{gss}.
\begin{enumerate}[leftmargin=*,label=\arabic*.]
\item Make a directed graph with one vertex for every unordered pair.
For each row, insert an arc from each pair to the next pair in that row.
\item Contract the strongly connected components and topologically sort
the resulting graph. Expand each component in any fixed order.
\item Run Kruskal's algorithm~\cite{kruskal} on this list, accepting
a pair if and only if it joins two different components of the forest.
\end{enumerate}
An arc gives a weak inequality. Thus pairs on a directed cycle
must have the same length in every compatible pseudometric. If $d(x,y)<d(x,z)$,
there is a directed path from $xy$ to $xz$ and no path back. The resulting
order is therefore legal. The scan processes every edge, so its accepted forest
connects all sites. Fixing the sorting choices from the profile alone
therefore gives a single spanning tree for all compatible distances.
Using consecutive arcs preserves the transitive closure of the comparisons.
The graph has $O(n^2)$ vertices and arcs. With standard disjoint-set
operations the algorithm runs in $O(n^2\alpha(n))$ time, where
$\alpha$ denotes the inverse Ackermann function.

\subsubsection{Decreasing walks and connectivity}
The endpoints of every processed edge are connected from then on,
even when the edge was rejected. For instance, if $xv$ precedes $vw$
and $vw$ precedes $wy$, connectivity information passes through all
three pairs even if only one of them is accepted. We use the following
form of the decreasing-walk observation in~\cite{gss}.

\begin{lemma}\label{mst:lem:labels}
Immediately before accepting an edge of length $g$, let $C$ be
either component it joins and let $x$ be the endpoint in $C$.
There are nonnegative labels $b_i$ on all sites, with $b_x=g$,
such that
\begin{align*}
 u\notin C&\ \Longrightarrow\
       d(x,u)\ge g,\quad b_u=0,\quad b_i\le d(i,u)\text{ for every }i,\\
 d(x,i)<g&\ \Longrightarrow\ b_i\ge d(x,i),\\
 b_j<d(i,j)&\ \Longrightarrow\ b_i\le d(i,j).
\end{align*}
\end{lemma}
\begin{proof}
No pair across the cut of $C$ has been processed. In particular,
each site outside $C$ is at distance at least $g$ from $x$. On any
walk starting at $x$ with a first step shorter than $g$ and with
strictly decreasing step lengths, every step precedes the edge
under consideration. The whole walk lies inside $C$.

For $i\ne x$ let $b_i$ be the maximum possible last step on
such a walk ending at $i$, or zero if none exists. The maximum
exists because the set of pair lengths is finite. Put $b_x=g$.
A step from $i$ of length less than $b_i$ can be appended to a
witnessing walk, or taken as the first step if $i=x$. Hence it
cannot reach the exterior, and its length is at most the label
at its destination. This gives all three assertions.
\end{proof}

The comparison tree $S$ used below is a reference for the analysis.
The algorithm has no access to $S$, the labels or the numerical
length of an accepted edge. We call this last quantity its
\emph{merge price}.

\subsection{How gaps in the comparison tree pay for merges}\label{mst:sec:intuition}

Suppose ordinal Kruskal is about to accept an edge $xy$ of length $g$.
No cheaper edge from $x$ leaves its current component $C$. But a much
cheaper edge might leave $C$ from another site. Why can we afford $g$?

Lemma~\ref{mst:lem:labels} certifies that a walk from $x$ with strictly
decreasing step lengths and a first step shorter than $g$ stays in $C$.
Ghassemi et al.~\cite[Lemmas~5 and~6]{gss} use this observation to count
accepted edges above each threshold. We use it to charge each merge
to gaps along paths in the comparison tree $S$, tracking how those gaps change as
components merge.

\lead{Why squared gaps appear}
Consider a path in $S$ through $x$ with sites outside $C$ on both
sides. For now suppose distances along the path agree with the metric,
so we can place the sites on a line. A gap of width $w_e$ can force a
step to fall short by as much as
$w_e$, over a range of targets of width $w_e$. This gives the square.

Fix consecutive sites $\ell<p$ with $w_e=p-\ell$. Imagine walking left
from a site to the right of $p$. If repeating the previous step length
would take us to $t\in(\ell,p)$, the farthest we can go with a shorter
step is $p$. The shortfall is $D(t)=p-t$.

Keep both sites fixed and slide $t$ from $\ell$ to $p$. At $t=\ell+s$
the shortfall is $w_e-s$, so it falls linearly from $w_e$ to zero.
The triangle under the graph has area $w_e^2/2$.

Equivalently, consider the \emph{empty windows} $(t,v)$, open
intervals containing no site. For fixed $t$ in the gap, $v$ ranges
from $t$ to $p$, a range of length $D(t)$. Thus these windows occupy
area $w_e^2/2$ in the plane of endpoint pairs $(t,v)$.

\lead{How gaps bound the price}
Let $a$ be the first site outside $C$ to the left of $x$. We show
that $\sum_e w_e^2\ge g^2/4$ on the path from $a$ to $x$.

Use the labels of Lemma~\ref{mst:lem:labels}. A step of length
$s<b_p$ from $p$ to $r$ gives $b_r\ge s$. Every site outside $C$
has label zero.

We also consider windows that may contain sites. Call $(u,v)$ in
$[a,x]$ \emph{admissible} if every site $r$ inside has $b_r\ge v-r$.
We have $x-a\ge g$. Every window in $[x-g,x]$ is admissible, since
a direct step from $x$ gives $b_r\ge x-r\ge v-r$. Admissible windows
crossing the midpoint $m=x-g/2$ thus occupy area at least $g^2/4$.
We can choose $u$ anywhere in the left half and $v$ anywhere in the right.

For admissible windows starting at $t$, let $P(t)$ measure the range
of right endpoints. Define $Q(t)$ similarly for windows ending at $t$.
Integrating $P-Q$ from $a$ to $m$ gives the crossing area. Each window
wholly to the left counts once at its start and once with opposite sign
at its end.

Fix $t\in(\ell,p)$. A window starting at $t$ cannot extend past
$p+b_p$. Also $p-b_p\ge a$ since $b_a=0$. Every $u$ with
$p-b_p\le u<t$ gives an admissible window $(u,t)$, since stepping
from $p$ to any interior site $r$ gives $b_r\ge p-r\ge t-r$.

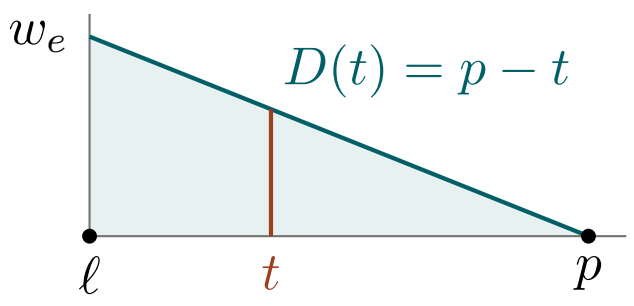
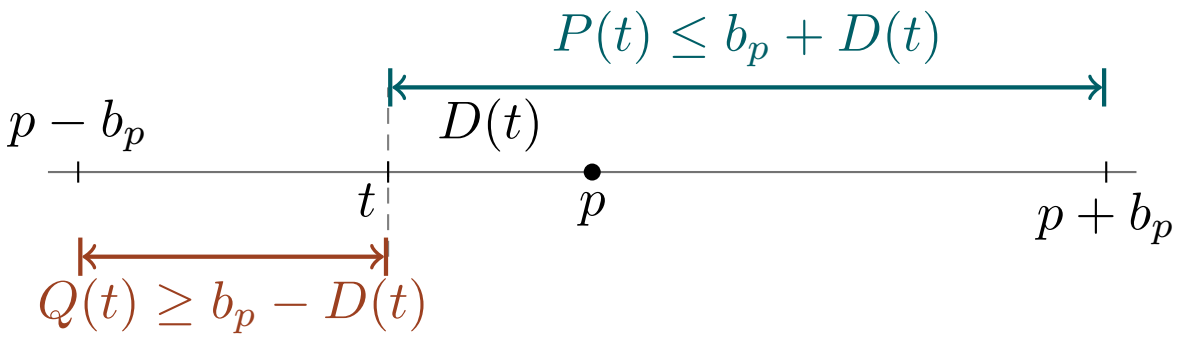
\begin{center}
\begin{tikzpicture}[x=1cm,y=1cm,font=\small]
  \begin{scope}
    \fill[sea!9] (0,0)--(0,1.32)--(3.3,0)--cycle;
    \draw[black!55] (0,1.47)--(0,0)--(3.55,0);
    \draw[sea,thick] (0,1.32)--(3.3,0);
    \draw[rust,thick] (1.2,0)--(1.2,.84);
    \node[left] at (0,1.32) {$w_e$};
    \node[above right,inner sep=2pt,sea] at (1.2,.84) {$D(t)=p-t$};
    \node[below] at (0,0) {$\ell$};
    \node[below,rust] at (1.2,0) {$t$};
    \node[below] at (3.3,0) {$p$};
    \fill (0,0) circle (1.4pt) (3.3,0) circle (1.4pt);
  \end{scope}
  \begin{scope}[xshift=9cm,yshift=.53cm]
    \draw[black!55] (-3.6,0)--(3.6,0);
    \draw[black!50,densely dashed] (-1.35,-.56)--(-1.35,.56);
    \draw[sea,thick,|<->|] (-1.35,.56)--(3.4,.56)
      node[midway,above] {$P(t)\le b_p+D(t)$};
    \draw[rust,thick,|<->|] (-3.4,-.56)--(-1.35,-.56)
      node[midway,below] {$Q(t)\ge b_p-D(t)$};
    \foreach \s in {-3.4,3.4,-1.35}{\draw (\s,-.07)--(\s,.07);}
    \fill (0,0) circle (1.6pt);
    \node[above] at (-3.4,0) {$p-b_p$};
    \node[below left,inner sep=2pt] at (-1.35,0) {$t$};
    \node[above] at (-.675,0) {$D(t)$};
    \node[below] at (0,0) {$p$};
    \node[below] at (3.4,0) {$p+b_p$};
  \end{scope}
\end{tikzpicture}
\end{center}

Subtracting cancels $b_p$ and leaves twice the shortfall, so
$P(t)-Q(t)\le 2D(t)$. Since $D(t)\ge0$, we can extend its integral
to $x$ and count whole gaps even if $m$ cuts one in two. Thus
\[
  \frac{g^2}{4}\le\int_a^m\!\bigl(P(t)-Q(t)\bigr)\dd t
    \le 2\int_a^m\!D(t)\dd t
    \le 2\int_a^x\!D(t)\dd t=\sum_e w_e^2 .
\]

\lead{From points to intervals}
If a shortcut makes $d(p,r)<p-r$, a step from $p$ gives only
$b_r\ge d(p,r)$. To accommodate shortcuts, we represent each site
by an \emph{interval}, initially a point. For sites $i,j$ in path
order, the span from the left endpoint of $i$ to the right endpoint
of $j$ must remain an upper bound on $d(i,j)$.

Suppose we move the right end of a shortcut and everything beyond it
to the left by $\delta$. Moving an intervening site with it might
bring that site too close to the left end. Leaving it fixed might bring
it too close to the right end. We therefore extend its interval to the
left by $\delta$, preserving both bounds.

We can still measure gaps by the area of empty windows. A window
now counts as empty if it contains no \emph{entire} site interval.

\lead{A bound for the whole run}
A \emph{run} is a maximal stretch of a path in one component. We want
a bound on $g$ that works whichever site in the run serves as $x$.
On the line each side of $x$ supplies at least $g^2/8$ in empty area.
Thus four times the total area is at least $g^2$. Since each side
supplies at least half the required amount, we can cap the contribution
of either boundary gap at $g^2/2$.

Let $E$ bound four times the interior empty area and let $L,R$ be
the boundary lengths. On a path without branches, the \emph{height}
$h$ is the largest price $s$ satisfying
\[
             s^2\le E+2\min(L,s/2)^2+2\min(R,s/2)^2 .
\]
The test uses at most $s/2$ of either boundary gap, leaving the rest
for later merges.

\lead{When to shorten}
A shortening of size $\delta$ at distance $k$ adds at most
$k\delta+\delta^2/2$ to the empty area. Section~\ref{mst:sec:simple}
uses only shortcuts with $k\le h$, so raising $h$ by $O(\delta)$
suffices. If $h<g$, choose $s\in(h,g]$ with no distance strictly
between $h$ and $s$. All shortcuts shorter than $s$ have been
accounted for, so the interval argument makes $s$ pass the test,
contradicting maximality.

\lead{From runs to components}
Root $S$ at one end of a diameter and take the path to the other.
Recurse on each attached subtree, taking a path from the attachment
to a farthest site. A run is live until it joins the component of
its path's first site. If the run at $x$ is no longer live, move to
that first site within $C$ and repeat. The last path we leave, if any, was chosen
for a subtree containing $x$, so its endpoint distance bounds the entire
displacement. Accounting for this displacement and any missing boundary
gives a live run of height at least $g$ in each merging component
that avoids the root.

\lead{Paying for all merges}
Each component avoiding the root gets its largest live height as
credit. Pooling the runs frees the smaller credit to pay $g$.
If one side contains the root, the other pays.

Joining adjacent runs can raise the maximum. The squares help again.
If heights $p\ge q$ combine into $\sqrt{p^2+q^2}$, the maximum rises
by at most $(\sqrt2-1)q$ while the sum falls by at least $(2-\sqrt2)q$.
We reserve a fraction of the sum for this increase and a multiple of
the unused boundary lengths for when those gaps become internal.

Since the paths partition $S$, the initial credits and reserves total $O(d(S))$.
Only shortenings can increase this total, by $O(\delta)$ each.
The total shortening is at most $d(S)$, so all merges together cost $O(d(S))$.

\subsection{A direct proof of a factor below seven}\label{mst:sec:simple}

\begin{theorem}\label{mst:thm:seven}
Let $T$ be the tree returned by Kruskal in any full order respecting
strict incident comparisons. For every comparison tree $S$ on the same
sites, write $G=d(T)$, $M=d(S)$ and $\Delta=\max_{x,y}d(x,y)$.
Then, with $a=1+1/\sqrt{2}$,
\[
                 G\le \left(1+\tfrac72 a\right)M-2a\Delta .
\]
In particular, the distortion of ordinal Kruskal is at most
$1+\tfrac72 a<7$.
\end{theorem}

Consider a merge at an edge of length $g$. By Lemma~\ref{mst:lem:labels},
each of its two components contains a site from which even a decreasing
walk starting below $g$ cannot escape. We will measure how large such
a threshold can be using the edges of $S$.

The difficulty is that one component can occupy many disconnected pieces
of $S$. We partition $S$ into paths and assign a \emph{height} to each
maximal stretch of a path in one component. The key geometric fact is
that on each side of a merge some stretch has height at least $g$, with
one exception for a component containing a fixed root. This gives a
simple way to pay for the merge. When two lists of heights are combined,
the sum of their maxima drops by the smaller maximum. A second term in
the potential handles changes to the stretches themselves.

We may assume $\Delta>0$, since otherwise all costs vanish. Only the
analysis uses the metric and the comparison tree.

\subsubsection{Chain decomposition and representatives}

Root $S$ at an endpoint of a diameter. Use the path to the other
endpoint as the first \emph{chain}, directed away from the root.
For each remaining subtree attached at a site $v$ on this chain,
take the path from $v$ to a site in that subtree farthest from $v$
in the metric $d$. Recurse on the subtrees hanging from each new chain.
Choose a site beyond $v$ even if all the distances are zero.
The chains partition the edges of $S$. A chain with top $q$ and
endpoint distance $D$ satisfies $d(q,x)\le D$ for every site $x$ of
the subtree for which it was chosen. This also holds on the first
chain by the choice of a diameter. Write $B$ for the sum of the
distances $D$ and $A$ for the sum of the lengths of the first edges
of the chains. Then $\Delta\le B\le M$.

Each nonroot site has one occurrence on a chain that owns its incoming
tree edge. At this occurrence $i$ put $H_i$ equal to the largest
endpoint distance of a chain starting there, or zero if none starts
there. A copy at the top of a chain is a separate occurrence.
The $H_i$ are fixed, and $\sum_i H_i\le B-\Delta$.

\lead{Runs}
On a chain a \emph{run} is a maximal consecutive list of sites of
one current Kruskal component. An occurrence is \emph{live} while its
site is outside the component of the chain top $q$. In particular the
top itself starts retired. A run is entirely live or entirely retired.
At a merge, first retire the runs that join the component of their
chain top. Then concatenate adjacent live runs that now belong to
the same component, one comparison edge at a time. Retired occurrences
stay on the chain and continue to separate neighboring live runs.

\begin{lemma}\label{mst:lem:project}
Immediately before a merge at price $g$, let $C$ be either incident
component avoiding the root and $x$ its endpoint of the selected edge.
There is a representative $v$ in a live run of $C$ on a chain of top
$q$ and endpoint distance $D$ such that
\begin{equation}\label{mst:eq:projection}
         \sigma=d(x,v)\le H_v,\qquad g\le d(x,q)\le D .
\end{equation}
\end{lemma}
\begin{proof}
Start at the owner occurrence of $x$. At a retired occurrence, move
to the owner occurrence of its chain top. Each move goes strictly
toward the root and stays in $C$, so it can never reach the root.
At the final live occurrence $v$, either $x=v$ or $x$ lies in the
subtree of the chain used in the last move. The choice of that chain
gives $d(x,v)\le H_v$. The final chain was chosen for a subtree
containing $x$ as well, so $d(q,x)\le D$. Its top $q$ lies outside
$C$, giving the remaining inequality by Lemma~\ref{mst:lem:labels}.
\end{proof}

\subsubsection{Shortening operations}\label{mst:sec:sweep}

A chain starts as a line with one point per occurrence, at cumulative
distance along its edges. Metric shortcuts can make the line much
shorter. When we bring two points closer, we give the intervening
sites intervals, preserving an upper bound on every pairwise distance.

Write $[\ell_i,r_i]$ for the interval of site $i$, initially a singleton,
and $W_i=r_i-\ell_i$. Keep an ordered list of retained sites, initially
the whole chain. A site removed from this list still has an interval
and can serve as a representative in Lemma~\ref{mst:lem:project}. Retention
concerns the geometry, while retirement concerns the Kruskal components.

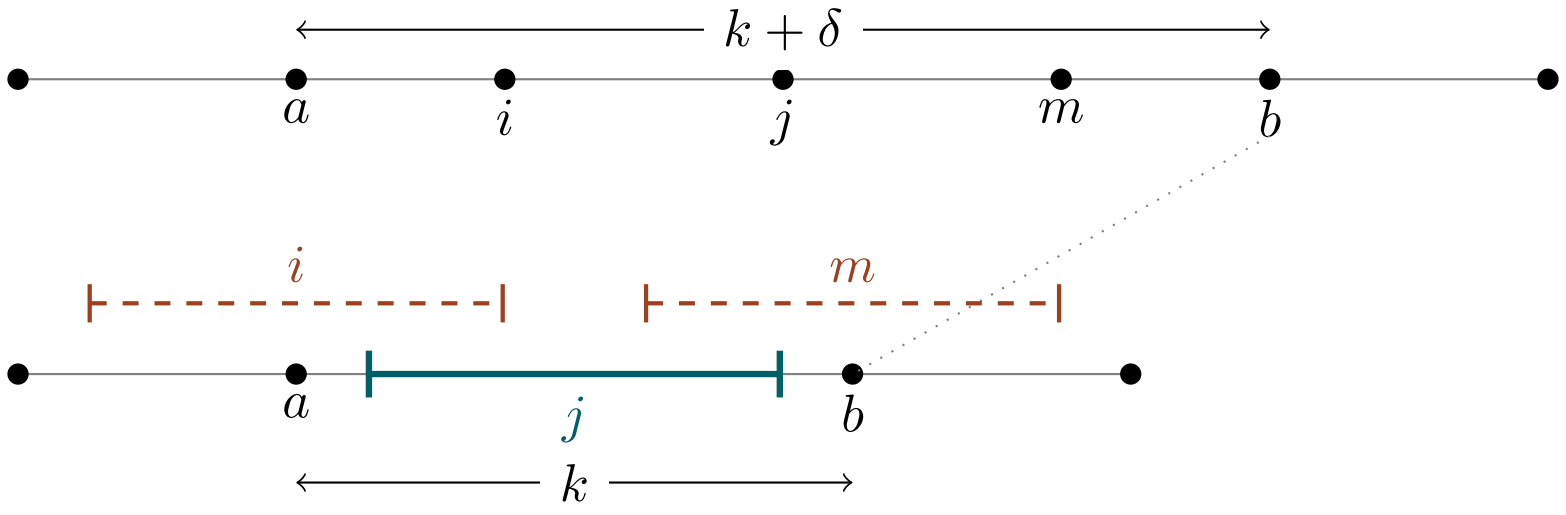
\begin{figure}[tbp]
\centering
\begin{tikzpicture}[x=.92cm,y=.78cm,font=\small]
\draw[gray] (0,0)--(11,0) (0,-2.5)--(8,-2.5);
\foreach \x in {0,2,3.5,5.5,7.5,9,11}
  \fill (\x,0) circle (2pt);
\foreach \x/\txt in {2/a,3.5/i,5.5/j,7.5/m,9/b}
  \node[below] at (\x,0) {$\txt$};
\foreach \x in {0,2,6,8} \fill (\x,-2.5) circle (2pt);
\node[below] at (2,-2.5) {$a$};
\node[below] at (6,-2.5) {$b$};
\draw[gray,dotted] (9,-.48)--(6,-2.5);
\draw[sea,very thick,|-|] (2.5,-2.5)--(5.5,-2.5)
  node[midway,below] {$j$};
\draw[rust,thick,dashed,|-|] (.5,-1.9)--(3.5,-1.9)
  node[midway,above] {$i$};
\draw[rust,thick,dashed,|-|] (4.5,-1.9)--(7.5,-1.9)
  node[midway,above] {$m$};
\draw[<->] (2,.42)--(9,.42) node[fill=white,midway] {$k+\delta$};
\draw[<->] (2,-3.42)--(6,-3.42) node[fill=white,midway] {$k$};
\end{tikzpicture}
\caption{A shortening of size $\delta=3$ with $k=4$. Each of the
three interior sites acquires width three. Only $j$ remains on
the retained list among them. The dashed intervals of $i$ and $m$
contain the singletons of $a$ and $b$, respectively.}
\label{mst:fig:simple-shortening}
\end{figure}

Two retained sites $i<j$ in the same live run have a \emph{violation}
if their inner gap exceeds their distance. For a violating pair $a,b$
write
\[
            k=d(a,b),\qquad \delta=\ell_b-r_a-k>0 .
\]
To shorten the run, subtract $\delta$ from every $\ell_i$ with $i>a$
and from every $r_i$ with $i\ge b$, along the entire chain. Remove from
the retained list any $a<i<b$ whose new left endpoint falls below
$\ell_a$ or whose new right endpoint exceeds the new $r_b$.
Figure~\ref{mst:fig:simple-shortening} illustrates the update. We will specify
which violations to use after bounding the cost of one shortening.

\begin{lemma}\label{mst:lem:geometry}
The retained left endpoints and the retained right endpoints each
remain nondecreasing. For all original occurrences,
\[
 d(i,j)\le r_j-\ell_i\quad(i\le j),\qquad
 W_i=\sum_{a<i<b}\delta ,
\]
where the sum is over previous shortenings. There are only finitely
many shortenings, of total size at most $M-B$.
\end{lemma}
\begin{proof}
The left and right endpoint lists can lose monotonicity only at $a$
and $b$, respectively. Each removed interval contains the new interval
of $a$ or $b$, and the remaining lists are ordered. The width formula
follows from the two shifts. An outer span $r_j-\ell_i$ decreases
only if $i\le a<b\le j$. In that case, using the old coordinates,
\[
 d(i,j)\le (r_a-\ell_i)+k+(r_j-\ell_b)=r_j-\ell_i-\delta .
\]
This proves the bound by induction, including for removed sites.
Both endpoints of the chain remain singletons. Their separation drops
by $\delta$ and stays at least $D$, proving the total size bound.
Finally, every inner gap $\ell_j-r_i$ with $i<j$ is nonincreasing.
The chosen gap becomes $k$, so the same pair cannot be used again.
\end{proof}

\lead{Empty windows}
The endpoints of each live run and their immediate exterior neighbors
are retained singletons, separated at each boundary by the original
edge length. Indeed, a shortening across a current boundary would
require the sites on its two sides to have belonged to the same
component earlier. Once joined, they could never separate.

Translate the two ends of a run to $0$ and $P$. Call $[y,z]$ an empty
window if it contains no entire retained interval. Let $\area$ be the
area of pairs $0\le y<z\le P$ giving empty windows. With only singleton
sites, this is half the sum of squared gaps. More generally,
concatenating runs across a step of length $w$ adds $w^2/2$ to the
sum of their areas, since no empty window spans either bordering
singleton.

\begin{lemma}\label{mst:lem:growth}
A shortening increases $\area$ by at most $k\delta+\delta^2/2$.
\end{lemma}
\begin{proof}
For $0\le y<P$ set $R(y)=\min\{r_i:\ell_i>y\}$ over retained sites
and $D(y)=R(y)-y$. Up to boundary sets of measure zero, $D(y)$ is the
range of right endpoints of empty windows starting at $y$. Thus
$\area=\int_0^P D(y)\dd y$.

Use primes for the shortened run. Removing an interval containing
another retained interval does not affect emptiness. For $y<\ell_a$
the old minimum can be attained at or before $a$, so $D'(y)\le D(y)$.
For $\ell_a\le y<P-\delta$, use a minimizing interval at $y+\delta$.
Its new left endpoint exceeds $y$ and its right endpoint does not
increase. Thus $D'(y)\le D(y+\delta)+\delta$. For $y\ge\ell_b-\delta$
the minimizing interval is beyond $b$ and translates by $\delta$,
so $D'(y)\le D(y+\delta)$. Integrating yields
\[
 \area'-\area\le \delta(\ell_b-\delta-\ell_a)
             -\int_{\ell_a}^{\ell_a+\delta}D(y)\dd y
          \le k\delta+\delta^2/2 ,
\]
using $R(y)\ge r_a$ on the interval of integration.
\end{proof}

\subsubsection{From area to height}\label{mst:sec:height}

Every live run has a left exterior neighbor since the chain top is
retired. Let $L$ and $R$ denote the weights of the comparison edges
leading to its left and right exterior neighbors. If the run reaches
the bottom of its chain, use $R=D/2$. In a run supplied by
Lemma~\ref{mst:lem:project}, this virtual end has weight at least $g/2$.

Each run carries a number $E$, its \emph{energy}, initially zero.
When concatenating two runs across a step of length $w$, add their
energies and $2w^2$. Define
\begin{align}
 H&=\max_{i\text{ in the run}}H_i,\qquad U=E+4H^2, \notag\\
 h&=\max\{s\ge0:s^2\le U+2\min(L,s/2)^2+2\min(R,s/2)^2\}.
 \label{mst:eq:height}
\end{align}
The maximum for $H$ includes removed sites. In the test for height
$h$, each end supplies at most half the required squared height.
The energy will cover four times the area inside the run.

For fixed ends put
\[
 J_0(s)=s^2-2\min(L,s/2)^2-2\min(R,s/2)^2,\qquad
 Y(s)=s+(L-s/2)_++(R-s/2)_+ ,
\]
where $z_+=\max(z,0)$. Both functions are constant up to
$2\min(L,R)$ and then increase strictly to infinity. In particular,
$J_0(h)=U$. On the increasing part $Y$ has slope $1/2$ or $1$, and
on each smooth piece $J_0'(s)=2sY'(s)$.

\lead{When to shorten}
Within each live run, take any violation with $k\le h$ and apply
the shortening above. Replace $h$ by the unique $h'\ge h$ such that
\[
                   Y(h')=Y(h)+2\delta ,
\]
and set $E'=J_0(h')-4H^2$. This choice makes the cost of the
operation in our potential proportional to $\delta$. Exhaust the
eligible violations initially and after the retirements and
concatenations of each merge. Lemma~\ref{mst:lem:geometry} ensures
termination.

\begin{lemma}\label{mst:lem:energy}
Every live run satisfies
\[
                 E\ge4\area,\qquad h\ge 2H_i+2W_i
                      \quad\text{for every site $i$ in the run}.
\]
\end{lemma}
\begin{proof}
At initialization $\area=W_i=0$ and $h^2\ge U$. At a concatenation
the energy increment $2w^2$ is four times the extra area. The new $U$
is at least either old $U$ plus $2w^2$. This covers the contribution
of the disappearing end in~\eqref{mst:eq:height}, so the height cannot
fall below either old height.

During a shortening write $Y(h(t))=Y(h)+2t$ for $0\le t\le\delta$
using the increasing part of $Y$. Then $h(t)\ge h+2t$, and
\[
 E'-E=\int_0^\delta 4h(t)\dd t
       \ge 4h\delta+4\delta^2
       \ge 4(k\delta+\delta^2/2).
\]
This covers the increase of four times the area by
Lemma~\ref{mst:lem:growth}. Each width increases by at most $\delta$,
while $h'-h\ge2\delta$.
\end{proof}

\subsubsection{Certifying the cost of a merge}

The next lemma is the geometric step. Starting at an exterior neighbor
with label zero, we inspect one side of a run up to a prescribed
coordinate. The labels force empty windows of large total area.
We will apply this estimate once from each side.

\begin{lemma}[One arm]\label{mst:lem:arm}
Let $t>0$. Suppose sites $0,\ldots,m$ have intervals $[\ell_i,r_i]$
with nondecreasing left and right endpoints, $\ell_0=r_0$, and
$d(i,j)\le r_j-\ell_i$ whenever $i<j$. Suppose also that
\[
        0<i<j,\quad d(i,j)<t
        \quad\Longrightarrow\quad \ell_j-r_i\le d(i,j).
\]
Let $c_i\ge0$ be labels with $c_0=0$, $c_i\le d(0,i)$, and
$c_j<d(i,j)\Rightarrow c_i\le d(i,j)$ for every $i,j$.
If $A_0\ge\ell_0$ and
\[
       \ell_i>A_0,\quad r_i<A_0+t/2
       \quad\Longrightarrow\quad r_i+c_i\ge A_0+t ,
\]
the area of empty windows in $[\ell_0,A_0+t/2]$ is at least $t^2/8$.
The right cutoff may lie beyond the last interval.
\end{lemma}
\begin{proof}
Translate $A_0$ to zero and write $l=\ell_0\le0$.
It suffices to keep intervals with $r_i<t/2$, since the others
affect at most a boundary set of windows. We may cap the labels
at $t$. This preserves the last hypothesis since $\ell_i>0$ implies
$r_i>0$. It also preserves the implication between labels, since
for distances above $t$ the conclusion holds automatically.

For $l\le z\le t$ define
\[
     F(z)=\max\bigl(\{l\}\cup\{\ell_j:r_j+c_j<z\}\bigr).
\]
The last hypothesis gives $F(z)\le0$. We claim
\begin{equation}\label{mst:eq:simple-label}
                         c_i\le r_i-F(\ell_i).
\end{equation}
For the term $l$ use $c_i\le d(0,i)\le r_i-l$. For any other
term, $0<j<i$ and $r_j+c_j<\ell_i$. If $c_j=t$, then
$r_i-\ell_j>t$. Otherwise $d(j,i)>c_j$, since a distance at most
$c_j$ would violate the inner-gap assumption. Hence
$c_i\le d(j,i)\le r_i-\ell_j$, proving~\eqref{mst:eq:simple-label}.

Consider the region $l\le z\le t$, $F(z)<y<z$. Denote its slice
length at fixed $z$ by $V(z)=z-F(z)$ and at fixed $y$ by $R(y)$.
The two functions have equal integrals on $[l,t]$. We will use the
excess of $V$ over $R$ on the right half of $[0,t]$ to force empty
windows on the left (Figure~\ref{mst:fig:slices}).

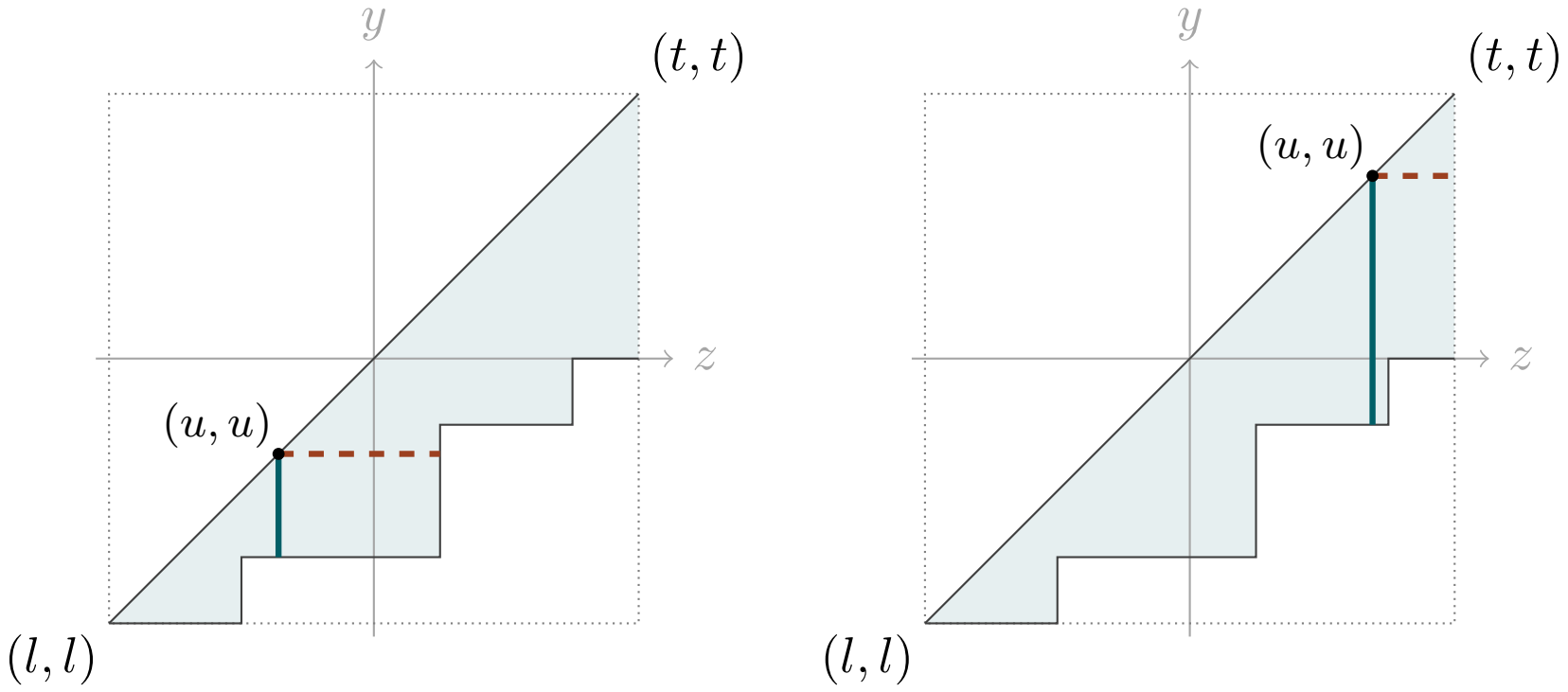
\begin{figure}[tbp]
\centering
\begin{tikzpicture}[x=1.85cm,y=1.85cm,font=\small]
\foreach \shift/\u/\bottom/\endrow in {0/-.36/-.75/.25,5.7/.69/-.25/1}{
\begin{scope}[xshift=\shift cm]
  \fill[sea!10] (-1,-1)--(-.5,-1)--(-.5,-.75)--(.25,-.75)
    --(.25,-.25)--(.75,-.25)--(.75,0)--(1,0)--(1,1)--cycle;
  \draw[black!35,thin,->] (-1.05,0)--(1.13,0) node[right] {$z$};
  \draw[black!35,thin,->] (0,-1.05)--(0,1.13) node[above] {$y$};
  \draw[black!50,densely dotted] (-1,-1)--(-1,1)--(1,1)--(1,-1)--cycle;
  \draw[black!75] (-1,-1)--(1,1);
  \draw[black!75] (-1,-1)--(-.5,-1)--(-.5,-.75)--(.25,-.75)
    --(.25,-.25)--(.75,-.25)--(.75,0)--(1,0);
  \draw[sea,very thick] (\u,\bottom)--(\u,\u);
  \draw[rust,very thick,dashed] (\u,\u)--(\endrow,\u);
  \fill (\u,\u) circle (1.2pt) node[above left,inner sep=1pt] {\footnotesize $(u,u)$};
  \node[below left,inner sep=2pt] at (-1,-1) {$(l,l)$};
  \node[above right,inner sep=2pt] at (1,1) {$(t,t)$};
\end{scope}
}
\end{tikzpicture}
\caption{Slices between $y=F(z)$ and the diagonal. The solid vertical
segment has length $V(u)$ and the dashed horizontal segment has
length $R(u)$. On the right, $u>t/2$ forces $V(u)-R(u)\ge 2u-t$.
On the left, $R(u)-V(u)$ is at most twice the range of empty windows
starting at $u$.}
\label{mst:fig:slices}
\end{figure}

For $l<y<t/2$ put
\[
 D(y)=\min\bigl(\{t/2\}\cup\{r_i:\ell_i>y\}\bigr)-y .
\]
This is the length of the range of empty windows starting at $y$.
We claim $R(y)-V(y)\le2D(y)$. If a site $i$ realizes the minimum,
every point on this row has $z\le r_i+c_i$, for otherwise
$F(z)\ge\ell_i>y$. Monotonicity and~\eqref{mst:eq:simple-label} give
$c_i\le r_i-F(y)$, so $R(y)\le2r_i-F(y)-y=2D(y)+V(y)$.
If there is no such site, use $R(y)\le t-y$ and $V(y)\ge y$.

For $t/2<y<t$ the same last two bounds give $V(y)-R(y)\ge 2y-t$.
Integrating and using equality of the two slice integrals yields
\[
        2\int_l^{t/2} D(y)\dd y
        \ \ge\ \int_{t/2}^t (2y-t)\dd y=t^2/4 .
\]
\end{proof}

\begin{lemma}[Two arms]\label{mst:lem:two}
Let $x$ have the properties of Lemma~\ref{mst:lem:labels} at threshold
$s>0$ in a component $C$. Let $v$ be a site in a live run of $C$
with $\sigma=d(x,v)$ and $W=W_v+2\sigma<s$. Suppose a missing
end has weight at least $s/2$ and there is no violation at distance
below $s$ in the run. Then
\[
             s^2\le J(s),\qquad
             J(s)=E+2\min(L,s/2)^2+2\min(R,s/2)^2 .
\]
\end{lemma}
\begin{proof}
On the left choose the last retained site $i$ at or before $v$ with
$d(i,x)\ge s$, allowing the exterior neighbor. This neighbor exists
and lies outside $C$. On the right choose the first retained site $j$
at or after $v$ with the same property if one exists, again allowing
the exterior neighbor. Put $A_0=\ell_i$ and, when $j$ exists,
$B_0=r_j$. The outer-span bounds hold even when $v$ was removed, so
\begin{equation}\label{mst:eq:arms}
 r_v-A_0\ge s-\sigma,\qquad B_0-\ell_v\ge s-\sigma,\qquad
 B_0-A_0\ge2s-W .
\end{equation}
The last two inequalities are used only when $j$ exists.

Apply Lemma~\ref{mst:lem:arm} to the left exterior singleton followed
by the retained sites in the run, using $t=s$ and the labels of $x$.
Any retained site $k$ with $\ell_k>A_0$ and $r_k<A_0+s/2$ is after
$i$ and, if $j$ exists, before $j$. Thus $d(x,k)<s$ and
\[
                 r_k-A_0+b_k\ge d(i,k)+d(k,x)\ge s .
\]
This proves the last hypothesis of the lemma. We obtain empty windows
of area at least $s^2/8$ up to $A_0+s/2$. If the right exterior
neighbor exists, reflection gives the same bound starting at $B_0-s/2$.

These two ranges are disjoint by~\eqref{mst:eq:arms}. Each range also
stops before the far end of the run. Indeed, if the last site is $m$
at coordinate $e$, the triangle inequality through $m$ and $v$ gives
\[
 s\le d(i,x)\le(e-A_0)+(e-\ell_v)+\sigma .
\]
As $\ell_v\ge A_0+s-\sigma-W_v$, this gives $e\ge A_0+s-W/2$.
The right-hand estimate follows by reflection.

For each side we need $s^2/2$. An end of weight at least $s/2$
supplies this directly in $J(s)$, including a missing end.
For a lighter end of weight $w$, multiply the window bound by four.
The bordering singleton ensures that windows outside the run use
only the gap of length $w$, contributing at most $2w^2$ after
multiplication. The remaining windows on the two sides together
use at most $4\area\le E$.
\end{proof}

\begin{lemma}\label{mst:lem:certificate}
Immediately before a merge at price $g$, each incident component
avoiding the root has a live run of height at least $g$.
\end{lemma}
\begin{proof}
Use the representative of Lemma~\ref{mst:lem:project}. If its run has
$h<g$, choose $s\in(h,g]$ close enough to $h$ that there is no
violation at distance below $s$ in this run. This is possible by
exhaustion and finiteness. Cap the labels of Lemma~\ref{mst:lem:labels}
at $s$. A missing end has weight $D/2\ge s/2$ and
\[
              W_v+2\sigma\le W_v+2H_v\le h<s
\]
by Lemma~\ref{mst:lem:energy}. Lemma~\ref{mst:lem:two} gives $s^2\le J(s)$,
contradicting the maximality of $h$ in~\eqref{mst:eq:height}.
\end{proof}

\subsubsection{Amortized analysis}

We now combine heights across runs. Recall that
$a=1+1/\sqrt{2}=1/(2-\sqrt{2})$. For a live run put
\[
          l=\min(L,h/2),\qquad r=\min(R,h/2),\qquad
          F=aY(h)=a(L+R+h-l-r).
\]
Taking an empty maximum to be zero, define the potential of a
component $C$ by
\[
 P_C=\sum_{\text{live runs of }C}(F-h)
       +\mathbf 1_{\{\text{root}\notin C\}}
          \max_{\text{live runs of }C}h .
\]
Since $Y(h)\ge h$, all summands are nonnegative. When joining two
components, first combine their lists of runs. If both avoid the
root, the smaller of the two maxima disappears. If one contains
the root, the other maximum disappears. In either case
Lemma~\ref{mst:lem:certificate} gives a drop of at least the merge
price $g$. We account next for the changes to the lists.

\lead{Initialization and retirement}
Temporarily set all $H_i$ to zero at initialization. A singleton then
has $h=2\min(L,R)$ and $Y(h)=L+R$. Each comparison step supplies
two ends except the first step of each chain, which supplies one.
The virtual ends have total weight $B/2$. Thus
\begin{equation}\label{mst:eq:start}
                      \sum_C P_C\le 2aM-aA+aB/2 .
\end{equation}
Retiring a run releases at least $F-h$. To bound this release,
fix the ends. Up to $h=2\max(L,R)$ the slope of $aY(h)-h$
is at most $a/2-1<0$. Beyond that value it is $a-1>0$. Hence
\[
                  F-h\ge2(a-1)\max(L,R).
\]
At the retirement of the last site of each chain this is at least
$(a-1)D$ because of the virtual end. Each such site is initially
live and retires once. The total release is at least $(a-1)B$.

\begin{lemma}\label{mst:lem:cost}
Restoring the attachment heights $H_i$ at initialization increases the
potential by at most $2a(B-\Delta)$. A shortening of size $\delta$
increases it by at most $2a\delta$.
\end{lemma}
\begin{proof}
For a run of increasing height with fixed ends, any increase in the
component maximum is at most the height increase. Thus it suffices to
bound the increase in $F$. At a singleton, raising the attachment
from zero to $H_i$ gives $J_0(h)=4t^2$ at intermediate value $t$.
Using $J_0'(h)=2hY'(h)$ and $h\ge2t$, we get
\[
                    \frac{\dd Y(h)}{\dd t}=\frac{4t}{h}\le 2
\]
on smooth pieces with $t>0$. Integrate and use $\sum H_i\le B-\Delta$.
For a shortening, $Y(h)$ increases by $2\delta$ by construction.
\end{proof}

\begin{lemma}\label{mst:lem:concat}
Concatenating two neighboring live runs of the same component
does not increase its potential.
\end{lemma}
\begin{proof}
Write $p\ge q$ for the two heights, $w$ for the shared comparison
step and $z\ge p$ for the new height. The two runs lose their inner
ends, whose clipped weights are $l=\min(w,p/2)$ and $r=\min(w,q/2)$.
Write $u,v$ for the two clipped weights at the outside ends and
$u',v'$ for their new values. These can only increase.

The new $U$ is at most the sum of the two old values plus $2w^2$,
since the new attachment height is the larger of the old ones.
Using equality in~\eqref{mst:eq:height} at $p,q,z$ gives $z\le f(u',v')$,
where
\[
 f(x,y)=\sqrt{p^2+q^2+2w^2-2l^2-2r^2+2(x^2-u^2)+2(y^2-v^2)} .
\]
In fact,
\[
                   z\le f(u,v)+(u'-u)+(v'-v).
\]
To see this, interpolate linearly from $(u^2,v^2)$ to
$((u')^2,(v')^2)$ in the squared variables. Initially
$f(u,v)\ge p\ge2\max(u,v)$, and finally
$f(u',v')\ge z\ge2\max(u',v')$. The inequalities
$f^2\ge4x^2,4y^2$ are affine in the squared variables, so both
hold throughout. Integrating $\dd f=(2x\dd x+2y\dd y)/f
\le\dd x+\dd y$ gives the claim, with the all-zero case immediate.

The component maximum increases by at most $z-p$. Thus the drop in
potential is at least
\begin{equation}\label{mst:eq:join}
 F_1+F_2-F_{\rm new}-q
 \ \ge\ 2aw+a\bigl(p+q-l-r-f(u,v)\bigr)-q .
\end{equation}
We have
\[
                   f(u,v)\le\sqrt{p^2+q^2}+2w-l-r .
\]
For $w\le p/2$ this follows from $l=w$ and $r\le w$.
For $w>p/2$ the left side is $\sqrt{(p^2+q^2)/2+2w^2}$, with
derivative at most $\sqrt{2}$ in $w$, while the right side has
derivative two. Substitution in~\eqref{mst:eq:join} gives a drop of at least
\[
          a\bigl(p+q-\sqrt{p^2+q^2}\bigr)-q
          \ \ge\ a(2-\sqrt{2})q-q=0 ,
\]
since at fixed $q$ the minimum occurs at $p=q$.
\end{proof}

\begin{proof}[Proof of Theorem~\ref{mst:thm:seven}]
Sum the potential changes until all runs have retired. Shortenings
have total size at most $M-B$ by Lemma~\ref{mst:lem:geometry}. Together
with~\eqref{mst:eq:start} and the retirement credit this yields
\begin{align*}
 G&\le 2aM-aA+aB/2+2a(B-\Delta)+2a(M-B)-(a-1)B\\
  &=4aM+(1-a/2)B-2a\Delta-aA .
\end{align*}
Use $A\ge0$, $B\le M$ and $a<2$ to conclude.
\end{proof}

\subsubsection{Improving the approximation factor}

The area increase in Lemma~\ref{mst:lem:growth} depends on the shortcut
length $k$. Deferring certain long shortcuts lets us reduce the
increase in $Y$ from $2\delta$ to $1.426\delta$. The main difficulty
is proving that the remaining violations still allow a height
certificate at every merge.

We also weight $L+R$ and $h-l-r$ separately in the run potential
$F$. This reduces the initial cost while preserving the inequality
for concatenations. Appendix~\ref{mst:app:refinement} combines these
changes to give $G\le 5.63255M-2.30649\Delta$ for the same execution.

\subsection{Planar metrics}\label{mst:sec:geometry}

The local rankings also suffice for a stronger bound in two geometric
settings. The scan needs neither coordinates nor a graph embedding.

\begin{theorem}\label{mst:thm:geometry}
Let $T$ be the tree returned by ordinal Kruskal, let $S$ be a numerical
MST, and put $G=d(T)$, $M=d(S)$ and $\Delta=\max_{x,y\in V}d(x,y)$.
\begin{enumerate}
\item For a finite set of sites in the Euclidean plane, or more generally
in any strictly convex normed plane,
\[
                         G\le 3M-2\Delta .
\]
\item Suppose the metric is induced by shortest paths in a finite connected
planar graph with positive edge lengths.
Then $G\le 3M$ if every graph vertex is a site. The same bound holds for
a subset of the vertices if, at each site, the distances to the other
sites are distinct.
\end{enumerate}
\end{theorem}

Appendix~\ref{mst:app:geometry} proves both assertions by embedding the
union of the two trees and charging the cost of the scan to face
boundaries. In the plane the outer boundary saves at least twice the
diameter.

\subsection{Randomized distortion and bounded aspect ratio}\label{mst:sec:information}

Ghassemi et al.~\cite[Theorem~1]{gss} prove a $3/2$ lower bound for
deterministic algorithms by choosing a metric after fixing the output
tree. For randomized algorithms one metric must work against the
entire output distribution. We obtain a tight bound when the
distances between distinct sites are positive and vary by at most
a factor of two.

The \emph{aspect ratio} of a metric is the ratio of its largest to its
smallest distance between distinct sites. At aspect ratio at most two,
rescaling puts these distances in $[1,2]$ and preserves both rankings
and distortion.

\begin{theorem}\label{mst:thm:cube}
Every randomized ordinal MST algorithm has worst-case distortion
at least $4/3$, even on metrics of aspect ratio at most two.
On $n\ge2$ sites of aspect ratio at most two,
a polynomial-time randomized algorithm achieves distortion at most
\[
                              \frac43-\frac{2}{3n}.
\]
For every power of two this finite-size bound is optimal, even as
a supremum over metrics with distinct distances.
\end{theorem}

A secret bit string hides a unit spanning tree in the hypercube.
Every other pair costs two. Ranking the cube neighbors by the
coordinate flipped conceals the secret. Under a uniform secret
any fixed tree contains at most $\frac23(n-1/n)$ unit edges in
expectation. The matching algorithm joins a uniformly sampled
vertex of a smallest component to its first-ranked exterior site.
Appendix~\ref{mst:sec:bounded} proves both bounds.

The deterministic $3/2$ and randomized $4/3$ lower bounds persist
with $o(n)$ adaptive edge comparisons beyond the rankings. The
deterministic bound already holds in doubling dimension three
(Appendix~\ref{mst:app:further}).

\subsection{The limits of fixed priorities}\label{mst:sec:priority}

Fix a priority order on the labeled edges before seeing the rankings.
In the topological sort for ordinal Kruskal, an edge is \emph{available}
once all its predecessors have been processed. Always take the
highest-priority available edge. This covers lexicographic priority.
On the strict instances below the comparison graph is acyclic, and
an unprocessed pair is available exactly when both endpoints have
already seen all their shorter incident edges.

\begin{theorem}\label{mst:thm:priority}
For every $\varepsilon>0$, for all sufficiently large $n$ and every fixed
priority order on the edges of $K_n$, there is an $n$-point metric with
all pairwise distances distinct on which ordinal Kruskal with this
priority order returns a tree of cost greater than
\[
                   \left(\frac{118}{55}-\varepsilon\right)\mst_d .
\]
\end{theorem}

The instance may depend on the priorities. Whether choosing them
from the rankings can guarantee a factor of two remains open.

We arrange blocks of cost ratio nearly two into five arms. Between
successive arms Kruskal pays three at one end where a unit bridge
joins the opposite ends. Repetition raises the ratio above two.
A Ramsey argument reduces fixed priorities to two cases, and copies
of sites force the expensive choices in each (Appendix~\ref{mst:app:priority}).

A more permissive rule accepts any edge whose endpoints rank each
other first outside their respective components. This rule admits
executions approaching three times the optimum even when the unique
MST is a path, disproving a conjecture of
Pulyassary~\cite[Conjecture~B.1.3]{pulyassary}
(Theorem~\ref{mst:thm:feasible}).

\lead{Steiner trees}
Appendix~\ref{mst:sec:steiner} treats the case in which only specified
terminals must be connected. At aspect ratio at most two, allowing
optional sites raises the optimal randomized distortion from $4/3$
to at least $17/12$, even with rankings from every site.

\section{Minimum cuts and zero-decisive voting}\label{min:sec}

In a complete metric graph there is always an optimal cut that isolates
one vertex. A stronger statement lets us transfer lower bounds even to
algorithms that can return arbitrary cuts. Write $D_j=\sum_{i\in V}d(i,j)$
for the cost of isolating $j$. The \emph{peer selection} problem asks
for a vertex minimizing $D_j$.

\begin{lemma}\label{min:singleton}
Let $U$ be a smaller side of a cut of weight $C$, and let $J$ be uniform
on $U$. Then $\E D_J\le C$. In particular the minimum cut has weight
$\min_j D_j$, and peer selection and Min-Cut have the same optimal
randomized distortion.
\end{lemma}
\begin{proof}
Put $s=|U|$, $t=|V\setminus U|$, and $e_i=\sum_{v\notin U}d(i,v)$ for
$i\in U$. Summing the triangle inequality through $V\setminus U$ gives
$t\,d(i,j)\le e_i+e_j$ for $i,j\in U$. Summing over distinct ordered pairs,
\[
 \E D_J=\frac{C}{s}+\frac1s\sum_{i,j\in U}d(i,j)
 \le \frac{t+2(s-1)}{st}\,C\le C,
\]
where the last inequality uses $(s-1)(t-2)\ge0$. Thus we may sample a
peer from any reported cut using only its two sides. Conversely, isolating
a selected peer has exactly its cost. Both conversions work simultaneously
for every metric consistent with the rankings.
\end{proof}

We prove the upper bound in a more general voting model. Let $N$ and $C$ be
finite nonempty sets of voters and candidates. Each voter supplies a
total order of $C$ by nondecreasing distance in a pseudometric on
$N\sqcup C$, with ties broken arbitrarily. Write $f(v)$ for voter $v$'s first
choice. The instance is \emph{$0$-decisive} if $d(v,f(v))=0$ for every
$v\in N$. Define $\SC_d(j)=\sum_{v\in N}d(v,j)$.

\begin{theorem}[Zero-decisive voting]\label{min:voting}
There is a polynomial-time randomized ordinal rule that chooses a candidate
$J$ satisfying
\[
                 \E\,\SC_d(J)\le \frac74\min_{j\in C}\SC_d(j)
\]
for every compatible $0$-decisive pseudometric. Candidates with no
first-place votes are eligible.
\end{theorem}

\begin{corollary}[Peer selection]\label{min:peer}
A randomized polynomial-time ordinal rule selects a peer $J$ with
$\E D_J\le(7/4)\min_j D_j$.
\end{corollary}
\begin{proof}
Place one voter and one candidate at each site. Prepending the site's
own candidate to its ranking gives a $0$-decisive election with
$\SC_d(j)=D_j$.
\end{proof}

\begin{corollary}[Min-Cut]\label{min:upper}
Ordinal metric Min-Cut admits randomized distortion at most $7/4$ in
polynomial time.
\end{corollary}
\begin{proof}
Isolate the peer from Corollary~\ref{min:peer} and apply
Lemma~\ref{min:singleton}.
\end{proof}

\begin{theorem}\label{min:lower}
Every randomized ordinal rule for peer selection or metric Min-Cut has
worst-case distortion at least $1+1/\sqrt{3}$, even on metrics with
distinct edge lengths.
\end{theorem}

The proof in Appendix~\ref{min:cyclic} uses a single profile of cyclic
rankings. We turn to the voting theorem.

\subsection{Choosing a lottery from the rankings}\label{min:lp}

Since $|d(v,j)-d(f(v),j)|\le d(v,f(v))=0$, we can group voters by their
first choices. Put
\[
 w_i=\frac{|\{v\in N:f(v)=i\}|}{|N|},\quad
 S=\{i:w_i>0\},\qquad
 c_j(d)=\sum_{i\in S}w_i d(i,j)=\frac{\SC_d(j)}{|N|}.
\]
For each $i\in S$ retain one ranking from its group. All the distances
we need are now among candidates. Even when voters at the same site
break ties differently, each retained comparison is valid. We keep
\emph{all} columns. For example, on a unit star with one voter at each
of $k$ leaves, the center costs $k$ and every leaf costs $2(k-1)$.
For $k\ge9$ a rule supported on the favorites cannot attain $7/4$.

A \emph{scenario} consists of a candidate pseudometric $d$ respecting the
retained rows and an arbitrary benchmark $z\in C$. In a finite mixture
of scenarios, the benchmark may vary with the metric. The algorithm
will follow from a claim about the cost of a single fixed candidate.

\begin{lemma}\label{min:mixture}
Set $h=3/4$. No finite mixture of scenarios satisfies
\begin{equation}\label{min:bad}
       \E c_z=1,\qquad \E c_j\ge 1+h\quad\text{for every fixed }j\in C .
\end{equation}
\end{lemma}

\begin{proof}[Proof of Theorem~\ref{min:voting} assuming Lemma~\ref{min:mixture}]
If $|S|=1$, return the unique favorite at cost zero. Otherwise write
$k=|C|\ge2$. Let $x$ list the distances on unordered pairs of candidates,
with diagonal zero understood. Write $Ax\le0$ for nonnegativity, the
triangle inequalities and the retained row comparisons, and write
$c_j(x)=a_j^\top x$.

For each $z$ sum the scenario vectors with benchmark $z$, weighted by
their probabilities, to obtain $x^z$. The constraints $Ax^z\le0$
are homogeneous. Conversely, given such vectors, draw $z$ uniformly
and use distances $k x^z$. This recovers both expectations in
\eqref{min:bad}. Thus a \emph{single} normalization across all scenarios
gives the primal and dual programs below. The variables $x^z$,
$\omega$ and $t$ are free, with nonnegativity of distances imposed
by the rows of $A$.
\[
 \begin{array}{ll}
 \max & \omega\\
 \text{s.t.}& Ax^z\le0\quad(z\in C),\\
 &\sum_z a_z^\top x^z=1,\\
 &\sum_z a_j^\top x^z\ge\omega\quad(j\in C)
 \end{array}
 \qquad
 \begin{array}{ll}
 \min & t\\
 \text{s.t.}&p\ge0,\quad\sum_jp_j=1,\\
 & y_z\ge0\quad(z\in C),\\
 & A^\top y_z=\sum_jp_ja_j-t a_z\quad(z\in C).
 \end{array}
\]
The primal is feasible with all off-diagonal distances in each $x^z$
equal to $1/(k-1)$ and $\omega=0$, since $\sum_z(1-w_z)=k-1$.
Lemma~\ref{min:mixture} excludes $\omega\ge7/4$. A feasible linear program
with bounded objective attains its optimum, so strong duality yields a lottery
$p$ and $t<7/4$. For every compatible $x$ and every $z$,
\[
             \sum_jp_j c_j(x)-t c_z(x)=y_z^\top Ax\le0 .
\]
This also handles benchmarks of cost zero.

Each of the $k$ copies has $O(k^2)$ variables and $O(k^3)$ constraints.
Rational linear programming gives an optimal solution of polynomial bit
length in polynomial time. To sample using a bounded number of fair
bits, round each $p_j$ down to a multiple of $2^{-L}$ and give all
remaining mass to a most likely candidate. Its original probability is
at least $1/k$ and it gains less than $k2^{-L}$. Hence every new probability
is at most $(1+k^2 2^{-L})p_j$. Choose $L$ so that
$(1+k^2 2^{-L})t\le7/4$. The positive rational gap $7/4-t$ has polynomial
bit length, so polynomially many bits suffice. Nonnegativity of costs
now gives the theorem by taking $z$ optimal.
\end{proof}

\head{Plan of the proof of Lemma~\ref{min:mixture}}
The most immediate comparison is to draw the favorite of a random
voter. Going through the benchmark $z$ bounds the expected distance
between two independent favorites by $2c_z$. To improve this bound
we need to understand the case in which many of these triangles
are nearly tight. In particular, when $d(i,j)$ nearly equals
$d(i,z)+d(z,j)$, the excess of $d(i,j)$ over $d(i,z)$ almost
recovers $d(z,j)$. The order of these excesses within a row is
fixed across scenarios.

We make two comparisons. One tests a fixed candidate closest on
average to the varying benchmark. The other tests the average
favorite. Sections~\ref{min:score} and~\ref{min:transfer} convert
the two tests into bounds on areas under decreasing staircases.
The same function bounds both areas from below
(Section~\ref{min:potential}). Applying it to the two tests forces
incompatible bounds on a single quantity (Section~\ref{min:finish}).

\subsection{Scores along a ranking}\label{min:score}

To prove Lemma~\ref{min:mixture}, suppose that \eqref{min:bad} holds.
The benchmark can change between scenarios, but it must occupy a
position in every fixed ranking. We use these positions to control
two quantities at once, the distance to a reference candidate and
the average distance to a candidate drawn from $w$.

Write $\E_i,\E_j$ for independent draws from $w$ on $S$, independent
also of the scenario, and $\E$ for the scenario average. For row $i\in S$
and column $j\in C$, put $x_+=\max(x,0)$ and define
\[
 r_j=d(j,z),\quad t_{ij}=(d(i,j)-r_i)_+,\qquad
 R_j=\E r_j,\quad m_{ij}=\E t_{ij}.
\]
In a fixed scenario, $t_{ij}$ measures the excess distance past the
benchmark in row $i$. It is nondecreasing along that row and vanishes
up to and including $z$. Its mean $m_{ij}$ remains nondecreasing even
though $z$ changes. By the triangle inequality $t_{ij}\le r_j$. Hence
\begin{equation}\label{min:basic}
 \E_i R_i=1,\qquad m_{ij}\le R_j,\qquad
 \E_i m_{ij}\ge \E(c_j-c_z)\ge h .
\end{equation}
We use two measures of slack,
\[
 S_{ij}=r_i+r_j-d(i,j),\qquad D_{ij}=r_j-t_{ij}=\min(S_{ij},r_j).
\]
The first is symmetric, and the second records the shortfall of the
excess distance from $r_j$. In every column, \eqref{min:bad} gives
\begin{equation}\label{min:slack}
 \E\E_i D_{ij}\le\E\E_i S_{ij}=1+R_j-\E c_j\le R_j-h.
\end{equation}

Choose $*\in C$ minimizing $R_j$ and write $r=R_*$. This column may have zero weight. By \eqref{min:basic}, $h\le r\le1$. Set
\[
 v_j=R_j-r,\qquad a=1-r=\E_i v_i,\qquad b=r-h,\qquad a+b=\tfrac14.
\]
We will use $T=2r-h=r+b$, $\phi=r/T\ge4/5$ and $\rho=b/r\le1/4$. Thus $1/\phi=1+\rho$.

\head{A score with a column bound}
We want scores that decrease weakly along rows and average at most one in each column. For column $j$ put $L_j=\max(2r,\max_{k\in S} m_{kj})$. The line
\[
 \ell(t,L_j)=\frac{L_j-t}{L_j-h}
\]
is nonnegative and has average at most one by \eqref{min:basic}.
Its dependence on $L_j$ may disrupt the row order. We eliminate
this dependence by taking a lower bound that only uses the row and
the entry itself.

For an entry $t=m_{ij}$ in a row with $p=R_i$, we know
\[
 \max(2r,t)\le L_j\le 2p+t .
\]
Indeed $d(k,j)\le r_k+r_i+d(i,j)$, so $t_{kj}\le2r_i+t_{ij}$. Now minimize $\ell(t,L)$ over this interval of possible $L$. The minimizing endpoint switches at $h$, giving
\[
 g_p(t)=
 \begin{cases}
 \dfrac{2p}{2p-h+t},&0\le t\le h,\\[4pt]
 \dfrac{(2r-t)_+}{T},& t\ge h,
 \end{cases}
 \qquad g_{ij}=g_{R_i}(m_{ij}).
\]
So $0\le g_{ij}\le2$, $\E_i g_{ij}\le1$ and scores are nonincreasing along each row. Every row has the same score at the reference radius, $g_p(r)=\phi$ for $p\ge r$.

\head{A finite sum of rectangles}
The score serves as the height in a sum of rectangles. To control
their area we will construct a function $H_p$ with $H_p(0)=0$ and
\begin{equation}\label{min:step}
 H_p(y)-H_p(x)\le g_p(x)(y-x)\qquad(0\le x\le y).
\end{equation}

In row $i$ write $k\prec_i j$ if $k$ precedes $j$, and let $k'$ be the candidate immediately after $k$. In a fixed scenario, place a rectangle of height $g_{ik}$ over the interval $[t_{ik},t_{ik'})$. The area up to $j$ is
\[
 A_{ij}=\sum_{k\prec_i j}g_{ik}(t_{ik'}-t_{ik}).
\]
The ranks and heights are fixed. Averaging replaces each width by $m_{ik'}-m_{ik}$. Apply \eqref{min:step} to each interval and sum. The left sides telescope from $H_{R_i}(m_{ii})=0$. Also, since $t_{iz}=0$, every positive width starts at or after $z$ in the ranking. Hence
\begin{equation}\label{min:area}
 H_{R_i}(m_{ij})\le \E A_{ij},\qquad A_{ij}\le g_{iz}\, t_{ij}.
\end{equation}
Although $t_{iz}=0$ in this scenario, $m_{iz}$ averages the fixed column $z$ over all scenarios and can be positive. We read $g_{iz}$ from that fixed table.

\subsection{Comparing the reference column with the other columns}\label{min:transfer}
The bound $A_{i*}\le g_{iz}t_{i*}$ uses just one height. A second
height, from a comparison candidate chosen separately in each scenario,
gives the improvement we need. Measure the shortfall below $\phi$ by
\[
 q_{ij}=(1-g_{ij}/\phi)_+=\min\{1,(m_{ij}-r)_+/r\},\qquad Q_j=\E_i q_{ij}.
\]
In particular $q_{ij}\le v_j/r$ since $m_{ij}\le r+v_j$. Also $q_{ij}>0$ implies $m_{ij}>r\ge m_{i*}$, so $*$ precedes $j$ in row $i$. The column bound gives
\begin{equation}\label{min:high}
 \E_i(g_{ij}-\phi)_+=\E_i g_{ij}-\phi+\phi Q_j\le1-\phi+\phi Q_j .
\end{equation}

Fix a scenario and a comparison candidate $j$. Write $\ell_j=(r_*-r_j)_+$.
In the staircase for $A_{i*}$, the part to the right of $r_j$ has height
at most $g_{ij}$. Indeed, if $t_{ik'}>r_j$ then $t_{ij}\le r_j<t_{ik'}$,
so $j$ occurs no later than $k$. Since $t_{i*}\le r_*$, bounding the
excess above $\phi$ separately on the two sides of $r_j$ gives
\[
 A_{i*}\le \phi t_{i*}
 +(r_*-\ell_j)(g_{iz}-\phi)_++\ell_j(g_{ij}-\phi)_+ .
\]

\begin{figure}[htbp]
\centering
\begin{tikzpicture}[x=1cm,y=1cm,font=\small]
  \fill[teal!8] (0,0) rectangle (8,1.00);
  \fill[teal!18] (0,1.00) rectangle (4.95,1.87);
  \fill[orange!20] (4.95,1.00) rectangle (9.05,1.39);
  \draw[teal!80!black,densely dashed] (0,1.87)--(4.95,1.87)--(4.95,1.00);
  \draw[orange!65!black,densely dashed] (4.95,1.39)--(9.05,1.39)--(9.05,1.00);
  \draw[teal!70!black,dashed] (0,1.00)--(9.05,1.00);
  \draw[black!40,thin] (1.45,0)--(1.45,1.87) (3.45,0)--(3.45,1.64)
        (5.7,0)--(5.7,1.39) (6.9,0)--(6.9,1.22);
  \draw[black!45,densely dotted] (4.95,0)--(4.95,1.00) (9.05,0)--(9.05,1.00);
  \draw[black!85,very thick] (0,1.87)--(1.45,1.87)--(1.45,1.64)--(3.45,1.64)
        --(3.45,1.39)--(5.7,1.39)--(5.7,1.22)--(6.9,1.22)--(6.9,1.07)--(8,1.07)--(8,0);
  \draw[black!85,->] (0,0)--(9.55,0);
  \draw[black!85,->] (0,0)--(0,2.16);
  \path (0,1.00) node[left] {$\phi$} (0,1.87) node[left] {$g_{iz}$}
        (9.05,1.39) node[right] {$g_{ij}$} (0,0) node[below] {$0$}
        (3.45,0) node[below] {$t_{ij}$} (4.95,0) node[below] {$r_j$}
        (8,0) node[below] {$t_{i*}$} (9.05,0) node[below] {$r_*$};
\end{tikzpicture}
\caption{Bounding $A_{i*}$ when $t_{ij}<r_j<t_{i*}$. The solid steps
give the row's area. We charge the excess over $\phi$ at height $g_{iz}-\phi$
up to $r_j$ and $g_{ij}-\phi$ beyond $r_j$.}\label{min:stairs}
\end{figure}
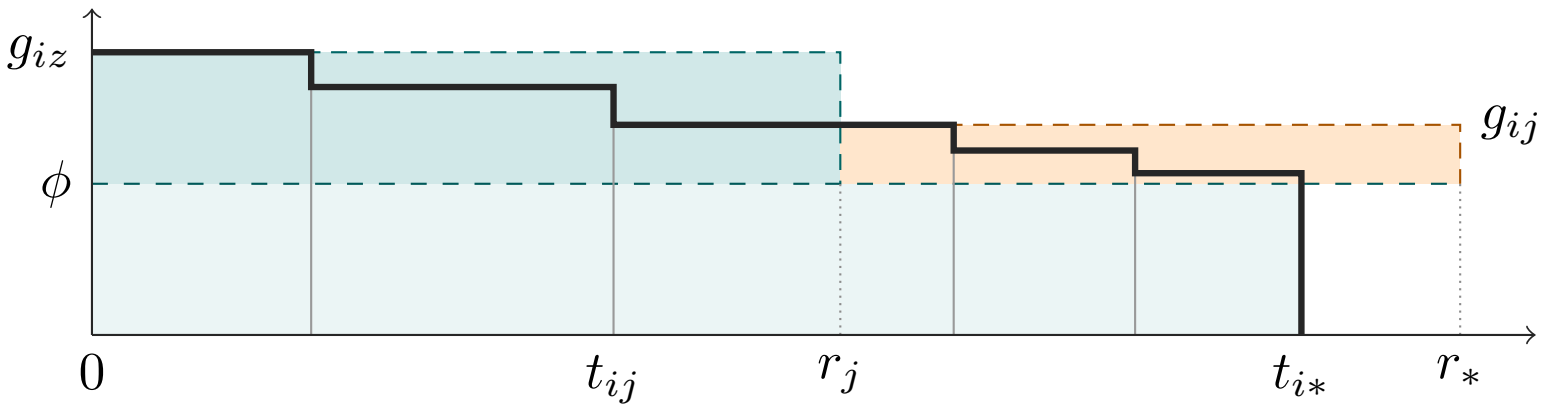

Figure~\ref{min:stairs} illustrates this estimate. Averaging over the
rows and applying \eqref{min:high} to columns $z$ and $j$ yields
\begin{equation}\label{min:split}
 \E_i A_{i*}\le \phi\E_i t_{i*}+(1-\phi)r_*+
 \phi\big[(r_*-\ell_j) Q_z+\ell_j Q_j\big].
\end{equation}
Take the best comparison in this scenario by defining $\lambda$ through
\begin{equation}\label{min:lambda}
 Q_z\lambda=\min_{j\in C}\{(r_*-\ell_j) Q_z+\ell_j Q_j\},
 \qquad\lambda=0\ \text{if }Q_z=0 .
\end{equation}
Taking $j=*$ gives $0\le\lambda\le r_*$.

Distribute $Q_z\lambda$ among the rows in proportion to their shortfalls.
For $i\in S$ set
\[
 \alpha_i=q_{iz}\lambda,\qquad \pi_i=\E\alpha_i,\qquad
 \bar\pi=\E_i\pi_i=\E[Q_z\lambda].
\]
For each column $j\in C$, define
\[
 X_j=R_j-h+\E_i[m_{ij}-H_{R_i}(m_{ij})] .
\]
The quantity $X_j$ decreases as the lower bound $H_{R_i}$ on the
area improves. We will use $X_*$ to control $b-\bar\pi$ and an average
of the $X_j$ over $S$ to control $\bar\pi$.

If $q_{iz}>0$, then $*$ precedes $z$, so $t_{i*}=0$ and $D_{i*}=r_*$. Hence $\alpha_i\le D_{i*}$ and $\bar\pi\le b$.
By \eqref{min:area} and \eqref{min:split},
$\E_i H_{R_i}(m_{i*})\le\phi\E_i m_{i*}+(1-\phi)r+\phi\bar\pi$.
Together with $\E_i m_{i*}\ge h$, this yields
\begin{equation}\label{min:star}
 X_*\ge b-(1-\phi)(r-\E_i m_{i*})-\phi\bar\pi\ge\phi(b-\bar\pi).
\end{equation}

\head{A bound for each column}
For every column $j\in C$, put $\Delta_{ij}=(\alpha_i-D_{ij})_+$. We claim
\begin{equation}\label{min:forward}
 \E\E_i\Delta_{ij}\le \rho v_j .
\end{equation}
Fix the scenario and recall $\ell_j=(r_*-r_j)_+$. The key pointwise inequality is
\begin{equation}\label{min:point}
 \Delta_{ij}\le q_{iz}(\lambda-r_j)_+ + q_{ij}(D_{i*}-\ell_j).
\end{equation}
The second term is nonnegative. Indeed $q_{ij}>0$ puts $j$ after $*$, so $t_{i*}\le r_j$ and $D_{i*}\ge\ell_j$. If $q_{iz}=0$ there is nothing to prove. Otherwise $D_{i*}=r_*$, and we distinguish two cases.
\begin{itemize}
\item If $t_{ij}=0$, then $D_{ij}=r_j$. The first term suffices since $(q_{iz}\lambda-r_j)_+\le q_{iz}(\lambda-r_j)_+$.
\item If $t_{ij}>0$, then $j$ follows $z$, so $q_{ij}\ge q_{iz}$. Now $D_{i*}-\ell_j=\min(r_*,r_j)\ge\min(\lambda,r_j)$ and the two terms together cover all of $q_{iz}\lambda$.
\end{itemize}
Since $r_*-\ell_j\le r_j$, \eqref{min:lambda} gives $Q_z(\lambda-r_j)_+\le\ell_j Q_j$. Averaging \eqref{min:point} therefore cancels the $\ell_j Q_j$ term and yields $\E_i\Delta_{ij}\le\E_i q_{ij}D_{i*}$. Take expectations, using $q_{ij}\le v_j/r$ and $\E\E_i D_{i*}\le b$, to prove \eqref{min:forward}.

\head{Reversing the roles of row and column}
Now restrict $j$ to $S$ and put $W_j=\E\E_i\Delta_{ji}$. We exchange two independent draws from $w$. This preserves $w_iw_j$, so \eqref{min:forward} gives
\[
 \E_j W_j=\E\!\sum_{i,j\in S}w_iw_j\Delta_{ij}
 \le \rho\,\E_j v_j=\rho a .
\]
For these $j$ we have
\begin{equation}\label{min:reverse}
 \pi_j\le b+v_j+W_j,\qquad \pi_j\le X_j+2W_j .
\end{equation}
Indeed $\alpha_j\le D_{ji}+\Delta_{ji}\le S_{ij}+\Delta_{ji}$.
Averaging and using \eqref{min:slack} gives the first bound. For the
second we want to recover the area bound in \eqref{min:area}.
Since $(r_j-S_{ij})_+=t_{ij}$, consider
\[
 f_i(x)=x+(1-g_{iz})(r_j-x)_+ .
\]
Its slopes are $g_{iz}$ and $1$, so it is nondecreasing and
$2$-Lipschitz. For fixed $x$, $\E_i f_i(x)\ge x$ by the column bound.
In this scenario $\alpha_j$ is fixed as $i$ varies, so
\[
 \alpha_j\le\E_i f_i(\alpha_j)\le\E_i f_i(S_{ij})+2\E_i\Delta_{ji}=\E_i [S_{ij}+(1-g_{iz})t_{ij}]+2\E_i\Delta_{ji}.
\]
Taking expectations and applying \eqref{min:slack} and
$\E[g_{iz}t_{ij}]\ge H_{R_i}(m_{ij})$ proves \eqref{min:reverse}.

\subsection{A rational lower bound on the area}\label{min:potential}
Fix $p\ge r$. Write $\delta=2p-h>0$ and $B(x)=6\delta^2+6\delta x+x^2$. Define
\[
 H_p(x)=\frac{6p\,x(2\delta+x)}{B(x)}\quad(0\le x\le h),\qquad
 H_p(h+y)=H_p(h)+y-\frac{y^2}{2T}\quad(y\ge0).
\]
We verify two properties of this function. First, each rectangle
covers the corresponding increment of $H_p$. Second, a piecewise
linear lower bound on $H_p$ will let us average over rows whose
values of $p$ differ.

\head{One rectangle}
Clearly $H_p(0)=0$. For $0\le x\le y\le h$, clearing denominators gives
\begin{align*}
 &\frac{(\delta+x)B(x)B(y)}{2p}
   \big[g_p(x)(y-x)-H_p(y)+H_p(x)\big]\\
 &\qquad=(y-x)\big[x^2y^2+6\delta(y-x)
   \big(3\delta^2+\delta(y+2x)+xy\big)\big]\ge0 .
\end{align*}
For $h\le x\le y$, the increment equals $(1-(x-h)/T)(y-x)-(y-x)^2/(2T)$, at most $g_p(x)(y-x)$. An interval crossing $h$ splits there, since $g_p(x)\ge g_p(h)=1$ for $x\le h$. This proves \eqref{min:step}.

\head{A lower bound on the average slope}
For $0<m\le h$ and $c=p+m-2h\ge0$ we claim
\begin{equation}\label{min:line}
 \frac{H_p(m)}{m}=\frac{2pA}{A^2-m^2/12}>\frac{4-c}{3},
 \qquad A=\delta+m/2=9/4+2c-3m/2 .
\end{equation}
Multiply the difference by $3(A^2-m^2/12)>0$. Using $6p-(4-c)A=c(A-2)$, the resulting numerator is $N=cA(A-2)+(4-c)m^2/12$. Expanding gives
\[
 N=c(A-\tfrac32)^2+2c^2+\frac{m^2}{3}
          -\left(\tfrac32+\tfrac m{12}\right)mc
 \ \ge\ c(A-\tfrac32)^2+\frac{m^2}{36}>0 .
\]
Indeed $2c^2+11m^2/36\ge(\sqrt{22}/3)mc$ and $3/2+m/12\le25/16<\sqrt{22}/3$.

\head{A common slope across rows}
Let $\beta=(1-b)/3$ and $\theta_s=\beta+(s-h)/(2T)$ for $r\le s\le2r$. For $u\ge0$ and $0\le m\le s$ we have
\begin{equation}\label{min:chord}
 H_{r+u}(m)\ge (1+\beta)m-\theta_s(m-h+u)_+,
\end{equation}
strictly for $m>0$. Put $p=r+u$. The bend $m=h-u$ makes $p+m-2h=b$ for every row. This choice gives the common slope $1+\beta$.

For $0<m\le h$, set $y=\max(m,h-u)$. The ratio $H_p(x)/x=6p/(x+4\delta-2\delta^2/(x+2\delta))$ decreases on $(0,h]$. Apply \eqref{min:line} at $y$, where $c=b+(m-h+u)_+$. This gives
\[
 \frac{H_p(m)}m\ge\frac{H_p(y)}y>1+\beta-\frac{(m-h+u)_+}{3}.
\]
Multiply by $m$ and use $m/3\le1/4\le\theta_s$. For $h\le m\le s$, the gap in \eqref{min:chord} equals its gap at $h$ plus $(m-h)(s-m)/(2T)\ge0$. At $m=0$ the right side is nonpositive.

Finally, for $s=r+v$ the coefficient satisfies
\begin{equation}\label{min:theta}
 \frac{\theta_{r+v}}{\phi}\le\frac7{16}+\frac{v}{2r},
 \qquad\text{since}\qquad
 \frac7{16}r-T\beta-\frac b2=\frac{a(7+32a)}{48}\ge0 .
\end{equation}

\subsection{The reference column and the average column}\label{min:finish}
We now combine \eqref{min:star} and \eqref{min:reverse}. To see the role of the
constant $4/9$, suppose for a moment that $\phi(b-\bar\pi)$ and $\bar\pi$
both had a common upper bound $U$. Then $b\le U/\phi+U\le9U/4$.
We show that after adjusting for $a$, the reference column forces
a strict upper bound of $4b/9$ while the average column forces
the reverse inequality.

Define $Z=\phi(b-\bar\pi)+a$. The reference estimate \eqref{min:star} gives
\[
 a\le Z\le X_*+a .
\]
Fix any $j\in C$. We use \eqref{min:reverse} only for rows $i\in S$. The inequality $D_{ij}\ge\alpha_i-\Delta_{ij}$ gives
$m_{ij}-h+v_i\le b+v_i-\pi_i+v_j+\E\Delta_{ij}$. Add $W_i\ge0$ on the right. By \eqref{min:reverse}, $b+v_i-\pi_i+W_i\ge0$, so the new right side also bounds the positive part. Averaging and applying \eqref{min:forward} yields
\begin{align*}
 \E_i(m_{ij}-h+v_i)_+
 &\le b+a-\bar\pi+\E_i W_i+v_j+\E\E_i\Delta_{ij}\\
 &\le b-\bar\pi+(1+\rho)(a+v_j)=\frac{Z+v_j}{\phi}.
\end{align*}

\head{Applying the area bound}
For a column $j$ with $v=v_j\le1/3$ set $s=r+v\le2r$. Use \eqref{min:chord} with $u=v_i$ and $m=m_{ij}\le s$. Since $\E_i m_{ij}\ge h>0$, the chord is strict on a row of positive weight. Using $X_j=s-h+\E_i[m_{ij}-H_{R_i}(m_{ij})]$ and $-\beta\E_i m_{ij}\le-\beta h$ gives
\begin{equation}\label{min:final}
 X_j+a < s+a-(1+\beta)h+\frac{\theta_s}{\phi}(Z+v)
 \le \frac b4+v+
       \left(\frac7{16}+\frac{v}{2r}\right)(Z+v).
\end{equation}
Here we used $s+a-(1+\beta)h=b/4+v$ and \eqref{min:theta}. Taking $j=*$ uses only its column and gives $v=0$. Thus
\[
 Z\le X_*+a<\frac b4+\frac7{16}Z
 \qquad\Longrightarrow\qquad Z<\frac49 b .
\]

\head{Averaging the reverse estimate}
For $v\le1/3$, we have $Z+v<4b/9+1/3=4r/9$. Equation \eqref{min:final} therefore implies
\[
 X_j+a<\frac49 b+\left(1+\frac7{16}+\frac29\right)v
       \le\frac49 b+\frac74v .
\]
For $v>1/3$ simply use $b+a+v=1/4+v\le(7/4)v$. The two parts of \eqref{min:reverse} now give, for every $j\in S$,
\[
 \pi_j+a\le\frac49 b+\frac74v_j+2 W_j .
\]
Averaging and using $\E_jW_j\le\rho a\le a/4$ yields $\bar\pi\le4b/9+5a/4$.

Since $1/\phi\le5/4$ and $Z-a\ge0$, we conclude
\[
 b=\bar\pi+\frac{Z-a}{\phi}
 \le \frac49 b+\frac54a+\frac54(Z-a)
 =\frac49 b+\frac54 Z.
\]
Thus $Z\ge4b/9$, contradicting the reference estimate.
This proves Lemma~\ref{min:mixture}, and hence
Theorem~\ref{min:voting}.\hfill$\square$

\section{Maximum cuts}\label{max:sec}

Assigning each vertex independently to either side with probability
$1/2$ captures half the total edge weight in expectation. To improve on this, we would like to separate pairs that
are far apart. A row tells us which vertices are far from its owner,
but says little directly about the distances \emph{between} those
vertices. We use the rankings twice. They determine how to choose a
pivot, and the pivot's row then determines the cut. The choice of pivot
lets us compensate for rows that give a poor cut by comparing them with
the rows we might visit next.

Give each vertex mass $1/n$ and, within this section, normalize cut
weights by $n^2$. Write
\[
 C(S)=\frac{1}{n^2}\sum_{i\in S,\,j\notin S}d(i,j),
 \qquad M=\max_S C(S).
\]
Each crossing edge contributes once. We use $\int_T f(v)\dd v$ for
$n^{-1}\sum_{v\in T}f(v)$, including when $T$ is a proper subset of $V$.

\begin{theorem}\label{max:upper}
There is a randomized ordinal algorithm for Max-Cut that reads two
rankings in expectation and returns a nontrivial cut $S$ satisfying
\[
                 \E C(S)\ \ge\ \frac{42}{65}\,M .
\]
Its distortion is at most $65/42$. The guarantee holds for every
consistent refinement of ties.
\end{theorem}

The bound is sharp for the algorithm. For arbitrary randomized ordinal
algorithms we prove a lower bound of $3/2$ in Theorem~\ref{max:lower}.
Both examples use points on the line with all pairwise distances distinct.

\subsection{A walk on rankings}\label{max:walk}

We first explain the role of the two probabilities used by the
algorithm. The final row determines a random set of expected size
$Hn$. To see the constraint on $H$, imagine one distant outlier and
$n-1$ sites close together. If the pivot is in the large group and
the outlier is selected with certainty, a fraction about $1-H$ of
the edges incident to it are cut. This suggests $H=23/65$ for a
target fraction of $42/65$. In a more balanced instance the choice
of pivot matters. The walk uses a second set of weights to decide
which row to visit next.

Reverse the ranking at $p$ and append $p$ itself last. The vertex at
position $j$ in this farthest-first order occupies the rank interval
$[(j-1)/n,j/n)$. Partition $[0,1)$ into four consecutive intervals of
lengths $\tau_s$, and define two functions $h,k$ to be constant on
each interval as follows.
\begin{center}
\renewcommand{\arraystretch}{1.15}
\begin{tabular}{@{}lrrrr@{}}
\toprule
 & Farthest & Second & Third & Nearest\\
\midrule
Length $\tau_s$ & $253/1600$ & $71/320$ & $11339/62400$ & $27349/62400$\\
Selection probability $h_s$ & $1$ & $23/40$ & $3/8$ & $0$\\
Transition density $k_s$ & $1/2$ & $77/50$ & $163/100$ & $1766263/2734900$\\
\bottomrule
\end{tabular}
\end{center}
Let $h_p(v)$ and $k_p(v)$ be the averages of $h$ and $k$ over the
rank interval of $v$ in row $p$. Averaging across boundaries makes the
rule valid for every $n$. The table gives
\begin{equation}\label{max:means}
 \int_V h_p(v)\dd v=\sum_s\tau_s h_s=H=\frac{23}{65},
 \qquad
 \int_V k_p(v)\dd v=\sum_s\tau_s k_s=1 .
\end{equation}
Thus $K_{pv}=k_p(v)/n$ defines a transition matrix. Let $\pi$ be its
stationary distribution.

\head{The rule}
Draw $p$ from $\pi$. Conditional on $p$, include each vertex $v$ in $S$
independently with probability $h_p(v)$. If the assignment is constant,
return a fixed singleton cut. This last step can only increase the
weight. For $n\ge7$ the first and last vertices of the row are assigned
to opposite sides with certainty.

\head{Sampling the pivot exactly}
The middle ranks receive more weight than either extreme in the walk.
We can sample its stationary law without constructing the matrix.
Start at a uniform vertex and read its row. With probability $1/2$,
stop and use this row for the cut. Otherwise sample a position in
$[0,1)$ with density $2k-1$, move to the vertex occupying that position
in the current row, and repeat with fresh randomness.

Indeed, let $U$ be the uniform law, also denoting by $U$ the matrix
with this law in every row. The move conditional on continuing has
matrix $R=2K-U$, which is stochastic since $k\ge1/2$. The law of the
last vertex satisfies
\[
 \pi=\sum_{j\ge0}2^{-j-1}UR^j
    =\tfrac12 U+\tfrac12\pi R=\pi K .
\]
This law is unique since multiplication by $K$ contracts total variation
distance by a factor at most $1/2$. The number of row reads, counting
revisits, has mean two. All probabilities are rational. For example,
one can choose interval $s$ with probability $\tau_s(2k_s-1)$ and
then sample a uniform subinterval of length $1/(62400n)$ within it.
This grid respects both the table boundaries and the rank intervals.
We will use the bound
\begin{equation}\label{max:pivot-bound}
       \pi_v=\sum_p\pi_p K_{pv}\le \frac{163}{100n}\le\frac{9}{5n}.
\end{equation}

\subsection{Comparing a row with a cut}\label{max:rows}

Fix a comparison cut $(A,B)$ with masses $a\le b=1-a$.
Write $C=C(A)$ and let $I_A,I_B$ be its internal weights, so
$I_A=\tfrac12\int_A\int_A d(v,w)\dd w\dd v$ and similarly for $I_B$.
Put $\rho=1-H=42/65$. Before the singleton replacement, the expected
weight given pivot $p$ is
\begin{equation}\label{max:row}
 P_p=\int_V\int_V h_p(v)(1-h_p(w))d(v,w)\dd w\dd v .
\end{equation}
Independence gives the integrand for distinct vertices, and the diagonal
vanishes.

If $a\le1/128$, we use that $h$ equals one throughout the farthest
eighth of the row before averaging over rank intervals. Together with
\eqref{max:means} and \eqref{max:pivot-bound}, this gives
$\E_{p\sim\pi}P_p\ge\rho C$.
We prove this directly in Lemma~\ref{max:small}. For the rest of the
proof assume $1/128\le a\le1/2$.

\head{A single potential for the comparison cut}
A bad pivot can be close to a large part of the graph, or it can
itself lie on the smaller side of the comparison cut. To keep track
of both effects, let $R_z(p)=\int_z d(p,w)\dd w$ for $z\in\{A,B\}$.
Define a seven-dimensional vector $F(p)$ by
\[
 F_{uz}(p)=\ind_{\{p\in u\}}R_z(p)
 \quad(u,z\in\{A,B\}),\qquad
 (F_4,F_5,F_6)(p)=\ind_{\{p\in A\}}(I_A,I_B,C).
\]
The first four coordinates are ordered $AA,AB,BA,BB$. For a vector
$q$ of seven coefficients let $\Phi(p)=q\cdot F(p)$. The desired
row comparison is
\begin{equation}\label{max:local}
 P_p-\rho C+\Phi(p)-\sum_v K_{pv}\Phi(v)\ \ge\ 0 .
\end{equation}
The crucial requirement is that the \emph{same} $q$ work at every
pivot of the fixed comparison cut. Then the last two terms cancel
in stationary expectation, since
\[
 \sum_p\pi_p\sum_v K_{pv}\Phi(v)
   =\sum_v\pi_v\Phi(v).
\]
In particular, a row earning less than $\rho C$ is allowed as long as
the expected decrease of the potential covers the shortfall.
The potential uses hidden distances only in the proof.

\head{Eight blocks}
Fix $p$ and cut each vertex's rank interval at the table boundaries.
Group the resulting pieces by comparison side and rank interval. For a
block $i$, let $c_i\in\{A,B\}$ be its side, $s_i$ its interval index,
and $m_i$ its mass. Write $h_i=h_{s_i}$ and $k_i=k_{s_i}$ for the
table entries on this block. If $x_s$ is the mass of $A$ in interval
$s$, the masses, with the four $A$ blocks first, are
\begin{equation}\label{max:masses}
 m=(x,\tau-x),\qquad 0\le x_s\le\tau_s,\qquad \sum_s x_s=a .
\end{equation}

Sample from a block proportionally to the lengths of its pieces and
return the vertex owning the sampled piece. Call this law $\mu_i$.
For a zero-mass block use the law of its entire rank interval.
Set
\[
 D_{ij}=\E_{v\sim\mu_i,\,w\sim\mu_j}d(v,w),
 \qquad r_i=\E_{v\sim\mu_i}d(p,v),
\]
using independent draws even for $i=j$. In particular, $D_{ii}$ can
be positive. Add an index $*$ for the pivot, with $D_{i*}=D_{*i}=r_i$
and $D_{**}=0$. We obtain a symmetric nonnegative array satisfying
\begin{equation}\label{max:cone}
 D_{ij}\le D_{it}+D_{tj}\quad\text{for all }i,j,t,
 \qquad r_i\ge r_j\quad\text{if }s_i<s_j .
\end{equation}
The first inequalities follow by averaging the triangle inequality
over three independent draws. They include $D_{ii}\le 2D_{it}$.
The second follow from the ordering of the row.

All terms of \eqref{max:local} now depend only on these averages,
the masses, and the side $e\in\{A,B\}$ of the pivot. For example,
\begin{align}
 P_p&=\sum_{i,j}m_i m_j h_i(1-h_j)D_{ij},&
 C&=\sum_{c_i=A,\,c_j=B}m_i m_j D_{ij},\label{max:pair}\\
 I_u&=\tfrac12\sum_{c_i=c_j=u}m_i m_j D_{ij},&
 K_p(A)&=\sum_{c_i=A}k_i m_i .\notag
\end{align}
Here and below, sums involving masses run over blocks only. The first
identity follows by multiplying out the two rank averages in
\eqref{max:row}. Splitting a vertex introduces no error, since two
pieces of that vertex are at distance zero. Similarly, if
$g(p)=F(p)-\sum_v K_{pv}F(v)$, then
\begin{align}
 g_{uz}(p)
 &=\ind_{\{e=u\}}\sum_{c_j=z}m_jr_j
    -\sum_{c_i=u,\,c_j=z}k_i m_i m_jD_{ij},\label{max:drift}\\
 (g_4,g_5,g_6)(p)&=(\ind_{\{e=A\}}-K_p(A))(I_A,I_B,C).\notag
\end{align}
In the first line the transition to a vertex in block $i$ contributes
the extra factor $k_i$.

\begin{lemma}[Eight-block comparison]\label{max:eight}
For each $a\in[1/128,1/2]$ there exists a vector $q=q(a)$ such that
\[
                     P_p-\rho C+q\cdot g(p)\ \ge\ 0
\]
for both choices of $e$, all masses satisfying \eqref{max:masses},
and every symmetric nonnegative array satisfying \eqref{max:cone}
with $D_{**}=0$. The quantities in the inequality are defined by
\eqref{max:pair} and \eqref{max:drift}.
\end{lemma}

Appendix~\ref{max:certificate} proves this lemma by an exact finite
calculation. The dimension reduction is what makes
the calculation possible. The four variables $x_s$ describe all the
overlaps, regardless of $n$. Each of 18 closed intervals of $a$ admits
an affine choice of $q$. At a shared endpoint either choice works. The resulting inequality is linear in the
distances, and its coefficients have degree at most four in $x$.

\begin{proof}[Proof of Theorem~\ref{max:upper}]
Choose a maximizing cut. For $a\le1/128$ apply Lemma~\ref{max:small}.
Otherwise Lemma~\ref{max:eight} gives \eqref{max:local} with one
potential for the whole cut. Taking stationary expectations gives
$\E_{p\sim\pi}P_p\ge\rho M$ by cancellation. Replacing a constant
assignment by a singleton preserves the inequality.
\end{proof}

\subsection{Two obstructions on the line}\label{max:line}

\begin{theorem}\label{max:lower}
Every randomized ordinal algorithm for Max-Cut has worst-case
distortion at least $3/2$, even on the line with all edge lengths
distinct and the full order of all edges revealed.
\end{theorem}

\begin{proof}
Use unnormalized weights in this proof. Take two groups $U,W$ of
$t\ge2$ points each, and an outlier $o$ at $1$. Consider first two
limiting configurations. In the first, $U$ is at $0$ and $W$ at
$1/2$. In the second, both groups are at $0$. Let $C_1(S),C_2(S)$
be the weights of a cut in these configurations. Separating $U$ from
the rest in the first gives $t(t+2)/2$. Isolating $o$ in the second
gives $2t$.

The two objectives compete. In the weighted graph obtained by adding
twice the first configuration to $t-1$ times the second, the weights
on $UW$, $oU$, and $oW$ are $1$, $t+1$, and $t$, respectively.
Take one unit triangle $ouv$ for every $(u,v)\in U\times W$. This
accounts for all the weights except one extra unit on each $ou$.
A cut crosses at most two edges of each triangle. Consequently
\begin{equation}\label{max:triangle}
          2C_1(S)+(t-1)C_2(S)\le 2t^2+t
\end{equation}
for every cut, and hence for any common lottery over cuts.

To give both instances the same strict edge order, label the $2t$
core vertices by distinct integers $j=0,\ldots,2t-1$, and give $o$
the label $2t+1$. Let $g$ be $0,1,2$ on $U,W,\{o\}$ respectively.
For $0<\delta\le1/20$ put
\[
       y_j=g(j)(1/2-\delta)+\delta\,2^{j-2t}.
\]
This places $o$ at $1$ and all core points strictly between $0$ and
$1/2$. Sums of two coordinates determine the unordered pair of
labels. Indeed, different sums of group indices give disjoint ranges
since the offsets are at most $2\delta$ each. For equal group sums,
uniqueness follows from the binary expansion of a sum of two powers
of two, allowing also a repeated label. Thus all coordinates and all
unordered edge lengths are distinct, since equality of two oriented
positive differences gives equality of two coordinate sums.

For the second instance multiply all core coordinates by $\delta$
and leave $o$ fixed. Core distances scale by the same positive factor,
and outlier distances retain their order. In both instances every
core edge is shorter than every outlier edge. The two instances
therefore induce the same lottery for any algorithm given the edge
order.

For fixed $t$, each perturbed cut weight differs from its limiting
weight by $O(t^2\delta)$, uniformly over all cuts. Hence
\eqref{max:triangle} applies up to a vanishing error even if the
common lottery varies with $\delta$. If the algorithm has distortion
at most $D$, apply its guarantee to the two benchmark cuts above
and let $\delta$ tend to zero. This gives
\[
       D(2t^2+t)\ge t(t+2)+(t-1)2t=3t^2 .
\]
Taking $t$ to infinity proves the claim.
\end{proof}

\head{Sharpness of the four-interval rule}
The second limiting configuration alone explains the factor $65/42$.
In unnormalized units there are $n-1$ unit edges incident to $o$
and no other positive edges. Conditional on any row $p$, write $u=h_p(o)$. By
\eqref{max:means}, the expected number of separated unit edges is
\[
 u\bigl(n(1-H)-(1-u)\bigr)+(1-u)(nH-u)
       \le n(1-H).
\]
This holds for \emph{every} ranking and hence for any law of the pivot.
For $n\ge7$ the singleton replacement is never needed. As above,
the bound passes to the strict perturbations up to an error tending
to zero at fixed $n$, while isolating $o$ gives weight tending to
$n-1$. Letting $n$ grow shows that this rule cannot guarantee a
fraction larger than $1-H$ even on strict line metrics.

\section*{AI acknowledgements}
We used AI tools to help develop and check the mathematical arguments,
write the accompanying code and prepare the manuscript.

\phantomsection

\clearpage
\appendix
\addtocontents{toc}{\protect\AppendixContents}
\section{A sharper bound for general metrics}\label{mst:app:refinement}

The analysis in Section~\ref{mst:sec:simple} admits two improvements.
First, we can defer some shortenings. This reduces the increase in
height needed to pay for the area created by each shortening.
Second, we can give the two end weights and the height different
coefficients in the run potential. Both changes are confined to
the analysis. The order scanned by Kruskal is unchanged.

\begin{theorem}\label{mst:thm:sharp}
For every full order respecting the strict incident comparisons and
every comparison tree $S$, the output tree satisfies
\[
  G\le 5.63255\,M-2.30649\,\Delta .
\]
More precisely, if $B$ is the sum of the endpoint distances of the
chains and $A$ is the sum of the lengths of their first steps, then
\[
  G\le 5.63255\,M-0.21199\,B-2.09450\,\Delta-1.55069\,A .
\]
\end{theorem}

\subsection{When to shorten a run}\label{mst:sharp:when}
Keep the chain decomposition, retirement rule and interval updates
of Section~\ref{mst:sec:simple}. The zero-diameter case is immediate (empty sums are zero), so take $\Delta>0$. Use the constants
\[
 \alpha=0.713,\qquad c=2\alpha=1.426,\qquad \gamma=1.18 .
\]
For retained sites $i<j$ in a live run with
$k=d(i,j)<\ell_j-r_i$ define the threshold
\begin{equation}\label{mst:sharp:cutoff}
 X=\max\left\{r_j-\ell_i,\,
       \frac{k+\min(W_i,W_j)/2}{\alpha}\right\}.
\end{equation}
Perform the shortening only if $X\le h$, and exhaust all such
shortenings before the next merge. Lemmas~\ref{mst:lem:geometry}
and~\ref{mst:lem:growth} concern a single update or a sum over updates
and remain valid with this restriction.

For a run with end weights $L,R$ retain the functions
\[
 J_0(s)=s^2-2\min(L,s/2)^2-2\min(R,s/2)^2,\qquad
 Y(s)=s+(L-s/2)_++(R-s/2)_+ .
\]
In~\eqref{mst:eq:height} use $U=E+\gamma^2H^2$, where $H$ is the maximum
attachment height over \emph{all} occurrences of the run. Thus $h$ is
the largest solution of $J_0(h)=U$. Keep the rule for initializing
and concatenating energies. A shortening of size $\delta$ sets
$Y(h')=Y(h)+c\delta$ and $E'=J_0(h')-\gamma^2H^2$.

The corresponding form of Lemma~\ref{mst:lem:energy} is
\begin{equation}\label{mst:sharp:budget}
       E\ge4\area,\qquad h\ge\gamma H_i+cW_i
                  \quad\text{at each occurrence }i .
\end{equation}
Indeed, the initialization and concatenation arguments still apply.
For a shortening, write $h(t)$ for the increasing-branch solution of
$Y(h(t))=Y(h)+ct$. Since $Y$ has slope at most one and
$J_0'(s)=2sY'(s)$ on each smooth piece,
\[
 E'-E=\int_0^\delta 2c h(t)\dd t
 \ge 2ch\delta+c^2\delta^2\ge4k\delta+2\delta^2 .
\]
Here $k\le\alpha h$ and $c^2>2$. The first inequality
of~\eqref{mst:sharp:budget} follows from Lemma~\ref{mst:lem:growth} and
the second from $h'-h\ge c\delta$.

\subsection{Certifying a merge price}\label{mst:sharp:certificate}
The geometric ingredient is the following version of the one-sided
area estimate. Its proof occupies Section~\ref{mst:sharp:armproof}.
The hypothesis on pairs is weaker than in Lemma~\ref{mst:lem:arm},
because a pair may now fail either test in~\eqref{mst:sharp:cutoff}.

\begin{lemma}[Area with deferred shortenings]\label{mst:sharp:arm}
Let $t>0$. Sites $0,\ldots,m$ in a pseudometric carry intervals
$[\ell_i,r_i]$ whose left and right endpoints are both nondecreasing,
with $\ell_0=r_0$ and $d(i,j)\le r_j-\ell_i$ for $i<j$.
Write $W_i=r_i-\ell_i$. Suppose that for $0<i<j$,
\[
 r_j-\ell_i<t,\qquad d(i,j)+\tfrac12\min(W_i,W_j)<\alpha t
 \quad\Longrightarrow\quad \ell_j-r_i\le d(i,j).
\]
Let $c_0=0$, $0\le c_i\le d(0,i)$, and suppose that
$c_j<d(i,j)$ implies $c_i\le d(i,j)$ for all $i,j$.
If $A_0\ge\ell_0$ satisfies
\[
 \ell_i>A_0,\quad r_i<A_0+t/2
       \quad\Longrightarrow\quad r_i+c_i\ge A_0+t ,
\]
then the pairs $\ell_0\le y<x\le A_0+t/2$ for which $[y,x]$
contains no entire interval have area at least $t^2/8$.
The upper limit $A_0+t/2$ may extend past the last site.
\end{lemma}

Consider a source $x$ with the properties of Lemma~\ref{mst:lem:labels}
at height $s>0$. Let $v$ be its representative, $\sigma=d(x,v)$
and $W=W_v+2\sigma$. Assume any missing end has weight at least $s/2$
and that no violation has $X<s$. Write
\[
      J(s)=E+2\min(L,s/2)^2+2\min(R,s/2)^2 .
\]
We claim that
\begin{equation}\label{mst:sharp:two}
       W<3s/2\quad\Longrightarrow\quad
       s^2\le J(s)+2(W-s)_+^2 .
\end{equation}

To see this, choose the last retained site $i$ at or before $v$
at distance at least $s$ from $x$, including the left exterior site.
Choose the first such site $j$ at or after $v$ if it exists, allowing
the right exterior site. The left exterior site exists by the
retirement rule. Put $A_0=\ell_i$, and $B_0=r_j$ if $j$ exists.
As in~\eqref{mst:eq:arms}, the outer span bounds give
\[
 r_v-A_0\ge s-\sigma,\qquad B_0-\ell_v\ge s-\sigma,\qquad
 B_0-A_0\ge 2s-W>s/2
\]
with the last two inequalities conditional on $j$ existing.
Every retained site $k$ in the run with $\ell_k>A_0$ and
$r_k<A_0+s/2$ is therefore at distance less than $s$ from $x$.
For the labels of Lemma~\ref{mst:lem:labels},
$r_k-A_0+b_k\ge d(i,k)+d(k,x)\ge s$.
Applying Lemma~\ref{mst:sharp:arm} to the left exterior site followed by
the retained sites yields area $s^2/8$ up to $Z=A_0+s/2$.
When the right exterior site exists, reflection gives this same
lower bound starting at $Y_0=B_0-s/2$.

Let $u_0,u_1$ be the coordinates of the first and last singletons
of the run. The left estimate loses at most $s_L^2/2$ when restricted
to windows ending at or before $u_1$, where $s_L=(Z-u_1)_+$.
Indeed any lost empty window must start beyond $u_1$. By going from
$i$ via the last site to $v$ and then to $x$,
\[
 s\le (u_1-A_0)+(u_1-\ell_v)+\sigma,\qquad
 \ell_v\ge A_0+s-\sigma-W_v .
\]
Thus $s_L\le(W-s)_+/2$. The reflected loss has the same bound
with $s_R=(u_0-Y_0)_+$. For two estimates, the doubly counted
windows have area at most $s_0^2/2$, where
$s_0=(\min\{u_1,Z\}-\max\{u_0,Y_0\})_+$.
If $s_0>0$, then $s_L+s_R+s_0=Z-Y_0\le W-s$. Otherwise
$s_L+s_R\le(W-s)_+$. The total loss is at most $(W-s)_+^2/2$,
also when only one estimate is used.

Each end of weight $w\ge s/2$ supplies $s^2/2$ directly in $J(s)$.
For the remaining ends use four times the area estimates. Besides
the run area, each estimate uses at most the exterior triangle
of area $w^2/2$ at its own end. The bordering singleton excludes
any window crossing that boundary. This proves~\eqref{mst:sharp:two}.

\begin{lemma}\label{mst:sharp:source}
Immediately before a merge of price $g$, each incident component
avoiding the root has a live run of height at least $g$.
\end{lemma}
\begin{proof}
Take the representative $v$ of Lemma~\ref{mst:lem:project}. If $h<g$,
finiteness and exhaustion allow us to choose $s\in(h,g]$ with
no violation satisfying $X<s$. The original labels capped at $s$
certify the source at height $s$. Put $\xi=\sigma/s$ and
$\eta=W_v/s$. By~\eqref{mst:sharp:budget},
\[
                 \gamma\xi+c\eta<1 .
\]
If $2\xi+\eta<3/2$, then
$(2-\gamma/\sqrt2)\xi+\eta\le1$, since
$2-\gamma/\sqrt2\le\gamma$ and $c\ge1$. Hence~\eqref{mst:sharp:two}
gives $s^2\le J(s)+\gamma^2\sigma^2$.

Otherwise $\xi>(3c/2-1)/(2c-\gamma)>0.68$ and $\eta<\xi$.
Here $\sigma<s$, so the site $v$ has label at least $\sigma$.
Use $v$ itself as the source at height $\sigma$. Indeed, if
$d(v,k)<\sigma$, then $b_k\ge d(v,k)$ by the implication of
Lemma~\ref{mst:lem:labels}. Capping the labels at $\sigma$ preserves
the other required inequalities. Now $W_v<\sigma$ and the
displacement is zero. Applying~\eqref{mst:sharp:two} gives
$J(s)\ge J(\sigma)\ge\sigma^2$. Since
$(1+\gamma^2)(0.68)^2>1$, again $s^2\le J(s)+\gamma^2\sigma^2$.

Both cases yield $J_0(s)\le E+\gamma^2H^2$ because $\sigma\le H$,
contrary to the maximality of $h$.
\end{proof}

\subsection{Weighting the ends separately}\label{mst:sharp:potential}
Use the constants
\[
 b=1.775,\qquad a=b-\tfrac12\sqrt{2b^2-4b+1}.
\]
Then $1<a<b<2$. Replace the run function of Section~\ref{mst:sec:simple} by
\begin{align*}
 l&=\min(L,h/2),\qquad r=\min(R,h/2),\\
 F&=a(L+R)+b(h-l-r)=bY(h)+(a-b)(L+R).
\end{align*}
As before, a component pays $\sum(F-h)$ over its live runs and,
unless it contains the root, their maximum height. We have $F\ge h$
since $L+R\ge l+r$ and $h\ge l+r$. Lemma~\ref{mst:sharp:source}
therefore pays the merge price from the decrease in the maximum
terms when two lists combine.

With all attachment heights temporarily zero, $h=l+r$ on every
singleton. The initial bound in~\eqref{mst:eq:start} is therefore
$2aM-aA+aB/2$. The argument of Lemma~\ref{mst:lem:cost} now charges
at most $b\gamma(B-\Delta)$ to restoring the attachments and
$bc\delta$ to a shortening of size $\delta$. Indeed, with fixed
ends, the increase in $F$ is $b$ times the increase in $Y(h)$.
At a singleton of attachment height $t$, differentiation of
$J_0(h)=\gamma^2t^2$ gives
$\dd Y(h)/\dd t=\gamma^2t/h\le\gamma$ on the smooth pieces
with $t>0$. Continuity covers the endpoints.

At retirement the released amount is at least $F-h$. For fixed
ends this quantity is nonincreasing until $h=2\max(L,R)$
and increasing thereafter, since $b/2<1<b$. At its minimum,
\[
 F-h=(a-b)(L+R)+2(b-1)\max(L,R)
       \ge2(a-1)\max(L,R).
\]
The bottom of each chain retires exactly once and has a virtual
end of weight $D/2$. This accounts for at least $(a-1)B$ in total.

\begin{lemma}\label{mst:sharp:concat}
Concatenating adjacent live runs in one component never increases
its potential.
\end{lemma}
\begin{proof}
Let $p\ge q$ be the heights, and $w$ the length of the step joining
the runs. In this proof write $l=\min(w,p/2)$, $r=\min(w,q/2)$.
The argument of Lemma~\ref{mst:lem:concat} through~\eqref{mst:eq:join}
uses the new $U$ only through its upper bound by the sum of its two
old values plus $2w^2$, and its lower bound by either old value
plus $2w^2$. Both hold with $\gamma H$ in the height formula.
In the change of $F$, the disappearing ends contribute $2aw$.
The term $b(h-l-r)$ uses the remaining change in the clipped
weights and the heights, exactly as in~\eqref{mst:eq:join}. Thus the potential
decrease is at least
\begin{equation}\label{mst:sharp:join}
 2aw+b(p+q-l-r-f)-q,\qquad
 f=\sqrt{p^2+q^2+2w^2-2l^2-2r^2}.
\end{equation}
We check the signs explicitly, as this is where the two coefficients
must be balanced.

If $p\ge q\ge2w$, then $f\ge p$ and~\eqref{mst:sharp:join} is
nondecreasing in $p$. At $p=q$ it is
\[
  (2b-1)q-\sqrt2\,b\sqrt{q^2-w^2}-2(b-a)w\ge0
\]
by Cauchy--Schwarz and $2b^2+4(b-a)^2=(2b-1)^2$.

If $p\ge2w\ge q$, then $f=\sqrt{p^2+q^2/2}$. Expression~\eqref{mst:sharp:join}
is nondecreasing in $p$ and nonincreasing in $q$ since $b/2<1$.
The minimum is attained at $p=q=2w$, covered above.

Finally, if $2w\ge p\ge q$, then
$f=\sqrt{(p^2+q^2)/2+2w^2}\ge p$. Again~\eqref{mst:sharp:join} is
nondecreasing in $p$. At $p=q$ it is concave in $q$. Its endpoint
values are nonnegative, by the first case at $q=2w$ and by
$2a\ge\sqrt2\,b$ at $q=0$.
\end{proof}

\begin{proof}[Proof of Theorem~\ref{mst:thm:sharp}]
The total shortening is at most $M-B$ by Lemma~\ref{mst:lem:geometry}.
Summing the potential changes gives
\begin{align*}
 G&\le 2aM-aA+\tfrac a2 B-(a-1)B+b\gamma(B-\Delta)+bc(M-B)\\
  &=(2a+bc)M+\big(1-\tfrac a2-(c-\gamma)b\big)B-b\gamma\Delta-aA.
\end{align*}
Using $1.55069551<a<1.55069553$ yields the finer estimate.
The first bound follows from $B\ge\Delta$ and $A\ge0$.
\end{proof}

\subsection{Proof of the area estimate with deferred shortenings}\label{mst:sharp:armproof}

We prove Lemma~\ref{mst:sharp:arm} by comparing horizontal and vertical
slices, as in Lemma~\ref{mst:lem:arm}. Here a pair at distance close to
the threshold need not satisfy the inner gap bound. We trim the
slices at a common length $z$ and use the widths in the cutoff
condition to control pairs with large inner gaps. The resulting loss on one side
of $A_0$ is offset by unused area on the other side. We first choose
$z=\alpha$ to locate an interval on the left with a useful distance
bound. A second choice $z=1/\sqrt2$ balances the two sides exactly
in the final estimate.

\begin{proof}[Proof of Lemma~\ref{mst:sharp:arm}]
All notation in this proof is local.
Translate $A_0$ to zero and rescale distances, coordinates and labels
so that the height $t$ becomes one. Discard the sites with $r_j\ge1/2$,
which cannot affect the area. If no remaining interval starts strictly
after zero, every window with $0<y<x<1/2$ is empty, giving area
$1/8$. Otherwise let $i$ be the first remaining site with $\ell_i>0$.
Cap the labels at one. This preserves the label implications and the
inequality $r_j+c_j\ge1$ for $\ell_j>0$.
Write $l=\ell_0$ and $U=1-2r_i\in(0,1)$. For either value of $z$ put
\[
                    a=1-z,\qquad b=2z-1.
\]
Only the remaining sites enter the definitions below.

\lead{An envelope for the slices}
For each $j>0$ with $c_j<z$ and each position $l\le s\le\ell_j$,
start with $q_j(s)=r_j+c_j$. Raise $q_j(s)$ to the maximum of
its initial value and the coordinates $\ell_k$ satisfying
\begin{equation}\label{mst:sharp:arm-raise}
 \begin{gathered}
 k>j,\quad d(j,k)\le c_j,\quad \ell_k>r_j+c_j,\quad r_k-\ell_j<1,\\
 \text{and either }s\le-U\text{ or }2r_k-s<1.
 \end{gathered}
\end{equation}
Such a pair violates the inner gap bound. Since $z\le\alpha$,
the cutoff condition in Lemma~\ref{mst:sharp:arm} gives
\begin{equation}\label{mst:sharp:arm-width}
 W_j,\ W_k\ \ge 2(z-c_j).
\end{equation}
Define
\[
 F(x)=\sup\bigl(\{l\}\cup\{s:q_j(s)<x\text{ for some eligible }j\}\bigr)
             \qquad(l\le x\le1).
\]
Then $F$ is nondecreasing and $F(x)\le x$. Moreover $F(1)\le0$,
since $s>0$ requires $\ell_j>0$, hence $r_j+c_j\ge1$.
For each site $k$ we claim
\begin{equation}\label{mst:sharp:arm-envelope}
 r_k-F(\ell_k)\ge\min(c_k,z),\qquad
 2r_k-F(\ell_k)\ge1\quad\text{if }\ell_k>0 .
\end{equation}
For the contribution $l$ to $F$, we have $c_k\le d(0,k)\le r_k-l$.
For any other contribution $s$ with $q_j(s)<\ell_k$, necessarily $j<k$.
If $d(j,k)>c_j$, the label implication gives
$c_k\le d(j,k)\le r_k-\ell_j\le r_k-s$. If $r_k-\ell_j\ge1$,
then $c_k\le1\le r_k-s$ as well. In each of these cases
$\ell_k>0$ implies $2r_k-s\ge1$ (with $l$ in place of $s$ for
the first contribution), because $r_k+c_k\ge1$.
In the remaining case $d(j,k)\le c_j$ and $r_k-\ell_j<1$.
The threshold could stay below $\ell_k$ only if $2r_k-s\ge1$
by~\eqref{mst:sharp:arm-raise}. Also $\ell_k>r_j+c_j$ violates
the inner gap bound, so $r_k-s>c_j+W_j\ge z$ by the width
estimate. Taking suprema proves~\eqref{mst:sharp:arm-envelope}.

Consider the region $l<x<1$, $F(x)<y<x$. Its vertical and horizontal
slice lengths are $g(x)=x-F(x)$ and $h(y)$, respectively. Intersecting
it with $x-y<z$ gives slice lengths
\[
 p(x)=\min\{g(x),z\},\qquad Q(y)=\min\{h(y),z\}.
\]
Indeed both slices abut the diagonal whenever nonempty. Hence
$\int_l^1 p=\int_l^1 Q$, and $h(y)=1-y$ for $0<y<1$. Write
\[
 D(y)=
 \begin{cases}
  \min\bigl(\{1/2\}\cup\{r_j:\ell_j>y\}\bigr)-y,& l<y<1/2,\\
  0,&1/2\le y<1,
 \end{cases}
 \qquad E(y)=p(y)+2D(y)-Q(y).
\]
The desired area is $\int_l^1 D$, so it suffices to prove
$\int_l^1 E\ge1/4$.

Consider a row $y$ with a first site $j$ satisfying $\ell_j>y$.
We have $D(y)=r_j-y$ and, by monotonicity of $F$,
\[
 \min(c_j,z)\le r_j-F(\ell_j)\le r_j-F(y)=g(y)+D(y).
\]
If $c_j\ge z$, then $g(y)+2D(y)\ge z$. Otherwise
$h(y)\le q_j(s)-y$ for each $y<s\le\ell_j$, since $x>q_j(s)$
forces $F(x)\ge s>y$. An unraised threshold gives
$h(y)\le r_j+c_j-y\le g(y)+2D(y)$. If all thresholds are
raised, then $D(y)\ge W_j\ge2(z-c_j)$ by~\eqref{mst:sharp:arm-width},
so again $g(y)+2D(y)\ge z$.
On rows without a first site, $g(y)\ge y$ and
$D(y)=(1/2-y)_+$ imply $h(y)\le1-y\le g(y)+2D(y)$.
In particular
\begin{equation}\label{mst:sharp:arm-row}
 E(y)\ge (p(y)-Q(y))_+ .
\end{equation}
Indeed when $g(y)\ge z$ this is immediate, and otherwise
$g(y)+2D(y)\ge Q(y)$. From the second part of the envelope we also have
\begin{equation}\label{mst:sharp:arm-posrow}
 g(y)+2D(y)\ge1-y\qquad(0<y<1)
\end{equation}
by applying it to the first site, if present.
Write $M=-F(0+)$. The same estimate at site $i$ in
\eqref{mst:sharp:arm-envelope} gives $U\le M\le-l$.
In what follows $t$ denotes the distance of a negative row from zero.

\lead{The loss on positive rows}
Define
\[
 R_0(t)=(1+t)/2,\qquad
 W=\int_a^1\big(p(x)-\max\{x,1-x\}\big)_+\dd x .
\]
We first show
\begin{align}
 \int_0^1 E&\ge \tfrac14+W-\mathcal L,\label{mst:sharp:arm-right}\\
 \mathcal L&=\int_0^a\min\{a-x,(g(x)-z)_+,(U+x-z)_+\}\dd x .\nonumber
\end{align}
For $0<x<a$ use $Q(x)=z$ and \eqref{mst:sharp:arm-row}--\eqref{mst:sharp:arm-posrow} to
get $E(x)\ge\max\{0,a-x-(g(x)-z)_+\}$. Also
$2D(x)\ge 1-2x-U$ by the choice of $i$. When $g(x)\ge z$ we have
$E(x)=2D(x)$, giving the third term in the minimum. This yields
$a^2/2-\mathcal L$ on this range. On $[a,1/2]$ we have $Q(x)=1-x$
so $E(x)$ dominates the integrand of $W$. On $[1/2,1]$ we have
$D(x)=0$ and $p(x)\ge\min\{x,z\}$, hence
\[
 E(x)=\min\{x,z\}-(1-x)+(p(x)-x)_+ .
\]
The first two terms integrate to $1/4-a^2/2$ and the last term supplies
the remainder of $W$.

The loss counts points on negative rows $y=-t$ with $0<x<a$,
$F(x)<-t$, $z<x+t<1-x$ and $t<U$. Thus $b<t<U$. If $U\le b$
there is no loss and the proof is complete. Otherwise write $T=U-b$.
For $0<t<U$ the row at $-t$ reaches at least $x=0$, so $h(-t)\ge t$.
Slicing at that row gives
\begin{align}
 \mathcal L&=\int_b^U \ell(t)\dd t,\qquad
 \ell(t)=\big(\min\{h(-t),R_0(t)\}-\max\{z,t\}\big)_+,\label{mst:sharp:arm-loss}\\
 \mathcal L_*&=\int_b^U \big(R_0(t)-\max\{z,t\}\big)\dd t
             =T^2/4-(T-a)_+^2/2 .\nonumber
\end{align}
Indeed $x+t$ ranges from $\max\{z,t\}$ up to $R_0(t)$, subject to the row ending at $h(-t)$. In particular $\mathcal L\le\mathcal L_*\le a^2/2$.

\lead{Rows nearest the origin}
Write $P(t)=p(-t)$ for $0<t<-l$. For $0<t<b$, the surplus $W$ pays for all portions of the truncated rows $-t$ beyond $x=(1-t)/2$. In fact, any such point satisfies
\[
            x>(1-t)/2\ge a,\qquad p(x)>x+t .
\]
For each fixed $x$, the possible $t$ lie between $\max\{0,1-2x\}$ and $p(x)-x$. Their total length is at most the integrand of $W$. Hence
\[
 W\ge\int_0^b(Q(-t)-R_0(t))_+\dd t,\qquad
 W+\int_0^b E(-t)\dd t\ge\int_0^b(P(t)-R_0(t))_+\dd t .
\]
The second inequality uses \eqref{mst:sharp:arm-row}. We have $P(t)\ge\min\{z,M-t\}$ by monotonicity of $F$. If $M\ge b+z$, the last integral is $b^2/4\ge a^2/2$, sufficient for the entire loss.

Assume now $M<b+z$, put $X=M-b$ and $e=1/2-b$, and recall that
$0<T\le X<z$. We can separate the part guaranteed by the lower
bound $P(t)\ge\min\{z,M-t\}$ from the extra area $W_2$ as follows.
\begin{align}
 W+\int_0^b E(-t)\dd t
 &\ge B(X)+W_2,\qquad B(X)=\frac{(X-e)_+^2}{3}-\frac{(X-a)_+^2}{2},\label{mst:sharp:arm-front}\\
 W_2&=\int_0^b\big(P(t)-\max\{M-t,R_0(t)\}\big)_+\dd t.\nonumber
\end{align}
Indeed $M-t-R_0(t)$ has positive part supported up to $2(M-1/2)_+/3\le b$, giving the first term of $B$. Truncation at $z$ subtracts $(M-z)_+^2/2$ since $R_0(t)\le z$ here.

\lead{Choosing the cutoff}
Run the estimates above first with $z=\alpha$. If $M\ge(1+U)/2$,
then $X\ge a+T/2$. We show $B(X)\ge\mathcal L_*$, which completes
the proof in this case. Since $X\ge a$, the expression simplifies to
\[
 B(X)=b^2/4-(z-X)^2/6.
\]
For $0\le T\le a$, the difference $B(a+T/2)-T^2/4$ is concave in
$T$ and positive at both endpoints by substitution of $z=0.713$.
For $a\le T\le 2a$ write $w=2a-T$. We have
$\mathcal L_*=a^2/2-w^2/4$ and $z-X\le 3z-2+w/2$. Therefore
\[
 B(X)-\mathcal L_*
 \ge z^2/2-1/4+w^2/4-(3z-2+w/2)^2/6
 \ge z^2/2-1/4-(3z-2)^2/5>0.
\]
The second bound follows by minimizing the quadratic in $w$.
Its last expression
equals $0.0003203$ at $z=0.713$.

Suppose instead that $M<(1+U)/2$ for $z=\alpha$ and write $M'$ for
this value of $M$. We claim there is a site $k$ with
\[
 -M'\le\ell_k\le-U,\qquad c_i\le d(k,i).
\]
For the boundary term $-M'=l$ take $k=0$. Otherwise choose positions
$s\to-M'$ from a fixed site $k$ with $q_k(s)\le0$. This is possible
by finiteness of the sites and of the possible threshold values.
Then $r_k+c_k\le0<\ell_i$, so $k<i$. We have
$r_i-\ell_k\le r_i+M'<1$. For all $s$ the alternative
$s\le-U$ or $2r_i-s<1$ holds. If $d(k,i)\le c_k$,
\eqref{mst:sharp:arm-raise} would give $q_k(s)\ge\ell_i$, a contradiction.
Thus $c_i\le d(k,i)$. In both cases
$1-r_i\le c_i\le d(k,i)\le r_i-\ell_k$, proving $\ell_k\le-U$.

Now repeat the estimates up to \eqref{mst:sharp:arm-front} with $z=1/\sqrt2$,
so that $b^2/4=a^2/2$. The eligible index set shrinks and the
thresholds for remaining indices are unchanged. Hence $M\ge M'$.
As before, $U\le b$ or $M\ge b+z$ suffices, so we may assume
$b<U\le M<b+z$.
All subsequent quantities use this second cutoff. Whenever $0<t<U$,
$j\le i$, and $\ell_j>-t$, we have
\begin{equation}\label{mst:sharp:arm-bridge}
 r_j+c_j\ge\beta,\qquad \beta=(1+U)/2-M.
\end{equation}
Indeed $d(j,i)\le c_j$, since for $j<i$ we have
$d(j,i)\le r_i-\ell_j<r_i+t<1-r_i\le c_i$.
Also $\ell_k\le-U<\ell_j$. Hence
\[
 (1+U)/2\le c_i\le d(k,j)+d(j,i)\le r_j+M+c_j .
\]

\lead{Two estimates on the middle rows}
Put
\[
 N=-F(-U+),\qquad \delta=U+z-N,\qquad \rho=X-T,\qquad c=T/2-\rho .
\]
Thus $\rho=M-U\ge0$, whereas $\delta$ may have either sign. For $b<t<U$ we have $g(-t)\le N-t$. Write $v=U-t$ and
\[
          Y(t)=E(-t)+R_0(t)-\max\{z,t\}-\ell(t).
\]
We can bound the same row in two ways.
\begin{align}
          Y(t)&\ge \min\{(T-v)/2,(\delta-v)_+\},\label{mst:sharp:arm-midone}\\
          Y(t)&\ge \big(c-v-(v-\delta)_+\big)_+ .\label{mst:sharp:arm-midtwo}
\end{align}
For the first bound we show $Y(t)\ge\min\{R_0(t)-z,z-P(t)\}$.
If $h(-t)<z$, then $t<z$ and $\ell(t)=0$, so this holds. Otherwise
the difference $R_0(t)-\max\{z,t\}-\ell(t)$ equals
$(R_0(t)-h(-t))_+$. Since $Y(t)\ge0$, we may assume
$g(-t)<z$ and set $P_0=z-g(-t)=z-P(t)$. Then
$E(-t)=2D(-t)-P_0$. Let $j$ be the first site with $\ell_j>-t$.
It exists and $j\le i$. If $c_j\ge z$ then $D(-t)\ge P_0$ and
$E(-t)\ge P_0$. If $c_j<z$ and some $s\in(-t,\ell_j]$ has an
unraised threshold, $E(-t)\ge h(-t)-z$, which also suffices.
In the remaining case take $s\downarrow-t$ and choose a fixed
maximizing site $k$ in \eqref{mst:sharp:arm-raise} along a subsequence.
For $x>\ell_k$ the definition of $F$ gives $F(x)\ge s>-t$.
Since $s>-t>-U$, the raising condition gives $2r_k-s<1$, whence
\[
 h(-t)\le\ell_k+t\le R_0(t)-W_k.
\]
Also $W_k\ge2(z-c_j)\ge2(P_0-D(-t))$ by
\eqref{mst:sharp:arm-width} and the envelope. Consequently
$Y(t)\ge E(-t)+W_k\ge P_0$. This establishes the stated bound.
Using $P(t)\le\min\{z,N-t\}$ and
$R_0(t)-z=(T-v)/2$ proves~\eqref{mst:sharp:arm-midone}.

For the second bound use the same first site $j$ with $\ell_j>-t$.
We need $g(-t)+2D(-t)\ge t+\beta$. The envelope bounds $\min\{z,c_j\}$. To obtain the stronger estimate,
observe that whenever a position
$s$ with $q_\nu(s)<\ell_j$ is used, either $c_j\le r_j-s$ or the
exceptional case from \eqref{mst:sharp:arm-envelope} gives $2r_j-s\ge1$.
This also holds as a bound on the boundary contribution in the form
$c_j\le r_j-l$. Thus in every case
\[
 r_j-F(-t)\ge\min(c_j,1-r_j).
\]
By \eqref{mst:sharp:arm-bridge} and $\beta\le1$ this proves the desired
$g(-t)+2D(-t)\ge t+\beta$. Thus
\[
 E(-t)\ge t+\beta-z-(g(-t)-z)_+.
\]
Use $g(-t)\le N-t$, $Y(t)\ge0$ and $t+\beta-z=c-v$ to get
\eqref{mst:sharp:arm-midtwo}.

Write $J=\int_b^U Y(t)\dd t$. For $\delta\le c$ integrate
\eqref{mst:sharp:arm-midtwo}, and for $\delta\ge\max\{0,c\}$ integrate
\eqref{mst:sharp:arm-midone}. In the intervening case $c<\delta<0$ use
$Y\ge0$. The result is $J\ge J_*(\delta)$, with
\begin{equation}\label{mst:sharp:arm-middle}
 J_*(\delta)=
 \begin{cases}
 (c+\delta)_+^2/4 & \delta\le0,\\
 c^2/2-(c-\delta)^2/4 & 0<\delta<c,\\
 \delta^2/2 & \max\{0,c\}\le\delta\le T/2,\\
 T^2/4-(T-\delta)_+^2/2 & \delta\ge T/2.
 \end{cases}
\end{equation}
For $0<\delta<c$ the integrand in~\eqref{mst:sharp:arm-midtwo} is
$c-v$ up to $\delta$ and $(c+\delta-2v)_+$ afterwards.
For $\delta\ge T/2$ the minimum in~\eqref{mst:sharp:arm-midone}
changes branches at $v=2\delta-T$ if this is less than $T$.

\lead{Rows farther to the left}
For $u>M$ we have $P(u)\ge\min\{z,N-u\}$ when $u<-l$, by monotonicity. Put $A_*=z-X=3z-1-M$. We claim
\begin{align}
 \int_M^{-l} E(-u)\dd u+W_2&\ge V(\delta),\label{mst:sharp:arm-back}\\
 V(\delta)&=
 \begin{cases}
 (A_*-3\rho-3\delta)_+^2/24&\delta\ge-\rho,\\
 A_*^2/6-(A_*+\rho+\delta)_+^2/8&\delta\le-\rho .
 \end{cases}\nonumber
\end{align}
Consider $M<u<\min\{-l,3z-1\}$. The row at $-u$ cannot reach positive $x$, since $F(0+)=-M>-u$. In the truncated row, points at distance $x+u>(1+u)/3$ from the diagonal have $x=-t$ with
\[
        0\le t<(2u-1)/3\le b,\qquad
        P(t)>u-t>\max\{M-t,R_0(t)\}.
\]
Their total area is at most $W_2$, by integration in $t$. Applying \eqref{mst:sharp:arm-row} as in the first range gives the lower bound
\[
 \int_M^{3z-1}\big(\min\{z,N-u\}-(1+u)/3\big)_+\dd u
  =\int_0^{A_*}\big((A_*-w)/3-(w+\rho+\delta)_+\big)_+\dd w .
\]
Extending the upper limit is valid because $N\le-l$. Integrating at the breakpoint $w=-\rho-\delta$ gives \eqref{mst:sharp:arm-back}.

\lead{Balancing the three ranges}
The three ranges of negative rows used in \eqref{mst:sharp:arm-front},
\eqref{mst:sharp:arm-middle} and \eqref{mst:sharp:arm-back} are disjoint.
The rows between $U$ and $M$ have nonnegative $E$. By the definition
of $Y$, the middle rows contribute $J-\mathcal L_*+\mathcal L$.
Adding the three estimates to \eqref{mst:sharp:arm-right} cancels
$W$, $W_2$ and $\mathcal L$, giving
\[
       \int_l^1 E\ge \tfrac14+B(X)+J+V(\delta)-\mathcal L_* .
\]
Since $J\ge J_*(\delta)$, it suffices to prove
\begin{equation}\label{mst:sharp:arm-target}
 B(X)+J_*(\delta)+V(\delta)\ \ge\ T^2/4-(T-a)_+^2/2 .
\end{equation}
Recall $0<T\le X<z$, $\rho=X-T$, $c=T/2-\rho$ and $A_*=z-X$. Set
\[
              H_0=z-2X,\qquad A_*-3\rho=2c+H_0 .
\]
The two additional terms $J_*$ and $V$ account for different
ranges of negative rows. Keeping both is important when $X$ is
large and $B(X)$ alone falls short of the loss.

For $\delta\ge T$ the term $J_*$ alone suffices. On $[T/2,T]$, $J_*+V$ is concave, since the second derivative of $J_*$ is $-1$ and that of $V$ is at most $3/4$, with continuous first derivatives in the interior. It therefore suffices to consider $\delta\le T/2$.

\lead{Case 1. $X\le z/2$}
Here $H_0\ge0$. For $\delta\le0$ the sum $J_*+V$ is nonincreasing. On $[-\rho,0]$ this follows from
\[
            \frac{(c+\delta)_+}{2}
           -\frac{(2c+H_0-3\delta)_+}{4}\le0 .
\]
On $(-\infty,-\rho]$ the second numerator becomes $(A_*+\rho+\delta)_+$ and the same sign follows from $2c\le A_*-3\rho$.

On $[0,T/2]$, minimizing the two pieces of $J_*+V$ gives the following lower bounds.
\begin{center}
\small
\begin{tabular}{@{}lll@{}}
\hline
Range & Minimizer after extension & Lower bound\\
\hline
$c\le H_0/5$ & $(2c+H_0)_+/7$ & $(2c+H_0)_+^2/42$\\
$H_0/5\le c\le H_0$ & $c$ & $c^2/2+(H_0-c)^2/24$\\
$c\ge H_0$ & $H_0$ & $c^2/2-(c-H_0)^2/12$\\
\hline
\end{tabular}
\end{center}
Here we extend the formula $\delta^2/2$ beyond $T/2$ only for the minimization in the table. To verify it, for $\delta\ge\max\{0,c\}$ the derivative is $\delta-(2c+H_0-3\delta)_+/4$. For $0<\delta<c$ it is $(c-\delta)/2-(2c+H_0-3\delta)_+/4$. The one-sided derivatives at $c>0$ jump upwards. Their signs give the three minima displayed.

We compare these bounds to $T^2/4=(X+c)^2/9$, dropping the subtraction on the right of \eqref{mst:sharp:arm-target}. In the first row the difference is concave in $c$ on $[-X,H_0/5]$. At $-X$ it is nonnegative, and the other endpoint belongs to the second row. For the second row, minimizing over all real $c$ gives the sufficient inequality
\begin{equation}\label{mst:sharp:arm-poly}
     B(X)+(7z^2-32zX+10X^2)/186\ge0.
\end{equation}
The polynomial term decreases up to $e$ and is positive there. On $[e,a]$, multiplying by 186 gives
\[
           72X^2-(32z+124e)X+7z^2+62e^2 ,
\]
whose minimum is $7z^2+62e^2-(32z+124e)^2/288>0.11$.
On $[a,z/2]$ the left side of~\eqref{mst:sharp:arm-poly} is concave
and exceeds $0.002$ at both endpoints.

For the third row the unconstrained minimizer of the difference in $c$ is $(4X-3H_0)/11$. If $X\le7z/16$, it is at or below $H_0$, so we use the common boundary with the second row. For $7z/16\le X\le z/2$, substitution gives
\[
        B(X)-H_0^2/12-X^2/9-(4X-3H_0)^2/396 .
\]
This is concave and exceeds $0.002$ at both endpoints. These numerical comparisons follow, for instance, by enclosing $z$ between $0.70710678$ and $0.70710679$.

\lead{Case 2. $X\ge z/2$}
Write $r=2X-z\ge0$. We have $X>a$, so
\[
                B(X)=b^2/4-A_*^2/6 .
\]
If $T\le a$, then $B(X)\ge B(z/2)>a^2/4$ suffices. Otherwise the right side of \eqref{mst:sharp:arm-target} equals $a^2/2-(2a-T)^2/4$. Since $a^2/2=b^2/4$, it remains to show
\begin{equation}\label{mst:sharp:arm-case2}
        (2a-T)^2/4+J_*(\delta)+V(\delta)\ge A_*^2/6 .
\end{equation}
The derivative formulas in Case 1, now with $H_0=-r$, show that $J_*+V$ is nondecreasing on $[0,T/2]$. We can restrict to $\delta\le0$.

If $r\le5\rho$, then $2(c-\rho)\le A_*$. On $\delta\le-\rho$ the derivative $(c+\delta)_+/2-(A_*+\rho+\delta)_+/4$ is nonpositive, so it suffices to use $-\rho\le\delta\le0$. Cauchy--Schwarz gives
\[
 J_*+V=\frac{(c+\delta)_+^2}{4}
         +\frac{(2c-r-3\delta)_+^2}{24}
 \ge\frac{(5c-r)_+^2}{60}=\frac{(z+X/2-15\rho/2)_+^2}{60}.
\]
Since $2a-T\ge0$, another application of Cauchy--Schwarz,
with weights $15/2$ and $1$, gives
\[
 \frac{(2a-T)^2}{4}+J_*+V
 \ge \frac{(15a+z-7X)^2}{285}\ge\frac{A_*^2}{6}.
\]
Here $15a>6z$, $15a+z-7X\ge7A_*$ and $49/285>1/6$.

If $r\ge5\rho$, then $2(c-\rho)\ge A_*$. On $[-\rho,0]$ the sum $J_*+V$ is convex with nonnegative right derivative at $-\rho$. Thus we need only consider $\delta\le-\rho$. In this range
\[
 J_*+V=\frac{A_*^2}{6}+\frac{(c+\delta)_+^2}{4}
                         -\frac{(A_*+\rho+\delta)_+^2}{8}
       \ge\frac{A_*^2}{6}-\frac{(A_*+\rho-c)_+^2}{4}.
\]
This uses $(v+w)_+^2\le2v_+^2+2w_+^2$. Finally
\[
 (2a-T)-(A_*+\rho-c)=2a-z+(X-3\rho)/2
            \ge 2a-z+(3z-X)/10\ge2a-4z/5>0 .
\]
This proves \eqref{mst:sharp:arm-case2} and completes the proof of \eqref{mst:sharp:arm-target}.

By \eqref{mst:sharp:arm-right} we obtain $\int_l^1 E\ge1/4$, hence
$\int_l^1 D\ge1/8$. Undoing the rescaling proves the lemma.
\end{proof}

\section{Euclidean and planar network metrics}\label{mst:app:geometry}

We prove Theorem~\ref{mst:thm:geometry}. Write $T$ for the output of
ordinal Kruskal, $S$ for a numerical MST, $G=d(T)$, $M=d(S)$ and
$\Delta$ for the diameter.

We first establish a criterion on the two trees. Their union is taken
as a simple graph, with an edge common to both trees drawn only once.

\begin{proposition}\label{mst:prop:embedded-union}
For any plane embedding of $S\cup T$ and any face of perimeter $P$,
we have $G\le 3M-P$. Each traversal of a bridge contributes its
length to the perimeter.
\end{proposition}

\subsection{Savings on walks}

For an edge $e=xy$ of $T$, write $g_e=d(x,y)$ and let $A_e,B_e$ be the
components containing $x,y$, respectively, just before $e$ is accepted.
Every site outside $A_e$ has distance at least $g_e$ from $x$. Indeed,
each strictly shorter pair incident to $x$ has already been processed,
so its endpoints are connected. The same holds at $y$.

Let $s_e$ be the greatest length of an edge of $S$ between $A_e$ and
$B_e$, or zero if there is none. Each edge of $S$ enters exactly one
such list, at the first merger connecting its endpoints. Write
$r_e=\max\{g_e-s_e,0\}$. Since $r_e=0$ on $S\cap T$,
\begin{equation}\label{mst:eq:geo-budget}
                G \le M+\sum_{e\in T\setminus S} r_e .
\end{equation}
Call the edges in $T\setminus S$ \emph{chords}. We will pay for the
residual $r_e$ by replacing a walk with the single step $e$.

\begin{lemma}\label{mst:lem:geo-walk}
Let $e=xy$ be a chord. Every walk from $x$ to $y$ in $(S\cup T)-e$
has length at least $g_e+r_e$.
\end{lemma}

\begin{proof}
The prefix through the first departure from $A_e$ and the suffix from
the last entry into $B_e$ each cost at least $g_e$. These portions of
the walk can overlap only in a single step from $A_e$ to $B_e$. No
other edge of $T$ joins these two components, since an earlier edge
would have connected them and a later edge would have been rejected.
Thus the shared step, if any, costs at most $s_e$. Together with the
triangle inequality this gives the bound $\max\{2g_e-s_e,g_e\}$.
\end{proof}

\subsection{A bound from the perimeter of a face}

\begin{proof}[Proof of Proposition~\ref{mst:prop:embedded-union}]

View a plane drawing of $S\cup T$ on the sphere. Take a thin closed
neighborhood of $S$ made of small vertex disks and narrow strips along
the tree edges. This neighborhood is a disk, as one sees by adding one
leaf at a time. Its boundary traces a closed walk of length $2M$, using
each tree edge twice. Record the two attachment points of each chord
on this boundary. Attachments at one corner of a vertex are given
separate positions in their drawing order, with zero cost between them.

The complementary disk contains the chords as disjoint arcs. They cut
it into regions corresponding to the faces of the drawing. The graph
with one vertex per region and one edge across each chord is a tree,
since each added arc splits a region in two. Root this tree at the
chosen face. Repeatedly remove a leaf other than the root, replacing
the portion of the current boundary walk around that leaf by its
incident chord. This portion contains no remaining attachment in its
interior. The walk consists of tree edges and chords used in earlier
replacements, so Lemma~\ref{mst:lem:geo-walk} gives a saving of at least
$r_e$ for each chord $e$, independently of the order of acceptance.

The final walk follows the boundary of the root face and has length
$P$. Hence the residuals sum to at most $2M-P$. Substituting in
\eqref{mst:eq:geo-budget} proves the proposition.
\end{proof}

\subsection{Euclidean and strictly convex normed planes}

\begin{proof}[Proof of Theorem~\ref{mst:thm:geometry}, part 1]
For every $xy\in S\cup T$ there is no third site $z$ satisfying
\begin{equation}\label{mst:eq:geo-lune}
                  d(x,z)<d(x,y)\quad\text{and}\quad d(y,z)<d(x,y).
\end{equation}
For $S$, one of these shorter edges would reconnect the cut left by
deleting $xy$. For $T$, both would have been processed before $xy$.

Draw all edges as straight segments. By \eqref{mst:eq:geo-lune} no segment
passes through a third site. Suppose two segments cross properly at $p$,
and name them $xy$ and $uv$ so that $xp$ is a shortest one of the four
arms. In a strictly convex norm, the triangle inequality is strict for
noncollinear points. Consequently
\[
  d(x,u)<d(x,p)+d(p,u)\le d(v,p)+d(p,u)=d(u,v),
\]
and likewise $d(x,v)<d(u,v)$. This contradicts \eqref{mst:eq:geo-lune}
for $uv$. The drawing is therefore planar.

Both endpoints of a diameter are extreme points of the convex hull.
Indeed, the hull lies in the closed ball of radius $\Delta$ about
either endpoint, and strict convexity makes the opposite endpoint an
extreme point of that ball. The outer face therefore visits both
sites, so its boundary walk has length at least $2\Delta$.
Proposition~\ref{mst:prop:embedded-union} gives the first assertion.

\end{proof}

\subsection{Planar network metrics}

\begin{proof}[Proof of Theorem~\ref{mst:thm:geometry}, part 2]
The exclusion of a third site satisfying~\eqref{mst:eq:geo-lune}
holds in every metric. Use $d$ also for the network distance at vertices outside $V$.
If all vertices are sites, any internal vertex on a shortest path for
$xy\in S\cup T$ would satisfy \eqref{mst:eq:geo-lune}. Thus the union
is a subgraph of the network.

For a subset of sites with distinct incident distances, choose a shortest
path for each $xy\in S\cup T$ and subdivide network edges as needed to
make each chosen midpoint a vertex. Assign each network vertex to its
nearest site, resolving ties by a common priority order on $V$. Each
site's region is connected. Along a shortest path toward the assigned
site, any closer competitor, or equally close competitor with higher
priority, would also have defeated that site at the starting vertex.

At the midpoint $p$ of the chosen path for $xy$, the only nearest
sites are $x,y$. Indeed, a third site within distance $d(x,y)/2$ of $p$
would have distances at most $d(x,y)$ to both endpoints. Both inequalities
would be strict by the assumption at $x$ and $y$, contradicting
\eqref{mst:eq:geo-lune}. Every vertex strictly between $x$ and $p$ has
$x$ as its unique nearest site, since any rival would also be nearest
at $p$, and $y$ is strictly farther on this half of the path. The other
half satisfies the symmetric assertion. Whichever site receives $p$,
the path contains an edge between the two regions. Contracting all
regions and discarding loops and duplicate edges thus gives a planar
graph containing $S\cup T$. This proves the second
assertion by Proposition~\ref{mst:prop:embedded-union}.
\end{proof}

\section{Tight randomized distortion at aspect ratio two}
\label{mst:sec:bounded}

Suppose all distances between distinct sites lie in $[1,2]$ after
rescaling. Every assignment of lengths from this interval satisfies
the triangle inequality. The difficulty lies in deciding which sets
of edges can be cheap simultaneously under the given rankings.

We prove Theorem~\ref{mst:thm:cube}. The same quantity arises twice
in the proof. On the hard instances every algorithm selects at most
$\frac23(n-1/n)$ unit edges in expectation. A rule based on component
sizes selects at least this many in expectation whenever the unit
edges connect all sites.

\subsection{A spanning tree hidden in the cube}

Let $n=2^h$. Label each site by $h$ bits, with bit 1 least significant.
Each site first lists its $h$ neighbors in the hypercube in increasing
order of the coordinate flipped. The remaining sites follow in a
fixed order induced by a common ordering of the remaining pairs.
Choose a string $s$ of $h-1$ independent fair bits. An
edge in dimension $j$ has cost one if the lower $j-1$ bits of its
endpoints agree with the corresponding prefix of $s$. All other edges
cost two. The two endpoints agree on this test. A failed test at one
site implies failure in every higher dimension there, so the unit edges
form a prefix at every site. The rankings reveal nothing about $s$.

The unit edges form a spanning tree. Indeed, in each block obtained by
fixing the bits above $j$, precisely one unit edge in dimension $j$
connects its two halves. Induct on $j$, starting with singleton blocks.

\begin{figure}[tbp]
\centering
\begin{tikzpicture}[x=1cm,y=1cm,font=\small]
\foreach \a/\b/\lab in {0/0/0,3.1/0/1,0/-2.6/2,3.1/-2.6/3,
                         .84/-.78/4,2.26/-.78/5,.84/-1.82/6,2.26/-1.82/7}{
  \coordinate (v\lab) at (\a,\b);
}
\foreach \i/\j in {1/3,5/7,1/5,2/6,3/7}
  \draw[gray,dashed,thick] (v\i)--(v\j);
\foreach \i/\j in {0/1,2/3,4/5,6/7,0/2,4/6,0/4}
  \draw[sea,very thick] (v\i)--(v\j);
\foreach \i in {0,...,7}
  \node[circle,draw=black!50,fill=white,inner sep=1.7pt] at (v\i){\i};
\node[anchor=west] at (4.25,-1.3) {$\begin{array}{ccl}
 j&\Pr[\text{unit}]&\text{unit edges for }s=00\\[2pt]\hline
 1&1&01,\ 23,\ 45,\ 67\\
 2&1/2&02,\ 46\\
 3&1/4&04
 \end{array}$};
\end{tikzpicture}
\caption{The unit tree for $s=00$ is shown in solid lines. The probability
column averages over all four choices of $s$. Pairs outside the cube
always cost two.}
\label{mst:fig:cube}
\end{figure}

Figure~\ref{mst:fig:cube} shows an example. The probability that an edge
in dimension $j$ has unit cost is $2^{1-j}$.
A fixed output maximizes its expected number of cheap edges by taking
a maximum spanning tree with these probabilities as weights. After
processing the first $j$ dimensions there are $n/2^j$ components.
Thus Kruskal selects $n/2^j$ edges of dimension $j$, and the expected
number of unit edges in any output is at most
\[
      \sum_{j=1}^h \frac{n}{2^j}\,2^{1-j}
                     =\frac23\left(n-\frac1n\right).
\]
The same bound holds after averaging over the algorithm's randomness,
which is independent of $s$. For some fixed $s$, its expected cost is
at least $2(n-1)-\frac23(n-1/n)$. Dividing by the optimum $n-1$
gives the claimed lower bound.

To make all distances distinct, order cube edges by dimension, then
all remaining pairs, resolving ties in a fixed way. Use the induced
tie orders for the common rankings. Let $c$ assign distinct values
in $(1,2)$ increasing in this order. For $0<\eta<1/2$, replace each
metric $d_s$ by $(1-\eta)d_s+\eta c$. All rows remain common and all
distances are distinct. Costs converge uniformly over the finite
family of possible outputs as $\eta$ tends to zero. Letting $h$ grow
proves the lower bound of $4/3$ over all sizes.

\subsection{Sampling from a smallest component}

Start with singletons. Repeatedly choose a smallest component $A$,
breaking ties by label, sample a uniform site in $A$ and join it to
its first-ranked site outside $A$. Call $A$ the source and the other
component the target. The algorithm uses the full rankings and no
knowledge of the distance scale.

Each step can be implemented with one scan of the component sizes
and one scan of a ranking. Even updating all component memberships
after each merge gives total time $O(n^2)$.

\subsection{The matching upper bound}

\begin{proof}[Proof of the upper bound in Theorem~\ref{mst:thm:cube}]
Fix $t\in[1,2]$. Call an edge cheap if its length is at most $t$.
Let $c$ be the number of connected components of the cheap graph,
and $X$ the number of cheap edges selected. A source is \emph{closed}
if it is a union of connected components of the cheap graph. Otherwise
some vertex has a cheap exit, so the conditional probability of success
is at least $1/a$ for $a=|A|$.

For any target size $b\ge a$,
\[
           P(a,b)=\frac23\left(\frac1a+\frac1b-\frac1{a+b}\right)
                     \le \frac1a .
\]
Indeed the expression decreases in $b$ and equality holds at $b=a$.
Let $\mathcal H$ be the history just before sampling and let $I$
indicate that the chosen edge is cheap. The target size $b$ can
depend on the sampled vertex, but $P(a,b)\le 1/a$ for every outcome.
Since the source is fixed given $\mathcal H$,
\[
 \mathbb E[I\mid\mathcal H]\ge
 \mathbb E[P(a,b)\mid\mathcal H]-\mathbf 1_{\{A\text{ closed}\}} .
\]
At each merge $P(a,b)$ is exactly $2/3$ of the decrease in the sum
of reciprocal component sizes. It therefore sums to $\frac23(n-1/n)$
in every execution.

There are at most $c-1$ closed-source steps in every execution.
Initially label each singleton by its vertex. On merging, keep the
target's label. The vertex whose label a component carries has never
belonged to a source. Charge a closed-source step to the cheap
component containing its label. Every vertex of this cheap component
now belongs to a source, so it cannot be charged again. The final
label belongs to a cheap component that was never charged. Hence
\[
                     \mathbb E X\ge \frac23(n-1/n)-(c-1).
\]
Replace cheap edges by length one and all other edges by length two.
The new MST cost is $n-1+(c-1)$, since one can span each cheap component
and then connect them. With $\alpha_n=4/3-2/(3n)\ge1$, the expected cost
of the output in this binary metric is at most
\[
     2(n-1)-\mathbb E X \le \alpha_n(n-1)+(c-1)
                       \le \alpha_n\bigl(n-1+(c-1)\bigr).
\]
Integrating over $1\le t\le2$ recovers every original edge length.
The same output distribution works for every threshold, and the
integral of the binary optimum is at most the cost of a fixed original
MST. This proves the result.
\end{proof}

\section{Forcing expensive connections}\label{mst:app:priority}

We prove Theorem~\ref{mst:thm:priority}. We first specify a metric and
a \emph{reference order} of all pairs. Restricting this order at each
site gives the rankings. An execution using prescribed priorities may
interleave different parts of that order. We will force it to make the
same expensive connections. We permit ties and coincident sites until
the final perturbation.

For a block with its reference order, let $G$ be the cost selected by
Kruskal, let $M$ be the cost of a comparison tree we construct, and
write $Z=G-2M$. A connection costing two in the reference order and
one in the comparison tree contributes zero to $Z$. A connection
costing three instead contributes one.

\subsection{The recursive metric construction}

\paragraph{A starting block with cost ratio close to two.}
Use blocks of diameter one with two marked sites, the origin and the tip,
at distance one. Begin with a unit pair. Take three copies in a row,
connecting consecutive origins by unit edges and consecutive tips by
edges of length two. Use shortest-path distances. After completing each
copy, the order may take both tip edges and then finish by distance.
Indeed every edge from a tip to a different copy costs at least two.
The comparison tree takes the unit edges.

The two outer tips are now at distance four. Any path between them
costs at least two to cross out of the first copy, including the approach,
and at least two to enter the last and reach its tip. The middle origin
is within two of every site. Scale by $1/4$ and use the outer tips as
the new origin and tip. The update is
\[
             (M,Z)\longmapsto ((3M+2)/4,\,3Z/4).
\]
Starting at $(M,Z)=(1,-1)$, after $h\ge1$ steps we have a block $E$
with a center $z$ within $1/2$ of every site, and
\[
       M_0=2-\delta,\qquad Z_0=-\delta,\qquad \delta=(3/4)^h .
\]

\begin{figure}[tbp]
\centering
\begin{tikzpicture}[x=2.24cm,y=0.80cm,font=\small]
  \foreach \i in {1,...,5} {
    \draw[sea,thick] (\i,0.16)--(\i,2.84);
    \foreach \y/\b in {0/W,1.5/Y,3/X}{
      \node[draw=sea,rounded corners=2pt,fill=sea!5,
          minimum width=10mm,minimum height=5.5mm] at (\i,\y) {$\b_{\i}$};
    }
    \fill[rust] (\i,3.36) circle (1.6pt);
    \fill[black!75] (\i,-.36) circle (1.6pt);
    \node[above] at (\i,3.37) {$u_{\i}$};
    \node[below] at (\i,-.37) {$q_{\i}$};
  }
  \foreach \i in {1,...,4} {
    \draw[rust,very thick] (\i,3.36)--node[above] {$3$} (\i+1,3.36);
    \draw[black!75,dashed,thick] (\i,-.36)--node[below] {$1$} (\i+1,-.36);
  }
  \foreach \y in {.75,2.25}{
     \node[right,text=sea] at (1.03,\y) {$2$ vs.\ $1$};
  }
\end{tikzpicture}
\caption{One round before rescaling. Along each vertical arm the legal
order pays two per link and the comparison tree pays one. Between arms
they use the upper and lower bridges, respectively.}
\label{mst:fig:priority-arms}
\end{figure}
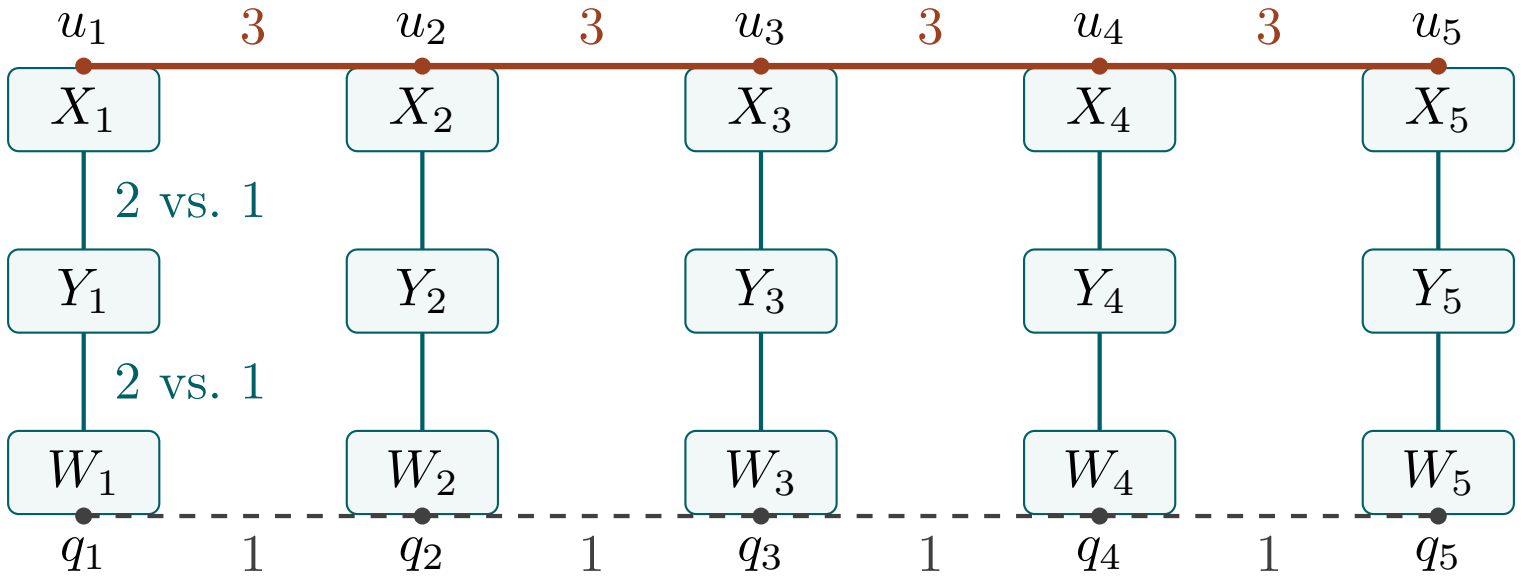

\paragraph{The five arms.}
Start with $D_0=E$. Given $D_j$ with comparison cost $M_j$
and excess $Z_j$, build the five arms in Figure~\ref{mst:fig:priority-arms}.
Work at the indicated scale until the whole assembly is complete.
In each arm, $X_i,Y_i$ are copies of $D_j$. Its third block $W_i$
combines a fresh $E$ with a half-scale copy of $D_j$. Consecutive arms
have two competing connections, one between the tips of the $X_i$
blocks and one between sites in the $W_i$ blocks.

\paragraph{The third block of an arm.}
Suppress the arm index. In the fresh copy of $E$, denote the marked
sites by $v,q$ and the center by $z$. Thus $d(v,z)=d(q,z)=1/2$.
In the half-scale copy of $D_j$, denote the marked sites by $a,r$,
at distance $1/2$. Connect $z$ to $r$ by an edge of length $1/2$,
take shortest paths and cap distances at one. This gives $W$, with
origin $a$ and tip $v$. For $x$ in the full copy and $y$ in the
half-scale copy,
\[
       d(x,y)=\min\{1,\,d(x,z)+1/2+d(r,y)\}.
\]
In particular all crossings incident to $v,q$ or $a$ have length one.
Consequently
\begin{equation}\label{mst:eq:priority-separation}
 d(a,v)=d(a,q)=d(v,q)=1,\qquad
 d(a,x)<1\ \Longrightarrow\ d(x,q)=1.
\end{equation}
For the implication, $x$ must lie in the half-scale copy.
All internal distances at a full-copy site $x$ are at most
$d(x,z)+1/2$, a lower bound on every crossing there. Internal
distances in the other copy are at most $1/2$. We may therefore finish
both internal lists first, take $qa$ and finish the remaining crossings
by distance. The comparison tree uses $zr$ at cost $1/2$, so that
\[
        M_W=M_0+M_j/2+1/2,\qquad Z_W=Z_0+Z_j/2 .
\]

\paragraph{Links and bridges.}
Write $u_i$ for the tip of $X_i$ and $q_i$ for the site $q$ in $W_i$.
Link $X_i$ to $Y_i$ and $Y_i$ to $W_i$.
For a block $U$ write $p_U(x)$ for the distance from $x$ to its origin.
For adjacent blocks $U,V$ along an arm add \emph{every} edge $xy$
from $U$ to $V$, with length
\begin{equation}\label{mst:eq:priority-link}
                  1+\max\{p_U(x),p_V(y)\}.
\end{equation}
Between arms $i$ and $i+1$ add $q_iq_{i+1}$ of length one and
$u_iu_{i+1}$ of length three. Use shortest-path distances in the
resulting graph.

Every crossing between blocks costs at least one. Hence internal
distances remain unchanged. A route using two crossings cannot improve
on~\eqref{mst:eq:priority-link}, and one using just one crossing cannot
improve on it either, since each $p_U$ is $1$-Lipschitz. Starting at a
tip, the first crossing including the approach costs at least two.
This follows from~\eqref{mst:eq:priority-link} for a link and from
$d(v,q)=1$ for a unit bridge. Thus two or more crossings from a tip
cost at least three. In particular the bridges of length three are
shortest paths.

\paragraph{Diameter.}
Within an arm, the distance from $u_i$ to $q_i$ is at least four.
The first crossing costs at least two including its approach. The last
entry into $W_i$ at $x$ and the trip to $q_i$ cost at least
$1+p_{W_i}(x)+d(x,q_i)\ge2$. Assign the values $3(i-1)$ to $u_i$
and $i+3$ to $q_i$. Their difference in each arm has absolute value at
most four. Extend these two values to the arm by taking at each site
the minimum of each assigned value plus the intrinsic distance to the
corresponding site. This gives a $1$-Lipschitz function within the arm.
Across the bridges the differences are exactly the bridge lengths.
Thus the function is $1$-Lipschitz on the whole graph, and
$d(u_1,u_5)\ge12$. Conversely every point in arm $i$ lies within
four of $q_i$, using the unit links between origins. Hence every point
lies within six of $q_3$, proving the diameter claim.

\paragraph{Order of the pairs.}
Omit previously processed edges at every stage.
\begin{enumerate}[itemsep=2pt]
\item Finish the internal lists of all fifteen blocks.
\item Take the ten edges between successive tips along the arms.
\item Process \emph{all} $X_i,Y_i$ crossings, including those of length
two, together with the $Y_i,W_i$ crossings of length strictly below
two, in nondecreasing order of distance.
\item Take the four edges $u_iu_{i+1}$ of length three.
\item Finish in nondecreasing order of distance.
\end{enumerate}
The first two stages are legal by the bounds on crossing lengths.
For the third, any strictly cheaper incident crossing at $X_i$ or $Y_i$
must be among the listed links. An endpoint $x\in W_i$ of a link of
length below two satisfies $p_{W_i}(x)<1$, so
\eqref{mst:eq:priority-separation} prevents it from reaching another arm
for less than two. At the fourth stage every edge of length below
three at $u_i$ stays in $X_i$ or leads to $Y_i$. This verifies legality
even for edges rejected by Kruskal. The ten tip edges and four long
bridges join the fifteen blocks in a tree. Each tip edge has length
two. The comparison tree uses the ten unit links between successive
origins and the four unit bridges $q_iq_{i+1}$.

\subsection{The limiting ratio}\label{mst:sec:priority-limit}

Scale by $1/12$ to obtain $D_{j+1}$, with marked sites $u_1,u_5$.
The ten links and four bridges add $14$ to the comparison cost and
$10\cdot2+4\cdot3=32$ to the selected cost before scaling. Thus
\begin{align*}
 12 M_{j+1}&=\tfrac{25}{2}M_j+5M_0+\tfrac{33}{2},\\
 12 Z_{j+1}&=\tfrac{25}{2}Z_j+5Z_0+4.
\end{align*}
Writing $G_j=2M_j+Z_j$ for the selected cost, we can now evaluate the
ratio. Both $M_j+10M_0+33$ and $Z_j+10Z_0+8$ grow by a factor of $25/24$
in each round. In particular $M_j\to\infty$ and
\[
  \lim_{j\to\infty}\frac{G_j}{M_j}
  =2+\frac{8-11\delta}{55-11\delta}
  \ \xrightarrow[h\to\infty]{}\ \frac{118}{55}.
\]

\subsection{Two priority rules suffice}

It remains to force the expensive connections at every scale when
the topological sort uses a prescribed priority. Two available
pairs must be disjoint because each row is totally
ordered. On integer labels consider the \emph{minimum rule}, which
prefers the pair with smaller minimum endpoint, and the
\emph{maximum rule}, which prefers the pair with smaller maximum
endpoint.

For any fixed $m\ge6$ and all sufficiently large $n$, the given
priority order agrees with one of these rules on disjoint pairs among
some $m$ labels, after ordering these labels appropriately. Indeed,
color each four-element subset by the three comparisons of disjoint
pairs in its induced order. There are at most eight colors. By the
finite Ramsey theorem~\cite{ramsey} take $m$ labels on which the color
is constant. Reverse their order if needed so that, for $a<b<c<d$,
$ab$ precedes $cd$. Then $ac$ precedes $bd$ as well. Otherwise, using
indices among six labels, $46$ precedes $35$, which precedes $24$,
which precedes $13$, contradicting the comparison of $13$ with $46$.
The comparison of $ad$ with $bc$ now specifies the minimum or maximum
rule. We construct an instance of the same size $m$ for either rule
and deal with the other $n-m$ labels at the end.

\subsection{Copies of sites and the ordering of ties}

Give each site extra copies at mutual distance zero, keeping its
original distances to all other sites. The comparison tree connects
copies at zero cost. We keep one ordinary copy of every site. For each
join in the whole recursion, designate a particular expensive pair $H$
and a particular cheap pair $B$ using the following sites.
\begin{center}
\begin{tabular}{@{}lll@{}}
\hline
Join & $H$ & $B$\\
\hline
Consecutive copies in a three-copy step & tips & origins\\
Two pieces of $W_i$ & $q_i a_i$ & $z_i r_i$\\
Adjacent blocks in an arm & tips & origins\\
Consecutive arms & $u_i u_{i+1}$ & $q_i q_{i+1}$\\
\hline
\end{tabular}
\end{center}
Use a fresh copy for each endpoint of each designated pair with one
exception. At $q_i$ use the same copy $Q_i$ for both incident cheap
bridges between arms, when both exist. Denote the designated copies
at $z_i,r_i$ by $C_i,R_i$, and reserve one further copy $b_i$ at
$a_i$. All designations are made before constructing the lists.

\paragraph{Order of the labels.}
Give the smallest labels to the endpoints of expensive pairs, followed
by all sites except the special groups below. The special groups of a
five-arm assembly receive a consecutive range of labels, after all
special groups of its proper descendants. Within one assembly use
the following order, breaking ties inside each group arbitrarily.
\begin{itemize}[itemsep=2pt]
\item For the minimum rule put all $C_i,R_i$ first and then all $Q_i$.
\item For the maximum rule put all $Q_i$ first and then all $C_i$.
In this case each $R_i$ has an ordinary, nonspecial label.
\end{itemize}
The labels of the cheap endpoints on a link or in a three-copy step
are nonspecial, even when another copy of the site is special.

\paragraph{Reference order with copies.}
List all zero edges first. In any execution, before the first positive
edge incident to a site, its endpoint there has already seen every
other copy of that site. Thus the copies are connected before any
positive edge can leave them. Use the recursive stages above with the
designated expensive pairs in place of the original expensive edges.
Include all other copies of each positive edge in the appropriate
remaining stage, using the following tie rules.
\begin{itemize}[itemsep=3pt]
\item On a link or between consecutive copies in a three-copy step,
favor pairs with more endpoints equal to the two designated cheap
copies. On a $Y_i,W_i$ link all length-two pairs except the designated
tip edge still wait until after the bridges of length three.
\item Within $W_i$, the first two crossings are the designated
expensive and cheap pairs, in that order. Among remaining crossings
of equal length put those incident to $C_i$ first. Place $C_i b_i$
last among the length-one crossings at $C_i$. Thus it is the last
internal edge of $W_i$ at $C_i$ and precedes $Q_i b_i$.
\item For copies of a bridge between two arms, favor pairs with more
endpoints equal to the designated copies of that bridge.
\end{itemize}

Finally, for each three-copy join or link write $H=uv$ and $B=ab$,
with $u,a$ in one child and $v,b$ in the other. Make $ua$ last in the
internal row of $u$ and $vb$ last in the internal row of $v$ by
postponing the two edges to the ends of their respective child lists.
Both are diametral in their children. All such requests in a given
child have disjoint endpoints. These copies are fresh and distinct
from any designated or reserved copies inside the child. Thus no
required comparison at a designated or reserved copy inside the child
changes, and strict comparisons are preserved. The reference order
induces the reported rows and in particular certifies acyclicity.

\subsection{Why the expensive pairs come first}

Suppose $B$ is available while its $H$ is unprocessed. Starting at
$H$, follow unprocessed predecessors until reaching an available
pair. This terminates since each step moves earlier in the reference
order. We show in each case that an available pair obtained this way
has higher priority than $B$. Thus the priority rule cannot select
$B$ while $H$ remains unprocessed.
All internal edges of each recursively constructed block precede
external edges at each of their endpoints. Hence any chain of
predecessors of an internal edge stays in the block.

\paragraph{Three-copy joins and links.}
Availability of $ab$ implies that $ua,vb$ have already been
processed. By the final tie rule, $u,v$ have both finished their
internal rows. The edge $uv$ is first among crossings at each of
these two copies, so is itself available. Its two labels are smaller
than either label of $ab$.

\paragraph{The pieces of $W_i$.}
All predecessors of $H$ are internal to the two pieces. Since $C_i R_i$
is available, all such predecessors at $C_i$ or $R_i$ are finished.
Among the current special labels only $Q_i$ can remain in an unfinished
predecessor. No special label from an ancestor occurs in $W_i$.
Indeed $C$ and $Q$ lie in copies of the starting block $E$, and any
inherited $R$ lies at an outer tip of the current assembly, in $X_1$
or $X_5$. All descendant groups have earlier labels. For the maximum
rule every remaining endpoint label is therefore smaller than the
label of $C_i$. For the minimum rule at most one remaining vertex
has a label larger than the smaller of the two labels on $C_i R_i$.
Either rule gives the required preference.

\paragraph{Successive arms.}
All predecessors of $H$ lie inside these two arms. Indeed earlier
expensive inter-arm edges use disjoint copies, and the reference list
has no intervening edge incident to them before $H$.
In each arm, availability of $Q_i Q_{i+1}$ implies that the internal
$W$ edges at $Q$ are finished, in particular $Qb$. Since $Cb$ precedes
$Qb$, the internal $W$ edges at $C$ are finished as well. Neither $Q$
nor $C$ participates in a $Y,W$ link before the expensive inter-arm
edges. Both are at distance one from the origin of $W$, and neither
is the designated tip copy.

For the maximum rule, this removes all incidences with the current
special labels from the unfinished predecessors. No special labels
are inherited from ancestors. For the minimum rule, the current $C,R$
labels precede both $Q$ labels. At most one special copy from above
can occur in the assembly. In fact an inherited $R$ passes only into
an outer $X$ block, whereas a new $R$ can enter a recursive copy only
inside a $W$ block. Hence every unfinished predecessor has at least
one label smaller than both labels of the cheap bridge.
This proves that every designated $H$ precedes its $B$.

\subsection{Accepted edges and strict metrics}

When an expensive pair in a three-copy join, in a link or in $W_i$
is processed, both endpoints have completed their internal rows.
The endpoints of every processed pair are connected, even for a
rejection. Thus each child is connected, and the cheap pair is rejected
when processed later. For a bridge between arms, the designated
endpoint at $u_i$ has seen every site in $X_i$ and $Y_i$.
In particular it has seen the $Y_i$ copy used in the designated
$Y_i,W_i$ tip edge. The latter edge had to occur first, since the
edge from $u_i$ to that copy belongs to the third stage. Its $W_i$
endpoint had seen all of $W_i$. Thus the arm is connected, giving
the same conclusion for the cheap bridge.

We check that no other crossing displaces a designated expensive pair.
\begin{itemize}[itemsep=3pt]
\item On a link or across a three-copy join, write $ab$ for the cheap
pair. For a crossing $xy$ with $x,a$ on the same side,
$d(x,b)\le d(x,y)$. This follows from~\eqref{mst:eq:priority-link} for
links. For the three-copy join the route through the origins has this
property and $d(x,b)\le2$ even when the route through the tips is
shorter. For a pair other than $H,B$, comparisons through $xb$ put
$ab$ before $xy$, using a direct comparison if $x=a$ or $y=b$.
The tie rule favors the required endpoints.
\item For a crossing $xy$ in $W_i$ other than $H,B$, with $x$ in the
full copy, $d(C_i,y)\le d(x,y)$. The edge $C_i y$ occurs no later
than $xy$ by the tie rule, and no earlier than $B$ by the row of $C_i$.
\item Any crossing with a shortest path through a third site at
positive distance from both endpoints follows both subpaths' endpoint
pairs by strict comparisons. Such an edge is rejected. This covers
nonconsecutive copies in the three-copy construction, $X_i,W_i$
crossings and all inter-arm crossings except copies of direct bridges.
Each duplicate bridge follows the designated one by changing one copy
at a time. The zero edges at the duplicate's endpoints already
connect it to the designated pair.
\end{itemize}
These comparisons survive the final postponements. Inside a child,
a postponed pair has two fresh endpoints. It cannot be the designated
pair or an intermediate pair through a designated copy. Postponing a
competitor preserves its place after both. Strict comparisons are
unchanged. After contraction of the zero edges, the only possible accepted
edges are the designated expensive pairs and one edge for each initial
unit pair. At each stage the designated pairs join the constituent
blocks in a tree, so all these pairs are needed. The selected cost
is therefore $G_j$ as in Section~\ref{mst:sec:priority-limit}.

\paragraph{Completing the instance.}
Let $m$ be the number of sites including copies. On the $m$ labels
given by the Ramsey argument use the corresponding construction.
Give any remaining labels mutual distance zero and distance one to
every site in the construction. List all zero pairs once, then the positive pairs on the $m$
sites in reference order, and finally the edges leaving them.
These last edges follow every internal edge at their internal
endpoint. Processing an edge outside the construction cannot make
an internal edge available, so restricting the scan to the $m$
labels preserves the priority rule. At the first such connection its internal endpoint
has already seen every other internal site. Padding thus adds one to
each tree cost if any extra labels are present.

Finally assign auxiliary distances in $(1,2)$, strictly increasing in
the reference order. They define a metric by the triangle inequality.
Adding a sufficiently small positive multiple of that metric preserves
all strict comparisons and resolves all ties in the required order.
All distances are now distinct. The rankings and the selected tree
stay fixed, and the costs of the selected and comparison trees converge
to their original values as the multiplier tends to zero. Choose $h$,
then $j$ large enough for the limiting bound in Section~\ref{mst:sec:priority-limit}
even with a unit of padding, using $M_j\to\infty$. For every sufficiently
large $n$ choose the $m$ labels and then a sufficiently small perturbation.
The comparison tree bounds the numerical optimum from above, proving
Theorem~\ref{mst:thm:priority}. \hfill$\square$

\section{Further lower bounds for spanning trees}\label{mst:app:further}
\subsection{Undominated-edge selection}\label{mst:app:feasible}

The following example illustrates why comparisons through rejected
edges matter.  Consider the rule of Pulyassary~\cite[Algorithm~15]{pulyassary}.
Start with singleton components.  At each step choose any
\emph{undominated} edge $xy$ between components, meaning that each
endpoint ranks the other first among the sites outside its own
component.  We consider distinct distances, so such an edge always
exists.  In particular, a cheapest edge between components qualifies.

Every edge accepted by ordinal Kruskal is undominated at the time of
acceptance.  Allowing arbitrary choices among undominated edges
violates the factor-two guarantee proposed
in~\cite[Conjecture~B.1.3]{pulyassary}.

\begin{theorem}\label{mst:thm:feasible}
For every $\varepsilon>0$ there are arbitrarily large finite metrics
with all pairwise distances distinct and a permitted execution of
undominated-edge selection whose cost exceeds $(3-\varepsilon)$ times
the MST cost.  The unique MST is a path.
\end{theorem}

\begin{proof}
We first allow ties, taking either endpoint to be free to choose any
nearest site outside its component.
Fix integers $m\ge2$ and $h\ge1$.  Begin with a unit path on
$(2m+1)2^h$ sites.  Partition it into $2^h$ consecutive blocks of
$2m+1$ sites, each with its middle site designated as its center.
These are the level-zero blocks.  At each subsequent level pair
consecutive blocks, from left to right.

For a level-$i$ block let $a_i,b_i$ be the distances from its center
to its left and right ends, and let $L_i$ be the distance between
the ends.  All three distances use only edges within the block.
Initially $a_0=b_0=m$ and $L_0=2m$.  To form a level-$i$ block from
two level-$(i-1)$ children, retain the unit path edge between them
and add a shortcut joining their centers with weight
\[
                  w_i=1+\min\{a_{i-1},b_{i-1}\}.
\]
The right end of the left child becomes the new center.
Use the shortest-path metric of the completed graph.  Its unit edges
are exactly the edges of the original path.

\lead{Block distances}
Write $a,b,L$ for the three distances in a child.
A simple path between the two children uses exactly one of their two
connecting edges.  A simple path leaving and returning to the left
child must use both.  Starting at the new center, such a detour must
use the unit edge first.  Consequently
\begin{align*}
 a_i&=\min\{L,1+2a+w_i\},&
 b_i&=\min\{1+L,2b+w_i\},\\
 L_i&=\min\{2L+1,a+b+w_i\}.
\end{align*}
Inductively $a\le b\le a+1$.  Indeed, $L\le a+b$ and $w_i=a+1$
give $a_i=L$ and $b_i=L+1$, proving the induction.
Thus $w_1=m+1$.  With $U_i=L_i+1$ we obtain
\[
 U_0=2m+1,\qquad U_1=3m+2,\qquad
 w_i=U_{i-2},\quad U_i=\min\{2U_{i-1},3U_{i-2}\}\quad(i\ge2).
\]
The ratio $U_1/U_0$ belongs to $[3/2,2]$.  Whenever a successive
ratio belongs to this interval, the next equals three divided by
that ratio and again belongs to the interval.  Hence $U_i=3U_{i-2}$
for $i\ge2$, and shortcut weights increase with the level.

\lead{A permitted execution}
First take the path edges within each level-zero block.  Then take
each level's shortcuts, in increasing order of level.  At a level-$i$
merge, each child is a component.  Consider any path from its center
to the exterior, up to and including the first step out.  Leaving by
a unit edge costs at least $\min\{a_{i-1},b_{i-1}\}+1$ since the
path first reaches an end of the child.  Leaving by a shortcut uses
one of level at least $i$, which alone costs at least $w_i$.
The proposed shortcut realizes this lower bound at both endpoints.
It is therefore undominated in the metric of the entire graph.

The resulting tree has $2m\,2^h$ unit edges and $2^{h-i}$ shortcuts
of weight $w_i$ for each $1\le i\le h$.  Dividing by the length
$(2m+1)2^h-1$ of the spanning path and letting $h$ grow gives
\[
 \frac{2m+\sum_{i\ge1}2^{-i}w_i}{2m+1}
 =\frac{2m+(m+1)/2+U_0+U_1/2}{2m+1}
 =3-\frac{1}{2(2m+1)}.
\]
Here the even and odd tails starting at $i=2,3$ are geometric with
ratio $3/4$.  The limit tends to three with $m$.

\lead{Strict distances}
Order the chosen edges first in execution order, followed by the
remaining edges arbitrarily.  Assign distinct auxiliary lengths in
$(1,2)$ increasing in this order.  They define a metric.  Adding a
sufficiently small positive multiple of it preserves all strict
comparisons and breaks all ties.  At each prescribed step every
earlier chosen edge is already internal.  Thus the new tie order
makes the intended edge the unique cheapest eligible choice at
each of its endpoints.  The path remains the unique MST.  Taking
$m$ large, then $h$ large, then the perturbation small gives the
claim.
\end{proof}

The quantifier over executions matters.  At the first shortcut $uv$,
let $p,q$ be the adjacent ends of the two children, with $p$ in the
child containing $u$.  Before perturbation
$d(p,q)=1<d(u,p)=m<d(u,v)=m+1$.  These comparisons persist after
perturbation.  In every full order $pq$ precedes $up$, which precedes
$uv$.  Also $qv$ precedes $uv$ since $d(q,v)=m$ before perturbation.
Thus $up,pq,qv$ already connect the ends of $uv$ when ordinal Kruskal
processes it, and the shortcut is rejected.

\subsection{Additional edge comparisons}
\label{mst:app:comparisons}

The deterministic lower bound of Ghassemi et al.~\cite[Theorem~1]{gss}
and the randomized lower bound of Theorem~\ref{mst:thm:cube} are robust
to additional information. Each extra query may compare any two
edges, and later queries may depend on earlier answers.

\begin{proposition}\label{mst:prop:comparisons}
An algorithm given all the rankings and allowed $o(n)$ additional
edge comparisons has worst-case distortion at least $3/2$ if
deterministic and at least $4/3$ if randomized, as suprema over
input sizes. The randomized bound holds at aspect ratio at most two.
\end{proposition}

\begin{proof}
Let a family on $m=2^h$ sites have common rankings, common optimum
$A$ and diameter at most $D$. For the deterministic case, let $B$
be a bound such that every fixed output tree costs at least $B$ on
some member of the family. For the randomized case take a distribution
on the family such that every fixed tree has expected cost at least $B$.
We use the following data, writing $F_1=F_2=1$ for the first two
Fibonacci numbers.
\begin{center}
\begin{tabular}{@{}llll@{}}
\toprule
Family & $A$ & $B$ & $D$\\
\midrule
Fibonacci~\cite[Lemma~4]{gss} &
$2m-F_{h+3}$ & $3m-F_{h+4}$ & $F_{h+1}$\\
Cube (Appendix~\ref{mst:sec:bounded}) &
$m-1$ & $(4/3-2/(3m))(m-1)$ & $2$\\
\bottomrule
\end{tabular}
\end{center}
Use $b$ disjoint copies and set every distance between copies to $D$.
This gives a metric with a common profile by putting sites in the same
copy first. Transform any output into a tree connecting each copy
internally. While a copy has two internal components, add an internal
edge joining them and remove a cross-copy edge from the resulting
cycle. Use labels alone to make the choices. No step increases cost.
The transformed tree uses exactly $b-1$ cross-copy edges.

A single query inspects internal distances in at most two copies.
For a deterministic algorithm, answer from fixed instances and choose
a hard realization for each untouched copy after the output is known.
For a randomized algorithm choose independent uniform cube secrets.
Conditional on the random tape and transcript, every untouched
secret retains its original distribution, since the transcript
places no restriction on it. The algorithm's output before the
transformation costs at least as much as the transformed tree.
With at most $q$ queries, the lower bound on the resulting ratio,
in expectation in the randomized case, is
\[
         1+\frac{(b-2q)_+(B-A)}{bA+(b-1)D}.
\]
The denominator is the common optimum, by the same tree transformation.
Averaging over the secrets gives a fixed instance with at least this
expected ratio. First let $b$ grow for fixed $m$, so $q/b\to0$.
Then let $m$ grow. In both families $D/A\to0$, proving the claims.
\end{proof}

\subsection{Doubling dimension}

\begin{remark}\label{mst:rem:doubling}
A metric has doubling dimension at most $D$ if each ball of radius
$r>0$ can be covered by at most $2^D$ balls of radius $r/2$.
The deterministic lower bound of $3/2$ already holds for $D=3$. In the Fibonacci family of~\cite{gss},
a level-$j$ block has $2^j$ sites and distances across its two halves
in $[F_j,F_{j+1}]$. Each ball of radius $r\ge1$ lies in a level-$j$
block, where $j$ is the largest index up to $h$ with $F_j\le r$.
For $j\ge4$, the eight subblocks three levels below have diameter at
most $F_{j-2}\le r/2$. For $j\le3$ use singletons, as also for $r<1$.
Thus eight half-radius balls suffice. Here we use the original
instances allowing ties.
\end{remark}

\section{Extension to metric Steiner tree}\label{mst:sec:steiner}

Let $K$ be a specified set of $k\ge2$ terminals among the sites $V$.
The output may use any of the other sites as Steiner vertices.
Write $\operatorname{st}(d)$ for the optimum cost. Each site,
including each optional one, supplies a ranking of all the others.

\subsection{Upper bounds from the terminal tree}

\begin{corollary}\label{mst:cor:steiner}
Ordinal Kruskal on the terminal rankings restricted to $K$ gives a
Steiner tree with distortion at most
\[
          11.26510(1-1/k)-4.61298/k .
\]
In the Euclidean plane the distortion is at most $2\sqrt3$.
\end{corollary}
\begin{proof}
Let $M_K$ and $\Delta_K$ denote the weight of a numerical terminal
MST and the diameter of the terminal set. Double an optimal Steiner
tree and shortcut its Euler tour to a cyclic tour of the terminals.
Deleting the longest of the $k$ steps gives the classical bound
$M_K\le 2(1-1/k)\operatorname{st}(d)$, as in the terminal metric
closure approach of~\cite{kmb}. This also works for $k=2$, using
both directions of the terminal pair. Apply Theorem~\ref{mst:thm:main}
on $K$ and use $\Delta_K\ge M_K/(k-1)$.

For the planar Euclidean claim, let $L$ be the minimum length when
Steiner points are allowed anywhere in the plane. Bardamov's Steiner ratio
theorem~\cite[Theorem~1.1]{bardamov} gives
$L\ge(\sqrt3/2)M_K$. Thus Theorem~\ref{mst:thm:geometry} gives cost at
most $3M_K-2\Delta_K\le 2\sqrt3\,L-2\Delta_K$.
In particular $L\le\operatorname{st}(d)$ gives the claim for the
specified optional sites.
\end{proof}

\subsection{Lower bounds and the role of randomization}
Even if each site reports its complete ranking, the algorithm may
have to guess which optional site makes a useful junction. This
effect occurs already with six terminals and six optional sites.
In the construction of Theorem~\ref{mst:thm:steinerlower}, every terminal
orders the six optional sites cyclically from a different starting
point. The location of a hidden cutoff determines which edges have
cost one and which have cost two. Each realization has a star of
cost six. Every fixed output costs at least ten in some realization,
and every randomized output costs at least $17/2$ in expectation
in some realization.

These instances have aspect ratio two, the same setting in which
we determined the optimal randomized MST distortion. For this class
let $\rho_{\rm MST}^{\rm rand}$ and $\rho_{\rm ST}^{\rm rand}$ denote
the optimal worst-case randomized distortions over all input sizes.
Write $\rho_{\rm ST}^{\rm det}$ for the deterministic Steiner analogue.

\begin{corollary}\label{mst:cor:gap}
On metrics of aspect ratio at most two,
\[
 \rho_{\rm MST}^{\rm rand}=\frac43
 <\frac{17}{12}\le \rho_{\rm ST}^{\rm rand}\le\frac85
 <\frac53\le \rho_{\rm ST}^{\rm det}.
\]
\end{corollary}
\begin{proof}
Theorem~\ref{mst:thm:cube} gives the equality. The six instances above
give the two Steiner lower bounds by Theorem~\ref{mst:thm:steinerlower}.
For the randomized upper bound, Theorem~\ref{mst:thm:steineraspect}
below uses finite minimax to obtain a
distribution on trees for each profile. The argument gives no
polynomial running-time guarantee.
\end{proof}

Thus allowing optional sites strictly increases the optimal randomized
distortion, and randomization strictly improves the optimal guarantee
for Steiner tree on this class.

\subsection{Six indistinguishable instances and the deterministic bound}\label{mst:app:steinerlower}

\begin{theorem}\label{mst:thm:steinerlower}
Every deterministic ordinal algorithm for metric Steiner tree has
distortion at least $5/3$, and every randomized one has distortion at
least $17/12$. Both bounds hold with six terminals, six optional sites
and distances in $\{1,2\}$. They also hold as suprema when all
pairwise distances are distinct and the aspect ratio is at most two.
\end{theorem}

\begin{proof}[Construction and proof of the deterministic bound]
Index the terminals $t_i$ and optional sites $s_j$ by the residues
modulo six. Let $r_{ij}\in\{0,\ldots,5\}$ be the clockwise offset
from $i$ to $j$, so $r_{ij}\equiv j-i\pmod 6$. For a hidden index $h$,
give every pair of terminals and every pair of optional sites distance
two. Set
\[
 d_h(t_i,s_j)=
 \begin{cases}
 1 & \text{if }r_{ij}\le r_{ih},\\
 2 & \text{otherwise}.
 \end{cases}
\]
These are metrics since every nonzero distance is either one or two.
Every terminal sees the optional sites in increasing order of $r_{ij}$.
At $s_j$, order the terminals by the same offsets $r_{ij}$.
Indeed, $d_h(t_i,s_j)=1$ precisely when $r_{ij}+r_{jh}<6$, so the
unit edges form a prefix at $s_j$ as well. At each vertex put the
vertices of its own type last in any fixed order. All six instances
therefore give the same rankings. Their common optimum is six.
The star at $s_h$ attains this cost, a tree using any optional site
has at least six edges, and a tree on the terminals alone costs ten.

It suffices to analyze trees whose edges all join opposite types,
together with the terminal-only option. Indeed, if a tree uses an
optional site, deleting a same-type edge splits it into two parts.
One part contains a vertex of the opposite type. Join that vertex
to the deleted edge's endpoint in the other part. This removes a
same-type edge without increasing the cost in any of the six metrics.
Iterating gives the claimed reduction.

\paragraph{A fixed tree.}
Let $J$ index the $q\ge1$ optional sites in such a bipartite tree.
Assign each terminal to the first member of $J$ encountered clockwise
from its own index, including that index. Denote the group assigned
to $j$ by $G_j$, and write $b_j$ for the number of edges of the tree
from $s_j$ to terminals outside $G_j$. Identifying each $G_j$ with
$s_j$ leaves a connected graph on $q$ vertices. Consequently
$\sum_{j\in J} b_j\ge q-1$.

In instance $h=j-1$, each terminal in $G_j\setminus\{t_j\}$ reaches
$h$ clockwise before any chosen site. All its incident tree edges
therefore cost two. In the same instance the only unit edge at
$s_j$ goes to $t_j$, so the $b_j$ edges leaving the group also cost
two. These counts are disjoint. Summing over $j\in J$ gives at least
$6-q+(q-1)=5$ occurrences of cost-two edges across these $q$
instances. One instance costs at least
\[
                 5+q+\left\lceil 5/q\right\rceil\ \ge\ 10.
\]
A terminal-only tree matches this worst-case cost. Since the optimum
is six, the deterministic lower bound follows.
\end{proof}

\subsection{The randomized lower bound}

\begin{proof}[Proof of the remaining claims of Theorem~\ref{mst:thm:steinerlower}]
Retain the six instances and the reduction to bipartite trees.
The terminal-only option always costs ten.
Let $h$ be uniform. The mean cost of a terminal--site edge is
$1+r_{ij}/6$ since precisely $r_{ij}$ choices of $h$ make it
expensive. We show that every fixed tree has mean cost at least $17/2$.

For $q=1$ the offsets sum to $0+1+\cdots+5=15$, giving equality.
For $q=2$, let the two clockwise gaps be $a$ and $6-a$, with
$1\le a\le3$. Taking the first available site for each terminal
gives the smallest possible sum of six offsets,
$\binom a2+\binom{6-a}2$. Exactly one terminal has degree two. Its two offsets differ by
$a$ or $6-a$, so its second edge has offset at least $a$. Thus the
seven edges have total offset at least
$\binom a2+\binom{6-a}2+a\ge9$, giving mean cost at least $7+9/6$.
For $q\ge3$ there are at least eight edges and at most $q$ have
offset zero. Their total offset is at least $(5+q)-q=5$, which
suffices.

The output distribution is independent of $h$. Averaging first over
the six instances and then over the output proves that one fixed
instance has expected cost at least $17/2$. Choosing a uniformly
random star center matches this value in every instance by cyclic
symmetry. Dividing the two worst-case costs by six proves the bounds.

\paragraph{Strict distances.}
Choose a single auxiliary metric $c$ with distinct distances in $(1,2)$.
Order the terminal--site pairs by increasing offset, breaking ties
arbitrarily, then put all same-type pairs last. Use this order to
assign the increasing values of $c$. For $0<\eta<1/2$, the metrics
$(1-\eta)d_h+\eta c$ have distinct distances in $(1,2)$ and still
induce a common ranking profile. The cost of each tree converges
uniformly over the finite family to its original cost. The fixed-tree
and uniform-average bounds therefore persist in the limit, as the
optimal costs tend to six.
\end{proof}

The bounds also persist for arbitrarily large terminal sets if the
aspect ratio is unrestricted. Replace each vertex by a cluster of
copies of its own type, keeping the original distances between
clusters and using a common small positive distance within each.
The rankings can be refined consistently by the same perturbation
argument. Contracting each cluster in an output tree and deleting
redundant edges gives an original feasible tree of no greater cost
before perturbation. Conversely, a star at the hidden center extends
to all terminal copies by adding edges within clusters. For every
fixed cluster size the extra cost tends to zero with the within-cluster
distance.

\subsection{A randomized upper bound for aspect ratio at most two}

To give a single randomized rule for all metrics with the same
rankings, we first find a response to each distribution over
compatible metrics with distances in $\{1,2\}$. A threshold argument
then extends the guarantee to the whole class.

\begin{theorem}\label{mst:thm:steineraspect}
For each profile of local rankings there is a distribution on feasible
Steiner trees of expected cost at most $\tfrac85\operatorname{st}(d)$
simultaneously for every compatible metric $d$ of aspect ratio at
most two.
\end{theorem}

\begin{proof}
First consider the finite set of compatible metrics with distances
in $\{1,2\}$ on distinct pairs. Fix any probability distribution on this set
and let $D,D'$ be independent samples. Let $T_D$ be an optimum tree
for $D$, breaking ties by a fixed rule. Put $N=k-1$ and let $s$ and
$h$ be the expected numbers of optional sites and cost-two edges,
respectively, in $T_D$ under $D$. Then
$\mathbb{E}\operatorname{st}(D)=N+s+h$.

Root every sampled tree at the same terminal. Each other terminal
$v$ has a parent edge $e_v(D)$. Put $p_v=\Pr[D(e_v(D))=1]$.
When both sampled parent edges have cost one in their own metrics,
the earlier of them in the common ranking at $v$ has cost one in
both metrics. Independence and symmetry thus give
\[
 \Pr[D'(e_v(D))=1]\ \ge\ p_v^2/2\ \ge\ p_v-1/2 .
\]
The $N$ terminal parent edges are distinct, so $\sum_v p_v\ge N-h$.
Crediting the unit edges among them against a cost of two per edge
gives
\[
 \mathbb{E} D'(T_D)
 \ \le\ 2(N+s)-(N/2-h)=\tfrac32 N+2s+h .
\]
Use the sampled tree with probability $4/5$ and any fixed tree on
the terminals alone with probability $1/5$. The resulting expected
cost under $D'$ is at most
\[
 \tfrac45\bigl(\tfrac32N+2s+h\bigr)+\tfrac15(2N)
 \ \le\ \tfrac85(N+s+h).
\]
This supplies a response to every distribution on binary metrics.
Applying the finite minimax theorem to the payoff
$d(T)-\tfrac85\operatorname{st}(d)$ gives a single distribution
on trees with nonpositive expected payoff against every such metric.

Finally, rescale any compatible metric of aspect ratio at most two
to have all nonzero distances in $[1,2]$. For $1\le t\le2$ set
$d_t(e)=1+\mathbf{1}\{d(e)>t\}$ on distinct pairs. Each $d_t$ is a
compatible binary metric and $d(e)=\int_1^2 d_t(e)\,\mathrm{d}t$.
For $T$ sampled from the preceding distribution and $U$ optimal for
$d$, we obtain
\[
 \mathbb{E}d(T)
 \le \tfrac85\int_1^2\operatorname{st}(d_t)\,\mathrm{d}t
 \le \tfrac85\int_1^2 d_t(U)\,\mathrm{d}t
 =\tfrac85\operatorname{st}(d).
\]
\end{proof}

The distribution can be computed from the rankings alone by solving
the finite minimax game. Its explicit formulation can have exponentially
many strategies.

\subsection{A common global order on a tree metric}\label{mst:app:optional}

\begin{remark}\label{mst:rem:optional}
On tree metrics the MST can be recovered exactly from the local
rankings~\cite[Theorem~3]{gss}. The conclusion changes when one
site is optional, even if the algorithm may also compare disjoint
edges.

Even given the complete ordering of pairwise distances on four
sites in a tree metric, deterministic and randomized Steiner
distortions are at least $4/3$ and $6/5$, respectively.

Take a star whose center is unlisted. Three arms of length one
lead to terminals, and an arm of length $x\in(0,1)$ leads to an
optional site $s$. The global order always puts the three pairs
incident to $s$ before the three terminal pairs. Fix the same
order within each group for every $x$. An output using
$s$ with degree at most two can be pruned or shortcut to a
terminal tree without increasing cost. Thus the two possibilities
have costs $4$ and $3+3x$, the latter being the star centered at $s$.
If the star is used with probability $p$, taking $x$ to zero and to
one gives limiting ratios
\[
                    1+(1-p)/3,\qquad 1+p/2.
\]
Minimizing their maximum gives $p=2/5$ and value $6/5$. Restricting
to $p\in\{0,1\}$ gives $4/3$. The same limits are possible with
a common strict order. Choose $x=\varepsilon$ and $1-\varepsilon$
and perturb the three terminal arm lengths to
$1+\varepsilon^2 2^i$ for $i=1,2,3$. For sufficiently small
$\varepsilon$ both instances have the same strict order.
\end{remark}

\section{Lower bounds for minimum cuts and peer selection}\label{min:cyclic}

We give two common profiles. The first shows why deterministic rules
cannot improve on two. The second proves Theorem~\ref{min:lower} against
randomized rules. Since peer selection is a special case of zero-decisive
voting, the lower bounds apply to that problem as well.

\subsection{Two groups for deterministic rules}

\begin{proposition}\label{min:det}
Every deterministic ordinal rule for peer selection or metric Min-Cut
has worst-case distortion at least $2$.
\end{proposition}
\begin{proof}
Partition $2m$ vertices into two groups of size $m\ge2$. Every vertex
ranks its own group first. In either group we may set all internal
distances to $\varepsilon\in(0,1)$, leaving every other distance one.
Both choices give metrics compatible with the same profile. By
Lemma~\ref{min:singleton} the optimum is $m+(m-1)\varepsilon$.

Fix the output cut. If it splits a group, choose the \emph{other}
group to have internal distances $\varepsilon$. Writing $j$ for the
number of members of the split group on one side, the cut contains
at least
\[
            j(m-j)+m\min(j,m-j)\ \ge\ 2m-1
\]
unit edges, since $1\le j\le m-1$. If neither group is split, the cut
costs $m^2$. Let $\varepsilon$ tend to zero and then $m$ tend to infinity.
A deterministic peer rule would give a deterministic cut of the same
cost by isolating its output.
\end{proof}

\subsection{Cyclic rankings for randomized rules}

\begin{proof}[Proof of Theorem~\ref{min:lower}]
Take $m$ centers labeled modulo $m$ and $N=m^2$ ordinary vertices.
Assign each cyclic shift of $(0,1,\ldots,m-1)$ to $m$ ordinary
vertices.
Fix $1\le k<m$. Each ordinary vertex ranks the first $k$ centers in
its shift, then the other ordinary vertices, and finally the remaining
centers. A center $y$ ranks ordinary vertices by the position $j$ of
$y$ in their shifts, inserting all other centers just after position
group $k$. We describe a common tie refinement below.

\head{Hiding a center}
Choose a center $x$. Distinct vertices of the same class have distance
two. For an ordinary vertex let $p$ denote the position of $x$ in its
shift. Its distance to the center in position $j$ is given by
\[
 \begin{array}{c|ccc}
     & j\le p & p<j\le k & j>k\\ \hline
 p\le k & 1 & 2 & 3
 \end{array}
 \qquad\qquad
 \begin{array}{c|cc}
     & j\le p & j>p\\ \hline
 p>k & 2 & 4
 \end{array}
\]
where positions start at one. The ordinary rankings are respected.
To check a center's ranking, fix $y$ and let $\ell=(x-y)\bmod m$,
with $0\le\ell<m$. For $j\le k$ its distance to an ordinary vertex is
one if $j+\ell\le k$ and two otherwise. For $j>k$ the distance is
two, three or four according as $j+\ell$ lies in $[1,m]$, $(m,m+k]$
or $(m+k,2m]$. The distances thus respect every center's ranking for
every $x$.

Each mixed triangle has one side of length two. The two cross-class
lengths sum to at least two, and their difference is at most two.
Indeed lengths one and four cannot share an ordinary endpoint by the
table. Sharing a center would require both $\ell<k$ and $\ell>k$.
This proves the triangle inequalities.

\head{One refinement for all scenarios}
Order the cross-class edges with $j\le k$ by $j$, then all within-class
edges, then the remaining edges by $j$, breaking ties by labels.
Giving the edges strictly increasing lengths in $(1,2)$ along this
order defines a metric. Adding the same sufficiently small positive
multiple of it to every scenario breaks all ties as specified and
preserves all strict comparisons. For each fixed $m$ the perturbation
can be made arbitrarily small. This auxiliary edge order only
resolves ties. All scenarios now agree on the local rankings, even
though they may order disjoint edges differently.

\head{Averaging over the hidden center}
Work first with the unperturbed distances. The degree of $x$ is always
\[
                         2(m-1)+N(2-k/m).
\]
With $x$ uniform, all centers have the same mean degree and all ordinary
vertices have the same mean degree, by cyclic symmetry. The average
cross-class distance $Q$ is obtained by summing the table over $p,j$,
\[
 Q=\frac{\sum_{p=1}^{k}(3m-k-p)+\sum_{p=k+1}^{m}(4m-2p)}{m^2}
  =\frac{3m^2-mk-k^2/2+k/2-m}{m^2}.
\]
The mean degrees are $2(m-1)+NQ$ for a center and $2(N-1)+mQ$ for an
ordinary vertex. A lottery on the common profile has expected cost
at least the smaller of these numbers, averaged over $x$. For a
lottery over cuts the same conclusion follows from
Lemma~\ref{min:singleton}, applied to the mean metric.

The hidden center's degree bounds the optimum from above in every
scenario. Thus some scenario forces distortion at least
\[
 \frac{\min\{2(m-1)+NQ,\;2(N-1)+mQ\}}{2(m-1)+N(2-k/m)} .
\]
The same lower bound holds in the limit of vanishing perturbations,
since the profile is common and cut costs vary continuously. Finally
take $m\to\infty$ with $k/m\to t=\sqrt3-1$. The ratio tends to
\[
            \frac{\min\{2,\,3-t-t^2/2\}}{2-t}
            =1+\frac1{\sqrt3} .
\]
\end{proof}

\section{The Max-Cut comparison}\label{max:appendix}

We continue with the uniform vertex masses and normalized weights of
Section~\ref{max:sec}. The two parts of the proof use different
properties of the pivot law. When the smaller side is very small,
the upper bound on each pivot probability suffices. For all other
balances we prove the local inequality that makes stationary
averaging possible.

\subsection{A small side of the comparison cut}\label{max:small-proof}

\begin{lemma}\label{max:small}
For the selection probabilities of Section~\ref{max:walk}, any law
$\pi$ satisfying $\pi_p\le 9/(5n)$ gives
$\E_{p\sim\pi}P_p\ge (1-H)C$ whenever $a\le1/128$.
\end{lemma}

\begin{proof}
For a vertex $i$ let $D_i=\int_B d(i,j)\dd j$. Thus
$\int_A D_i\dd i=C$ and $\int_B D_i\dd i=2I_B$. Fix a pivot $p$
and abbreviate $h_i=h_p(i)$ and $s_i=1-h_i$. The mass missed on
the small side and its contribution to $C$ are respectively
\[
       L=\int_A s_i\dd i,\qquad Z_p=\int_A s_iD_i\dd i .
\]
Write $x=\int_B h_i\dd i=H-a+L$, $y=\int_B s_i\dd i=b-x$, and
$P_{BB}=\int_B\int_B h_i s_j d(i,j)\dd j\dd i$. We first show that
the loss relative to $(1-H)C$ can be controlled by $Z_p$.

Averaging the triangle inequality through $B$ gives
$b\,d(i,j)\ge D_i-D_j$. Split the contribution from edges meeting
$A$ according to which endpoint on $A$ is selected, counting an
internal edge of $A$ from its selected endpoint. This gives
\begin{align*}
 P_p-P_{BB}
 &=\int_A h_i\int_V s_j d(i,j)\dd j\dd i
    +\int_A s_i\int_B h_j d(i,j)\dd j\dd i,\\
 b(P_p-P_{BB})
 &\ge (1-H)(C-Z_p)-(a-L)\left(Z_p+\int_B s_jD_j\dd j\right)
       +xZ_p-L\int_B h_jD_j\dd j\\
 &\ge (1-H)C-(1-2H+2a-2L)Z_p-2aI_B .
\end{align*}
The last inequality uses $a-L,L\le a$ and $s_j+h_j=1$.

Both $x$ and $y$ lie in $[1/3,2/3]$, since
$7/20\le H\le2/5$ and $a\le1/128$. By averaging the distance
between two points of the selected mass through the unselected mass,
\[
 \frac12\int_B\int_B h_i h_j d(i,j)\dd j\dd i
      \le \frac{x}{y}P_{BB}.
\]
Indeed, integrate $d(i,j)\le d(i,k)+d(k,j)$ against
$h_i h_j s_k$ on $B^3$. Exchanging $h$ and $s$ gives the
corresponding bound for the unselected mass, so
\[
 I_B\le (1+x/y+y/x)P_{BB}\le 4P_{BB}.
\]

It remains to bound the expected missed weight $Z_p$. For $p\in A$
use $Z_p\le C$. For $p\in B$, consider an $i\in A$ with $s_i>0$.
The first eighth of row $p$ lies in the interval of selection
probability one. Thus at least $1/8-a$ mass of $B$ has distance
from $p$ at least $d(p,i)$. This is true even when the slot of $i$
is split at a boundary. Hence $D_p\ge(1/8-a)d(p,i)$, and
\[
 D_i\le b\,d(p,i)+D_p
      \le\left(1+\frac{b}{1/8-a}\right)D_p\le10D_p .
\]
We have $Z_p\le10aD_p$ for $p\in B$. Applying the pivot bound to
both sides of the comparison cut yields
\[
 \E_\pi Z_p\le \frac95 aC+\frac95\,10a\int_B D_p\dd p
             =\frac95 aC+36aI_B .
\]
Since $1-2H+2a\le1/3$, the preceding inequalities give
\[
 b\,\E_\pi P_p
 \ge (1-H-3a/5)C+(b/4-14a)I_B
 \ge b(1-H)C .
\]
Here $1-H\ge3/5$ and $b\ge56a$.
\end{proof}

\subsection{An exact certificate for the eight-block comparison}\label{max:certificate}

We prove Lemma~\ref{max:eight} by reducing its continuum of
inequalities to finitely many tests on integers. The certificate
consists of endpoint vectors, subdivisions and nonnegative
multipliers. We explain how these data establish the inequality
on the entire domain.

\head{The domain and the choice of potential}
Divide $[1/128,1/2]$ into 18 closed intervals with consecutive
endpoints
\[
 \frac{1}{128}\bigl(1,8,16,32,36,40,42,43,44,46,48,50,52,54,56,58,60,62,64\bigr).
\]
For each interval $[\ell,u]$, the certificate specifies two integer
vectors $l_0,u_0$ of length seven. Set $Q=1300000000$.
On this interval use
\begin{equation}\label{max:affine}
       q(a)=\frac{(u-a)l_0+(a-\ell)u_0}{Q(u-\ell)} .
\end{equation}
At a common endpoint either interval supplies a valid vector.
Write $q_{AA},q_{AB},q_{BA},q_{BB},q_4,q_5,q_6$ for its entries,
in the order of the coordinates of $F$.

For each pivot side $e$, let $\mathcal F_e(x)$ denote the left side
of~\eqref{max:local} as given by~\eqref{max:pair}
and~\eqref{max:drift}, using $m=(x,\tau-x)$ and $a=\sum_s x_s$.
We suppress the dependence on $D$. The terms of largest possible
degree are products of an affine entry of $q$, the affine expression
$\ind_{\{e=A\}}-K_p(A)$, and a quadratic internal or crossing weight.
Thus $\mathcal F_e$ has degree at most four on the clipped box
\[
       \mathcal X=\{x\in[0,\tau]\mid \ell\le\textstyle\sum_s x_s\le u\}.
\]

\head{Covering the clipped box}
All stored vertices have coordinates in units of
$1/S$, where $S=124800\cdot 2^{22}$. A root simplex is specified
by five such vertices. To check coverage, adjoin the coordinate
$1-\sum_s x_s$ and multiply all coordinates by $S$. The domain
becomes the intersection of $\sum_{i=1}^5 y_i=S$ with the box
\[
      \prod_{s=1}^4[0,S\tau_s]\ \times\ [S(1-u),S(1-\ell)] .
\]
The following recursion checks that the projections onto the first
four coordinates are covered by the listed roots, in these scaled
units.

At a box $[l,h]$, return success immediately if
$\sum_i l_i>S$ or $\sum_i h_i<S$. Otherwise start at $l$ and
distribute the remaining mass $S-\sum_i l_i$ greedily, filling
coordinates from last to first up to their upper bounds. Check
that the resulting point $o$ is in the box and sums to $S$.
Retain only roots containing the projection of $o$ among their
five vertices, and check that at least one remains. For each lower
or upper coordinate face that does not contain $o$, fix that
coordinate to the corresponding bound and recurse with the retained
roots. The checker allows five levels, accepting at exhaustion
only when the empty-box test succeeds.

To see why this works, take any point of the current intersection
other than $o$. Extend the ray from $o$ through it until the ray
first reaches a bounding face that does not contain $o$. Such a
face exists since at least one coordinate changes and the box is
bounded. The endpoint is covered recursively by a retained root.
That same root contains the projection of $o$ and hence the
projection of the whole segment. This proves coverage by induction
and allows arbitrary overlap between roots.

Each root comes with a binary subdivision tree for each pivot side.
At a split the checker verifies that the two vertex indices differ
and that the new point is exactly their midpoint in every coordinate.
The two children replace one endpoint each by the midpoint. For a
point with barycentric weights $\lambda_i\le\lambda_j$ at those
endpoints, give weight $2\lambda_i$ to the midpoint and
$\lambda_j-\lambda_i$ to vertex $j$, preserving all other weights.
The opposite case exchanges $i,j$. Thus the two children cover
their parent.

\head{From a whole simplex to 70 inequalities}
For clarity, we give the exact polarization used by the checker.
For a point $v$ of the box, let $m^v$ and $q^v$ denote the masses
and coefficients at $v$. Define
\[
 \Delta^v=\ind_{\{e=A\}}-\sum_{c_i=A}k_i m_i^v,\qquad
 T_{ij}=h_i+h_j-2h_i h_j-\rho\ind_{\{c_i\ne c_j\}} .
\]
Let $\gamma_{ij}$ be $4$ for two $A$ blocks, $5$ for two $B$
blocks, and $6$ otherwise. For four points $v,w,y,z$ put
\begin{align*}
 X_{ij}(v,w)&=m_i^v m_j^w+m_i^w m_j^v,\\
 Y_{ij}(y,z)&=2T_{ij}
    -k_i(q^y_{c_i c_j}+q^z_{c_i c_j})
    -k_j(q^y_{c_j c_i}+q^z_{c_j c_i})
    +\Delta^y q^z_{\gamma_{ij}}+\Delta^z q^y_{\gamma_{ij}},\\
 L(v,w\mid y,z)&=\sum_{i,j}X_{ij}(v,w)Y_{ij}(y,z)D_{ij}
       +4\sum_i(m_i^v q^w_{e c_i}+m_i^w q^v_{e c_i})r_i .
\end{align*}
The sums use all ordered pairs of blocks. Let
$\mathcal B_e(v_1,v_2,v_3,v_4)$ be $1/48$ times the sum of
$L(v_i,v_j\mid v_k,v_l)$ over the six choices of a pair
$\{i,j\}$, where $\{k,l\}$ is its complement.
This expression is symmetric and affine in each argument separately.
On the diagonal, $X_{ij}=2m_i m_j$, and the two transition terms
in $Y_{ij}$ give equal sums by symmetry of $D$. Substitution into
\eqref{max:pair} and~\eqref{max:drift} gives
\[
        L(x,x\mid x,x)=8\mathcal F_e(x),
        \qquad \mathcal B_e(x,x,x,x)=\mathcal F_e(x).
\]
This identity also explains the normalization by $48$.

If $x=\sum_{i=1}^5\lambda_i v_i$ lies in a leaf simplex, expand the
four arguments of $\mathcal B_e(x,x,x,x)$ separately. The result is
a convex combination of $\mathcal B_e(v_i,v_j,v_k,v_l)$, with weights
$\lambda_i\lambda_j\lambda_k\lambda_l$ for ordered tuples. Symmetry
leaves just $\binom{8}{4}=70$ weakly increasing tuples of positions.
We call these values the controls of the simplex. Two leaves in the
same interval and on the same pivot side can share a control whenever
the multisets of four vertices agree. For each of the 70 positions
the verifier checks the referenced index against the table size
and matches both the side and the sorted vertex identifiers, including
multiplicities.

\head{Certifying a control}
A control is a linear form in the symmetric array $D$, including
the radii as the entries involving $*$. Its 44 potentially nonzero
coordinates consist of 36 unordered block pairs with repetition and
eight radii. The allowed generators are
\[
          D_{it}+D_{tj}-D_{ij},\qquad
          D_{i*}-D_{j*}\quad(s_i<s_j).
\]
The first family includes the pivot and allows $i=j$. All generators
are nonnegative by~\eqref{max:cone}. It therefore suffices to exhibit
a nonnegative combination of them whose subtraction leaves
nonnegative coefficients on every unordered coordinate.

Here is the precise integer test. Put $K_0=2734900$, the common
denominator of the $k_i$, and
\[
           \Lambda=S^3 K_0 Q\,(Su-S\ell).
\]
The verifier represents $48\Lambda\mathcal B_e$ by a symmetric
integer matrix $c$ on the nine indices, so that
\[
             48\Lambda\mathcal B_e=\sum_{i,j}c_{ij}D_{ij}.
\]
Indeed, each mass has denominator $S$, the entries of $q$ have
denominator $Q(Su-S\ell)$, and $Q$ clears the denominators of
$T_{ij}$. Multiplying the six summands by $\Lambda$ clears all
denominators. The verifier divides the radial coefficients equally
between $(i,*)$ and $(*,i)$, which is integral because of the
factor $4$ in $L$.

Each witness specifies a positive integer $d_0$ and nonnegative
integer generator weights. Let $G$ be the matrix obtained by adding
those weighted forms, with each entry added in its written
orientation. The multiplier of a generator of weight $w$ is
$w/(d_0\,2^{48})$. For every $i\le j$ the test is
\begin{equation}\label{max:integer}
       48\Lambda(G_{ij}+G_{ji})
            \ \le\ 2d_0\,2^{48} c_{ij}.
\end{equation}
This compares both orientations together, and doubles both sides
for a diagonal entry. By symmetry and nonnegativity of $D$,
\eqref{max:integer} implies
$\mathcal B_e\ge\sum_{i,j}G_{ij}D_{ij}/(d_0\,2^{48})\ge0$.
The power of two is part of the witness denominator. The checker
uses the exact, unrounded coefficients of the control.

\head{Completing the comparison}
The supplied calculation has 601 root simplices and 19,712 leaves
over the two pivot sides. The $1,379,840$ leaf references reduce to
$329,723$ distinct controls with $11,165,400$ generator weights.
All 18 interval checks succeed. The control argument, midpoint
coverage and root coverage prove the required inequality throughout
each closed interval. Choosing the vector from that interval by
\eqref{max:affine} establishes Lemma~\ref{max:eight} for every real
balance in the stated range.

\end{document}